\documentclass[longauth]{aa}

\usepackage{graphicx}
\usepackage{txfonts}
\usepackage{lipsum}
\usepackage{subcaption}
\usepackage{lscape}
\usepackage{placeins}
                                
 \usepackage{enumitem} 

\usepackage{tikz}
\usepackage[switch]{lineno}
\usetikzlibrary{patterns}

\definecolor{cDeblend}{HTML}{D1E9F6}
\definecolor{cBg}{HTML}{FFF4E0}
\definecolor{cNorm}{HTML}{E1F0DA}
\definecolor{cSource}{HTML}{F3E5F5}
\definecolor{cOther}{HTML}{F3D0D7}
\definecolor{cGray}{HTML}{EEEEEE}
\newcommand\gaia{\textit{Gaia}}
\def\grvs{\ensuremath{G_{\rm RVS}}\xspace}

\def\obgrvs{\ensuremath{G_\mathrm{RVS}^{\rm{onboard}}}\xspace}
\def\grvsext{\ensuremath{G_{\rm RVS}^{\rm ext}}\xspace}
\def\grvsepoch{\ensuremath{G_{\rm RVS}^{\rm epoch}}\xspace}
\def\grvsmulti{\ensuremath{G_{\rm RVS}^{\rm multi}}\xspace}
\def\teff{\ensuremath{T_{\rm eff}}\xspace}

\newcommand{\vbroad}{$v_{\rm broad}$}

\newcommand{\yes}{\ensuremath{\surd}}
\newcommand{\no}{\ensuremath{\times}}

\def\vr{\ensuremath{V_R}\xspace}
\def\vrepoch{\ensuremath{V_R^{\rm epoch}}\xspace}
\def\vrmulti{\ensuremath{V_R^{\rm multi}}\xspace}

\newcommand\kms{\ensuremath{\text{km~s}^{-1}}}
\newcommand\ms{\ensuremath{\text{m~s}^{-1}}}

\usepackage[colorlinks=true, citecolor=blue, linkcolor=blue, urlcolor=blue,
            breaklinks=true]{hyperref}

\begin{document}

   \title{{\gaia} Data Release 4.\\ Derivation and publication of the RVS data products}

\author{
      P.~Sartoretti\inst{1,2}  
      \and R.~Blomme\inst{8}
      \and A.~Guerrier\inst{5}
      \and D.~Katz\inst{2}
      \and P.~Panuzzo\inst{1,2}
      \and G.~M.~Seabroke\inst{6}
      \and K.~Benson\inst{6}
      \and Y.~Fr\'{e}mat\inst{8}
      \and A.~Lobel\inst{8} 
      \and R.~Haigron\inst{1,2}
      \and O.~Marchal\inst{3} 
      \and M.~Smith\inst{6}
      \and S.~Baker\inst{6}
      \and A.~Barbier\inst{5} 
       \and L.~Casamiquela\inst{2}
      \and D.~Chosson\inst{1,2}  
      \and M.~Cropper\inst{6} 
      \and Y.~Damerdji\inst{9,10,20} 
      \and C.~Dolding\inst{6}
      \and E.~Gosset\inst{10} 
      \and C.~Hottier\inst{1}  
      \and T.~Mazeh\inst{15} 
      \and F.~Royer\inst{2}
      \and O.~Snaith\inst{17,23}
      \and C.~Soubiran\inst{14}
      \and O.~Vanel\inst{1,2}
      \and K.~Weingrill\inst{12}
      \and C.~Babusiaux\inst{19}
       \and D.~Bashi\inst{15} 
        \and N.~Brouillet\inst{14}
         \and E.~Caffau\inst{2}
        \and L.~Chemin\inst{3}
         \and M.~David\inst{11}
          \and S.~Faigler\inst{15} 
      \and N.~Leclerc\inst{1,2}
         \and Sz.~M{\'e}sz{\'a}ros\inst{21,16} 
       \and J.~Portell\inst{4} 
      \and F.~Th\'{e}venin\inst{7}   
      \and F.~Crifo\inst{23} 
      \and L.~Guy\inst{22}
      \and G.~Jasniewicz\inst{13}
      \and M.~Haywood\inst{2}
      \and H.~E.~Huckle\inst{6}
      \and G.~Plum\inst{23}
      \and N.~Samaras\inst{18}
      \and C.~Turon\inst{2}
      \and Y.~Viala\inst{23}     
}      
\institute{
      UNIDIA, Observatoire de Paris, Universit\'e PSL, CNRS, 5 place Jules Janssen, 92190 Meudon, France
      \and      
      LIRA, Observatoire de Paris, Universit\'{e} PSL, Sorbonne Universit\'{e}, Universit\'{e} Paris Cit\'{e}, CY Cergy Paris Universit\'{e}, CNRS, 5 Place Jules Janssen, 92190 Meudon, France
      \and 
      Observatoire Astronomique de Strasbourg, Universit\'{e} de Strasbourg, CNRS, UMR 7550, 11 rue de l'Universit\'{e}, 67000 Strasbourg, France
      \and 
      Institut de Ci\`{e}ncies del Cosmos, Universitat de Barcelona (IEEC-UB), Mart\'{i} i Franqu\`{e}s 1, 08028 Barcelona, Spain
      \and 
      CNES Centre Spatial de Toulouse, 18 avenue Edouard Belin, 31401 Toulouse Cedex 9, France
      \and 
      Mullard Space Science Laboratory, University College London, Holmbury St Mary, Dorking, Surrey RH5 6NT, United Kingdom
      \and
      Universit\'{e} C\^{o}te d'Azur, Observatoire de la C\^{o}te d'Azur, CNRS, Lagrange UMR 7293, CS 34229, 06304, Nice Cedex 4, France
      \and 
      Royal Observatory of Belgium, Ringlaan 3, 1180 Brussels, Belgium
      \and 
      CRAAG - Centre de Recherche en Astronomie, Astrophysique et G\'{e}ophysique, Route de l'Observatoire Bp 63 Bouzareah 16340, Alger, Alg\'erie
      \and 
      Institut d'Astrophysique et de G\'{e}ophysique, Universit\'{e} de Li\`{e}ge, 19c, All\'{e}e du 6 Ao\^{u}t, B-4000 Li\`{e}ge, Belgium
      \and 
      Universiteit Antwerpen, Onderzoeksgroep Toegepaste Wiskunde, Middelheimlaan 1, 2020 Antwerpen, Belgium
      \and
      Leibniz Institute for Astrophysics Potsdam (AIP), An der Sternwarte 16, 14482 Potsdam, Germany
      \and 
      Laboratoire Univers et Particules de Montpellier, Universit\'{e} Montpellier, CNRS, Place Eug\`{e}ne Bataillon, CC72, 34095 Montpellier Cedex 05, France
      \and 
      Laboratoire d'astrophysique de Bordeaux, Universit\'{e} de Bordeaux, CNRS, B18N, all{\'e}e Geoffroy Saint-Hilaire, 33615 Pessac, France
      \and
      School of Physics and Astronomy, Tel Aviv University, Tel Aviv 6997801, Israel
      \and
      ELTE E\"otv\"os Lor\'and University, Gothard Astrophysical Observatory, 9700 Szombathely, Szent Imre H. st. 112, Hungary
      \and  Research Software Engineering Group, NUIT, Newcastle University, Newcastle-upon-Tyne, NE1 7RU, UK
      \and Department of Physics, University of Ottawa, Ottawa, Canada K1N 6N5 
      \and Univ. Grenoble Alpes, CNRS, IPAG, 38000 Grenoble, France
      \and Research Center in Applied Mathematics (CRMA), Sidi Abdellah Scientific and Technological Hub, Algeria
      \and HUN-REN CSFK, Konkoly Observatory, Konkoly Thege Mikl\'os \'ut 15-17, Budapest, 1121, Hungary
      \and NSF NOIRLab / Vera C. Rubin Observatory, 950 N Cherry Ave, Tucson, AZ 85719, USA
      \and GEPI, Observatoire de Paris, Universit\'{e} PSL, CNRS, 5 Place Jules Janssen, 92190 Meudon, France
}

\date{Received 6 August 2026}

  \abstract
   {The Radial Velocity Spectrometer (RVS) on board \gaia\ collects
medium-resolution spectra ($R \simeq 11\,500$, 846--870~nm) of all sources
brighter than the on-board magnitude limit ($\obgrvs \simeq 16.2$). \gaia\
Data Release 4 (\gaia\ DR4) is based on 66 months of observations, and, for the
first time, publishes the complete output of the RVS processing pipeline:
radial velocities, line-broadening velocities ($v_{\rm broad}$),
$G_{\rm RVS}$ magnitudes, and spectra, at both the epoch (per transit) and
the combined source level, including the measurements flagged as invalid.}
   {We provide an overview of the RVS data products published in \gaia\ DR4,
describing how they are derived by the processing pipeline, how they are
validated and, when necessary, invalidated, and how they are organised in
the \gaia\ archive, in order to help users select the data best suited to
their science case.}
   {For each published astrophysical product, we describe the processing
steps applied at CCD, epoch, and source level, the quality filters applied
during processing and during the post-processing stage, and the
corresponding validity flags and invalidation reasons published in the
archive. The invalidation criteria were established through a dedicated
catalogue-level validation campaign, largely based on comparisons with
external catalogues and on machine-learning classifiers.}
   {The pipeline processed about 27 billion CCD spectra and produced
radial velocities for about 250 million sources, of which 84.7 million are
flagged as valid, extending about two magnitudes fainter than \gaia\ DR3;
$G_{\rm RVS}$ magnitudes for 230 million sources (130 million valid);
$v_{\rm broad}$ for 7.1 million sources (2.6 million valid); and about
250 million combined and 7 billion epoch spectra.}
   {In accordance with the \gaia\ DR4 transparency policy, all measurements are
published together with their validity flags and invalidation reasons,
allowing users to balance completeness against purity according to their
scientific objectives.}


   \maketitle
\nolinenumbers

\section{Introduction}\label{sec:intro}

The Radial Velocity Spectrometer \citep[RVS;][]{Cropper2018} on board
\gaia\ \citep{Prusti2016}
is a slitless, medium-resolution spectrograph ($R \simeq 11\,500$)
recording spectra in the near-infrared wavelength range 845--872~nm, around
the \ion{Ca}{ii} triplet. Its primary purpose is to provide the radial
velocities that complement the \gaia\ astrometry, giving access to the full
six-dimensional phase-space information for a large fraction of the
observed stars. The RVS spectra are additionally used to derive a
line-broadening velocity ($v_{\rm broad}$), a magnitude in the RVS band
($G_{\rm RVS}$), and, for the brighter stars, atmospheric parameters,
chemical abundances, and diffuse interstellar band measurements by the
downstream \gaia\ pipelines.

The RVS content of the \gaia\ catalogue has grown substantially with each
data release. \gaia\ Data Release 2 (DR2), based on 22 months of data, contained the first
seven million radial velocities, mostly for FGK-type stars down to
$G_{\rm RVS} = 12$ \citep{Sartoretti18}. \gaia\ Data Release 3 (DR3; 34 months) expanded
the radial velocity catalogue to 34 million stars down to
$G_{\rm RVS} = 14$ \citep{Katz2023}, and introduced new products: the
line-broadening velocities \citep{DR3-DPACP-149}, the $G_{\rm RVS}$
magnitudes \citep{Sartoretti23}, and a first subset of calibrated spectra.
\gaia\ DR4, based on 66 months of data, extends the processing to all the
spectra observed by the RVS, down to the on-board magnitude limit, and
provides valid radial velocities down to $G_{\rm RVS} \simeq 16$, about two
magnitudes fainter than in \gaia\ DR3.

Within \gaia, the RVS constitutes a special case: while the astrometric and
photometric instruments accumulate a signal-to-noise ratio (S/N) relatively
quickly, the RVS disperses the stellar flux over about 1100 pixels with a
CCD exposure time fixed at 4.4~s by the scanning law. The spectra of faint
stars are therefore intrinsically very noisy (with an S/N per transit well below
unity beyond $G_{\rm RVS} \sim 14$), and reliable measurements can only be
obtained by combining many transit spectra. Pushing the processing towards
the faint limit thus inevitably produces a large number of low-quality and
spurious measurements, and their identification becomes as important as
the measurements themselves. Dedicated methods, including machine-learning
classifiers \citep{DR4-DPACP-233} and dimensionality-reduction techniques
(Appendix~\ref{app:umap}), were developed to flag them.

A key principle of \gaia\ DR4 \citep{DR4-DPACP-297} is transparency: contrary to previous releases,
where data deemed invalid were removed from the catalogue, in \gaia\ DR4
all the results produced by the pipeline are published, including
those flagged as invalid, which constitute the majority at the faint end.
Each measurement is accompanied by a validity flag and, when invalid, by a
bit-encoded invalidation reason, together with several quality indicators.
This allows users to balance completeness against purity according to
their scientific objectives. It should be kept in mind that the
invalidation criteria are defined and validated on a statistical basis:
they are not guaranteed to be correct for individual sources, in
particular for peculiar objects such as variable stars, multiple systems,
or emission-line stars. Another major novelty of \gaia\ DR4 is the publication,
for the first time, of the epoch (per-transit) data: time series of radial
velocities, $G_{\rm RVS}$ magnitudes, broadening velocities, and spectra.

This paper describes the RVS data products published in \gaia\ DR4: the radial
velocities, the line-broadening velocities, the $G_{\rm RVS}$ magnitudes,
and the spectra, at both the epoch and the source level, together with the
associated processing, status, and quality information. These products are
also used by the downstream DPAC pipelines: the non-single-star (NSS)
processing \citep{DR4-DPACP-270}, the variability analyses
\citep{DR4-DPACP-255}, and the astrophysical-parameter determination
\citep[][]{DR4-DPACP-237, DR4-DPACP-265}, whose results are published in
dedicated archive tables.

The present paper provides an overview of how the RVS products are
derived, validated, invalidated, and published; it is intended as the
entry point to the RVS content of \gaia\ DR4. The detailed properties and
validation of the individual products are presented in a series of
companion papers: the epoch spectra and epoch radial velocities in
\citet{DR4-DPACP-240}, the source radial velocities in \citet{DR4-DPACP-249}, the
line-broadening velocities in \citet{DR4-DPACP-242}, the time-series
statistical parameters in \citet{DR4-DPACP-243}, the emission-line stars
in \citet{DR4-DPACP-239}, the double-lined spectroscopic binaries in
\citet{DR4-DPACP-269}, the systemic velocities of astrometric binaries in
\citet{DR4-DPACP-236}, and the machine-learning identification of
radial-velocity outliers in \citet{DR4-DPACP-233}. 
Two products are treated in greater depth in the present paper: the $G_{\rm RVS}$ photometry, for which no companion paper is foreseen, is described extensively, including its invalidation criteria and the properties of the published values (Sect.~\ref{sec:grvs}); and the combined spectra, whose dedicated description will become available only after the release, are given a practical, user-oriented overview in Sect.~\ref{sec:meanspectra}.

The paper is organised as follows. Section~\ref{sec:observations} summarises the RVS observations and Sect.~\ref{sec:notation} introduces the notation used throughout the paper. Section~\ref{sec:overview} gives an overview of the pipeline, of
its magnitude-dependent processing, and of the data invalidation policy;
the architecture of the pipeline is detailed in
Appendix~\ref{app:pipeline}. Section~\ref{sec:spectra} describes the
production of the published spectra, Sect.~\ref{sec:rv} that of the radial
velocities, Sect.~\ref{sec:grvs} that of the $G_{\rm RVS}$ photometry, and
Sect.~\ref{sec:vbroad} that of the line-broadening velocities.
Section~\ref{sec:pubmeanrv} summarises how the products are organised in the archive tables, Sect.~\ref{sec:userguide} gives practical guidance for selecting samples according to the desired purity--completeness trade-off, and Sect.~\ref{sec:conclusion} concludes. The
appendices detail the pipeline architecture
(Appendix~\ref{app:pipeline}), the assignment of atmospheric parameters
and templates (Appendix~\ref{sec:appendix_atmparams}), the CCD-level
processing flags (Appendix~\ref{sec:appendix_ccd}), the filters
developed to identify spurious radial velocities
(Appendices~\ref{app:umap} and~\ref{app:outlier_probability}), the
validation of the multi-transit \grvs\ uncertainties
(Appendix~\ref{app:grvserrors}), and a summary of the caveats and known issues of the published products (Appendix~\ref{app:knownissues}).

\section{The RVS observations}\label{sec:observations}

As \gaia\ operates in continuous scanning mode, sources brighter than the
onboard RVS magnitude limit ($\obgrvs \leq 16.2$~mag\footnote{The \gaia\
onboard magnitude, \obgrvs, is obtained by the onboard software from
red-photometer spectra when these are not saturated, and otherwise from
the astrometric images.}) are assigned an RVS window when transiting one
of the four across-scan (AC) rows of the RVS focal plane. For each
transit, spectra are recorded on the three CCDs aligned along the row in
the along-scan (AL) direction \citep[see figure~1 of][]{Sartoretti18},
provided that the onboard resource limit on the number of simultaneously
observed spectra is not exceeded. This constraint is imposed by the
maximum number of 72 AC samples readable by the serial register and
corresponds to a source density threshold of approximately 35\,000
sources~deg$^{-2}$; when exceeded, priority is given to brighter sources.
Because the RVS is a slitless spectrograph, with no slit or fibre to
isolate individual sources, all the light entering its two fields of view
is dispersed onto the same focal plane, and the spectra of nearby sources
can overlap and contaminate one another. The $\sim$1.3~arcmin extent of
the windows in the AL (dispersion) direction causes overlaps even in
modestly crowded regions, with an occurrence that depends on the
orientation of the scan at each pass.
Since each pixel can be read only once at the readout node, overlapping windows must share the conflicting pixels: 1D windows assigned to fainter stars (Window Class 1, or WC1) are truncated, with the overlap region being split in the AC direction between the two windows (so that the effective width of a truncated window ranges between half and the full nominal width, depending on the AC separation of the sources) whereas the 2D windows assigned to brighter stars (\obgrvs $\le 7$; WC0) retain their nominal width and take priority \citep[see Sect.~7.2 of][]{Cropper2018}. 

The information on the window
truncation and overlap recorded by the onboard video processing units is
telemetered together with the science data and exploited by the ground
processing. The pipeline mitigates the contamination in two ways: when
the overlapping windows are available, it attempts to deblend them, that
is, to separate and reconstruct each of the initially overlapped spectra
(step 9 of Sect.~\ref{sec:ccdspectra}; \citealt{EDR3-DPACP-121,
DR3-DPACP-154}); otherwise, it attempts to identify and flag the spectra
that are too contaminated by their neighbours to be usable, including
those affected by bright sources that were not assigned an RVS window
(steps 7 and 13 of Sect.~\ref{sec:ccdspectra}).

Contamination between spectra, which increases with stellar density, is
the dominant cause of incompleteness of the RVS products in crowded
regions: in \gaia\ DR3, the mean completeness of the radial velocities at
$G < 14.5$, of 90\% overall, dropped to 70--80\% in the Milky Way disc
and to 25--30\% in the densest parts of the Galactic bulge
\citep[Sect.~5.3 and Fig.~4 of][]{Katz2023}. The deblending algorithm has
not been significantly updated since \gaia\ DR3, and in \gaia\ DR4 about 5.7 billion
CCD spectra (roughly half of those requiring deblending, and 21\% of
all the processed spectra) could not be deblended and were removed from
the processing (Sect.~\ref{sec:ccdspectra}).
Even without any window conflict, a bright source can contaminate its
neighbours, either by dominating the recorded signal (so that the
window contains a good spectrum, but of the contaminant
\citep{Boubert2019}) or by enhancing the noise in the contaminated
window. Such spurious measurements, identified and removed during the
\gaia\ DR3 validation \citep[Sect.~4.3.3 of][]{Katz2023}, are flagged in \gaia\ DR4 by
a dedicated module of the pipeline (step 13 of
Sect.~\ref{sec:ccdspectra}), and the flagged transits are excluded from
the derivation of the combined radial velocity. This module currently
identifies about 87\% of the contaminated transits of the bright stars ($\grvsext \lesssim 12$--13), at the cost of excluding about six valid transits for each contaminated one; its behaviour for the faint stars,
which constitute the bulk of the \gaia\ DR4 sources, will be comprehensively evaluated and validated in the preparation for \gaia\ DR5.

The stellar flux is dispersed over approximately 1100 pixels in the AL
direction, sampling the wavelength interval 845--872~nm at a resolving
power of $R \simeq 11\,500$, corresponding to a resolution element of
about three pixels. During ground processing, the low-signal wings of the
spectra are discarded, yielding an effective spectral range of
[846, 870]~nm. All the wavelengths quoted in this paper are vacuum
wavelengths.

The exposure time on each CCD is fixed at 4.4~s by the scanning law, which
limits the signal-to-noise ratio achievable for faint sources. Under
nominal stray-light conditions (70~e$^{-}$ per sample), the typical S/N
per sample (1~AL $\times$ 10~AC pixels) for a source with
$\texttt{grvs\_mag} \sim 14$ is approximately 0.4 in a single-CCD
spectrum, and 0.7 in the combined spectrum of a nominal three-CCD
transit.

The \gaia\ DR4 RVS spectra were acquired between OBMT 1078.38 (25 July
2014) and 9100.30 (20 January 2020), corresponding to a time span of
approximately 66 months. The onboard mission timeline (OBMT), generated by
the \gaia\ onboard clock, counts six-hour spacecraft revolutions since
launch and is used as the reference timescale for all onboard events; its
conversion to barycentric coordinate time (TCB) is given by Eq.~1 of
\citet{Brown21}. This interval includes several data gaps excluded
from RVS processing, accounting in total for 7.6\% of the nominal
observing time and mainly associated with spacecraft events. The largest
gaps are due to three decontamination campaigns starting at OBMT 1317,
2330, and 4112.8, each requiring about 70 revolutions to restore thermal
equilibrium, and to a safe-mode period starting at OBMT 6295 following the
failure of the nominal transponder, which lasted about 40 revolutions and
was recovered by switching to the redundant unit. The full list of gaps is
available in the \gaia\ Archive table \texttt{gaia\_gap}.

\section{Magnitudes, radial velocities, temperatures, and notation}\label{sec:notation}

Several distinct $G_{\rm RVS}$-type magnitudes appear in the \gaia\ data
and in this paper, and it is useful to define them from the outset. The
onboard magnitude, \obgrvs, is estimated at the transit level by the onboard software
(see Sect.~\ref{sec:observations}) and determines whether a transit of a source is
observed by the RVS (\obgrvs $\le 16.2$), and whether it is assigned a 2D (\obgrvs $\le 7$) or 1D window. 
The measured magnitude, published as
\texttt{grvs\_mag}, is derived by the pipeline from the flux recorded in
the RVS spectra themselves, at both the epoch and the source level
(Sect.~\ref{sec:grvs}). When the distinction matters, we denote the measured epoch magnitude
\grvsepoch\ and the combined (multi-transit) magnitude \grvsmulti; both
are published in the \texttt{grvs\_mag} fields of the epoch and source
tables, respectively (Sect.~\ref{sec:grvs}). The plain symbol \grvs\ is
used for the RVS band and magnitude in a generic sense.
 Finally, the external magnitude, published
as \texttt{external\_apparent\_grvs}, is independent of the RVS flux
measurement and is available for essentially all sources. Its origin is
recorded in \texttt{external\_apparent\_grvs\_origin}, which takes only two
values in \gaia\ DR4: for the large
majority of the sources (origin 4), it is estimated from the \gaia\ DR3
$G$ and $G_{\rm RP}$ photometry following Sect.~5 of \citet{Sartoretti23};
for the remaining 5.7\% (origin 3), for which the \gaia\ DR3 $G$ or $G_{\rm RP}$
photometry is not available, it is the median of the onboard per-transit
estimates \obgrvs\ (Sect.~\ref{sec:observations}). The latter are
quantised, the onboard magnitude being encoded as an integer with six
fractional bits, that is with a step of $1/64 = 0.015625$~mag. Although
these sources are a small fraction of the total, this quantisation is
visible as a regular comb in finely binned histograms of
\texttt{external\_apparent\_grvs}, which disappears beyond the onboard
limit $\obgrvs \simeq 16.2$, beyond which onboard estimates are almost
never available.

Because the measured \texttt{grvs\_mag} is imprecise for
faint stars and is not available for all sources, the pipeline uses the
external magnitude to drive all its magnitude-dependent processing
selections (Sect.~\ref{sec:maglimits}), and we also use it as the
reference magnitude in the figures of this paper. For conciseness, we
denote it \grvsext\ throughout.

We denote the radial velocity \vr, and, when the distinction
matters, \vrepoch\ for the epoch values (published as
\texttt{radial\_velocity} in \texttt{rvs\_epoch\_parameters\_single}) and
\vrmulti\ for the multi-transit values (published as
\texttt{radial\_velocity\_single} in \texttt{all\_source\_rvs} and, when
valid and consolidated, as \texttt{radial\_velocity} in
\texttt{gaia\_source}). The line-broadening velocity is denoted
$v_{\rm broad}$; it is deliberately not called a projected rotational
velocity ($v \sin i$), because it includes broadening mechanisms other
than rotation (Sect.~\ref{sec:vbroad}). It is published in the
\texttt{vbroad} fields, at the epoch level in
\texttt{rvs\_epoch\_parameters\_single} and at the source level in
\texttt{all\_source\_rvs} and \texttt{gaia\_source}.

The pipeline operates in two main regimes defined by \grvsext: the
BRIGHT sample ($\grvsext \le 14$) and the FAINT sample ($\grvsext > 14$);
these terms are used throughout the paper. Following the \gaia\
nomenclature, we use the terms `transit' and `epoch' interchangeably:
a transit is a single crossing of a source over the RVS focal plane,
comprising up to three consecutive CCD spectra, and corresponds to the
epoch of the archive data model. Source-level products, obtained by
combining all the transits of a source, are referred to as multi-transit
(or per-source) products; in the broader DPAC documentation they are
historically called `mean' products.

Two sets of atmospheric parameters are associated with each star in the
archive: the parameters assigned to the star
(\texttt{rv\_atm\_param\_star\_teff}, \texttt{\ldots\_logg},
\texttt{\ldots\_fe\_h}; see Appendix~\ref{sec:appendix_atmparams}) and the
parameters of the synthetic template actually used to derive the
velocities (\texttt{rv\_template\_teff}, \texttt{\ldots\_logg},
\texttt{\ldots\_fe\_h}). Unless stated otherwise, the effective
temperatures quoted in this paper (denoted \teff) refer to the template
temperature \texttt{rv\_template\_teff}. Template temperatures take only
the discrete values of the synthetic spectral library
(Appendix~\ref{sec:appendix_atmparams}), which is sampled every 100~K
below 3900~K and more coarsely at higher temperatures; a threshold quoted
on \teff\ is therefore effectively the nearest grid value.

\section{Overview of the RVS pipeline}\label{sec:overview}

\subsection{Purpose}\label{sec:purpose}

The RVS pipeline transforms the raw RVS telemetry into calibrated
spectroscopic products. Its primary purpose is to deliver cleaned,
wavelength-calibrated spectra and to derive the main spectroscopic
parameters (the radial velocity, the line-broadening velocity
$v_{\rm broad}$, and the $G_{\rm RVS}$ magnitude) at both the epoch and
the source level. These quantities constitute the core RVS products
published in \gaia\ DR4. For the brighter sources, the calibrated spectra
and the derived parameters are further used by the downstream \gaia\
pipelines to determine atmospheric parameters, chemical abundances,
diffuse interstellar band measurements, and the properties of non-single
and variable stars \citep{DR4-DPACP-265, DR4-DPACP-270, DR4-DPACP-255,
DR4-DPACP-274, DR4-DPACP-275, DR4-DPACP-254}.

A new objective of the \gaia\ DR4 processing is to treat all the spectra
observed by the RVS, including those of very faint stars with S/N well
below unity. To provide the best treatment for each regime while keeping
the processing time reasonable, the analysis applied to a spectrum depends
on the magnitude of the source (Sect.~\ref{sec:maglimits}); this
introduces some discontinuities in the properties of the products at the
mode boundaries. Because the number of spurious and low-quality results at
the faint end is large, an equally important purpose of the pipeline is to
provide, for each published measurement, a validity flag and the
associated invalidation reason (Sect.~\ref{sec:postproc}).

\subsection{Architecture}\label{sec:architecture}

The \gaia\ DR4 processing is organised into six specialised pipelines, shown in
Fig.~\ref{fig:rvspipeline} and described individually in
Appendix~\ref{app:pipeline}. \texttt{SourceInit} and \texttt{EpochInit}
are initialisation pipelines, mostly in charge of preparing the data for
the downstream processing. \texttt{Scatter}, \texttt{Calibration}, and
\texttt{FullExtraction} operate per transit and per calibration unit
(a dataset covering a fixed observation time interval): \texttt{Scatter}
produces the straylight background maps, \texttt{Calibration} derives the
time-dependent instrument calibration models from the spectra of bright
calibrator stars, and \texttt{FullExtraction} applies these models to all
the RVS spectra, transforming the raw CCD spectra into cleaned and
calibrated ones (Sect.~\ref{sec:ccdspectra}). Finally, \texttt{STAMTA}
operates per source: the Single Transit Analysis (STA) combines the CCD
spectra of each transit and derives the epoch products, while the
Multi-Transit Analysis (MTA) combines all the transits of a source to
derive the source products (we recall that transit and epoch
are used interchangeably; Sect.~\ref{sec:notation}).
\texttt{STAMTA} runs in three modes: BRIGHT ($\grvsext \le 14$), NSS (for
about 1.5 million candidate astrometric binaries with $\grvsext \le 14$,
whose spectra are corrected for the orbital motion before the analysis),
and FAINT ($\grvsext > 14$), a reduced-output mode in which only the
combined radial velocities, the combined $G_{\rm RVS}$, and both the epoch and combined spectra
are produced. At each stage, the results are monitored through dedicated
Automated Verification (AV) workflows that generate diagnostic plots and
statistical summaries to ensure the stability and consistency of the
products.
Once the spectroscopic products are produced, a catalogue-level validation
campaign takes place, followed by a post-processing stage: a dedicated
pipeline, also run at CNES after the completion of the main processing, in
which the recipes identifying spurious or low-quality results are applied
and the validity flags and invalidation reasons are set
(Sect.~\ref{sec:postproc}).

The pipeline was run at CNES, Toulouse, where the scientific
modules developed by the DPAC Coordination Unit 6 (CU6) are integrated
into the SAGA host framework, on a Hadoop cluster with 2500 cores and
18~TB of RAM. The \gaia\ DR4 processing treated approximately 27 billion CCD
spectra, took approximately 5 million CPU hours (about 180 days of real
time), and required about 600~TB of disc space.

\begin{figure*}[ht!]
\centering
\includegraphics[width=\hsize]{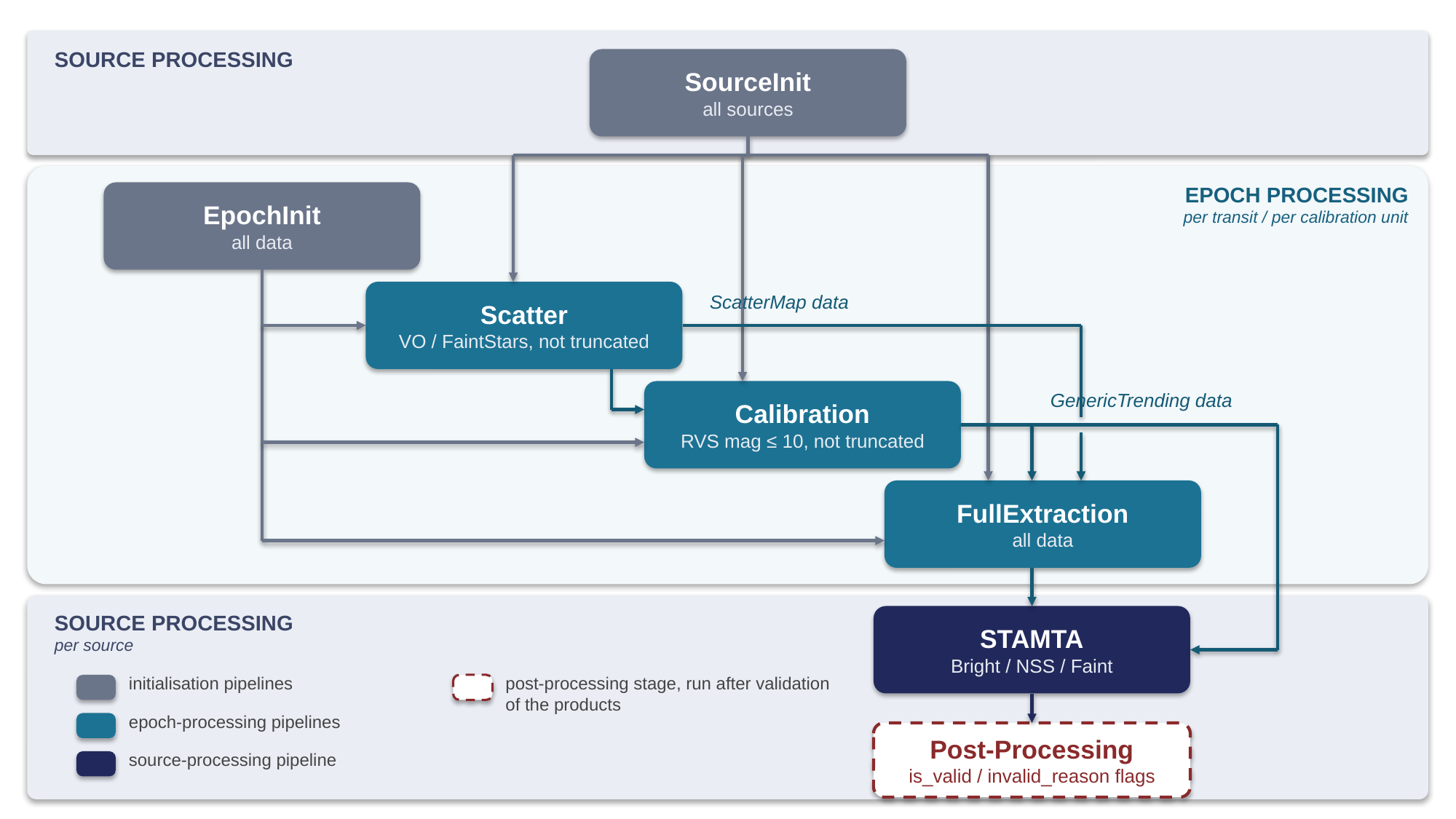}
\caption{Overview of the \gaia\ DR4 RVS processing. The six specialised
pipelines (Appendix~\ref{app:pipeline}) run independently but require as
input the products of the upstream pipelines. \texttt{SourceInit} and
\texttt{EpochInit} are initialisation pipelines, mostly in charge of
preparing the data to be processed by the downstream pipelines.
\texttt{Scatter}, \texttt{Calibration}, and \texttt{FullExtraction}
process the data of each trending epoch, per transit or per calibration
unit; \texttt{Scatter} provides the straylight background maps
(ScatterMap) and \texttt{Calibration} the instrument calibration models
(GenericTrending) applied in \texttt{FullExtraction} and used in
\texttt{STAMTA}. \texttt{STAMTA} processes the data per source (in the
BRIGHT, NSS, or FAINT mode) and produces the epoch and source products.
The post-processing stage, run after the validation of the
products, sets the validity flags and the invalidation reasons
(\texttt{is\_valid}, \texttt{invalid\_reason}) of the published data
(Sect.~\ref{sec:postproc}).}
\label{fig:rvspipeline}
\end{figure*}

\subsection{Magnitude-dependent processing}\label{sec:maglimits}

Because the pipeline adapts its processing and output to the brightness
and properties of the sources, several magnitude thresholds are applied
across the different modules. They are summarised in
Table~\ref{tab:cu6spe_maglimits}, which provides a global view of the \gaia\ DR4
processing envelope: for each threshold in \grvsext, the table lists the
products affected and whether the threshold corresponds to a change of
algorithm, to a production limit (the parameter is not computed beyond
it), or to a validity limit (the parameter is computed and published, but
flagged as invalid).

\begin{table*}[ht]
    \caption{Magnitude thresholds used to guide the pipeline processing and the data validation.}
    \label{tab:cu6spe_maglimits}
    \centering
    \small
    \begin{tabular}{llc p{8.5cm}}
        \hline\hline
        Threshold (\grvsext) & Data product & Level & Processing condition or validity status \\
        \hline
        $> 11$ 
        & Radial velocity & Epoch & Computed using only the \texttt{RvFou} module. For brighter stars ($\grvsext \le 11$), it is derived as the median of three different methods (Sect.~\ref{sec:epochrvsingle}). \\
        & Radial velocity & Source & Derived by combining the epoch CCFs (Method 2 of Sect.~\ref{sec:mtarvsingle}), each epoch CCF being itself the combination of the CCD-level CCFs. For brighter stars ($\grvsext \le 11$) the median of the epoch radial velocities is used instead (Method 1). \\
        & Line broadening & Epoch \& Source & Validity threshold: values are published but flagged as invalid. \\
        \hline
        $> 12$ 
        & Atmospheric parameters & Epoch \& Source & No internal redetermination for hot stars ($\teff \ge 6500 \mathrm{\,K}$).\\
        & Radial velocity & Epoch \& Source & No double-line detection (\texttt{TodCor}) applied. \\
        & Radial velocity & Epoch \& Source & Validity threshold for hot stars ($\teff > 8500\mathrm{\,K}$). \\
        & Line broadening & Epoch \& Source & Production limit: no $v_{\rm broad}$ values are computed. \\
        & Spectra & Epoch \& Source & A flux offset is applied to the CCD spectra prior to normalisation (Sect.~\ref{sec:ccdspectra}, step 15).\\
        & Spectra & Source & Spectra are shifted by the mean RV (instead of the epoch RV) prior to combination. \\
        \hline
        $> 13$ 
        & Spectra & Epoch & Production limit: no emission-line detection is performed (Sect.~\ref{sec:ccdspectra}, step 14). \\
        \hline
        $> 14$ 
        & Radial velocity & Epoch & Production limit: no epoch RVs are computed. \\
        & Radial velocity & Source & Still Method 2, but the epoch CCF is extracted from the merged epoch spectrum instead of being combined from the CCD-level CCFs (FAINT mode; Sect.~\ref{sec:mtarvsingle}). \\
        & Radial velocity & Source& Production limit: LIA (Line integral analysis) is not computed (Sect.~\ref{sec:lia}). \\
        & Radial velocity & Source & Production limit: scan angle model is not computed (Sect.~\ref{sec:mtarvsingle}). \\
        & Radial velocity & Source & Production limit: UMAP is not applied, so no UMAP-based invalidations occur (Appendix~\ref{app:umap}). \\
        & Magnitude ($G_{\rm RVS}$) & Source & Change in the validity criterion: a stricter minimum-transit requirement applies (criterion set mainly on \texttt{grvs\_mag}; see Table~\ref{tab:grvsinvalidreason}). \\
        & Spectra & Epoch \& Source & A $3\times3$ boxcar smoothing is applied to the CCD spectra during deblending (Sect.~\ref{sec:ccdspectra}, step 9) \\
        \hline
        $> 14.4$ 
        & Magnitude ($G_{\rm RVS}$) & Epoch & Validity threshold: published but flagged as invalid. \\
        \hline
        $> 16$ 
        & Radial velocity & Source & Validity threshold: published but flagged as invalid. \\
        & Magnitude ($G_{\rm RVS}$) & Source & Validity threshold: published but flagged as invalid. \\
        \hline
        $\approx 18$
        & Global dataset & All & Absolute faint limit of data entering the RVS pipeline. \\
        \hline
    \end{tabular}
   \tablefoot{The table details how the pipeline degrades or restricts processing as the sources become fainter. Validity thresholds indicate that the values are computed and
published, but flagged as invalid beyond the threshold; production limits
indicate hard cutoffs beyond which the parameter is not computed at all
(see Sect.~\ref{sec:postproc}). The source radial velocity derivation
methods are described in Sect.~\ref{sec:mtarvsingle}. Two caveats apply
near the thresholds: (i) \grvsext\ is computed in double precision in the
pipeline but stored as a float in the archive, so that sources lying
exactly at a threshold can appear on the other side of it in the archive
because of rounding; (ii) for the sources with
\texttt{external\_apparent\_grvs\_origin} = 3 (Sect.~\ref{sec:notation}),
the per-transit selections of \texttt{FullExtraction} (the emission-line
detection at $\grvsext \le 13$ and the boxcar smoothing at
$\grvsext > 14$) use the onboard per-transit magnitude, which varies from
transit to transit, whereas the published per-source value is their
median: near these thresholds, such sources can have only part of their
transits smoothed or checked for emission lines.}
\end{table*}

\subsection{Instrument calibration}\label{sec:calibration}

A dedicated calibration pipeline (Appendix~\ref{app:calibpipe}) derives time-dependent models describing
the RVS instrumental response throughout the mission. The main calibration
components include the bias and bias non-uniformity, the straylight
background (ScatterMaps), the wavelength calibration, the line spread
function along and across scan (LSF-AL and LSF-AC), the AC peak position,
and the $G_{\rm RVS}$ photometric zero point.

These models are obtained per CCD and, when pertinent, per field of view,
from selected subsets of spectra and auxiliary datasets, and are trended
in time. For the trending, the \gaia\ DR4 dataset is divided into 26 trending
epochs, delimited by breakpoints corresponding to events that produce a
discontinuity in the calibration (decontaminations, refocusing events,
safe modes, scanning-law changes, and discontinuities in the on-ground
attitude reconstruction). The resulting calibration parameters are applied
to all observations acquired within the corresponding instrument
configuration and calibration interval. The global $G_{\rm RVS}$
zero point, $ZP_{\rm GRVS} = 21.318467$~mag, is obtained as the median of
the per-calibration-unit zero points derived over the mission.

\subsection{Validation, post-processing, and data invalidation}\label{sec:postproc}

When the \gaia\ DR4 spectroscopic processing was completed, CU6 carried out a
catalogue-level validation campaign on the pipeline products, in order to
assess the properties of the entire dataset and to define the criteria
identifying the low-quality and spurious results. The majority of the
recipes that flag data as invalid and populate the associated
\texttt{invalid\_reason} fields are implemented in the post-processing module, a dedicated pipeline
run at CNES after the completion of the main processing, once the
invalidation recipes had been defined from the validation campaign; a few
epoch-level flags are already set during the STAMTA processing.

It is useful to distinguish three levels of exclusion, which determine
whether a measurement exists in the archive and whether it contributed to
the combined products. They are described product by product in the
following sections, and the corresponding CCD-level information is stored
in the \texttt{rvs\_transit\_description} table
(Appendix~\ref{sec:appendix_ccd}).

\begin{description}
\item[(i) CCD spectra removed during the processing:] the CCD spectra
invalidated during Pre-processing and \texttt{FullExtraction}, together
with those flagged in STA for jumps or spikes (code 62) or as observed in
calibration faint-star mode (code 56), are removed from the pipeline
altogether: they never reach the STA and MTA analyses
and therefore contribute to no epoch and no source product. They are
nevertheless documented: each of them keeps its entry in
\texttt{rvs\_transit\_description}, with the cause of the removal recorded
in \texttt{ccd\_invalid\_reason} (Table~\ref{tab:TDinvalidreason}); only the \texttt{ccd\_status} flags are missing, because they are populated later, in STAMTA.

\item[(ii) Transits invalidated during the STAMTA processing:] these are the transits flagged with the other STA and MTA codes of Table~\ref{tab:TDinvalidreason}, and they correspond to the epoch
measurements marked `P' in the invalidation tables of this paper.
Because they reached STAMTA, their entries in
\texttt{rvs\_transit\_description} carry both the
\texttt{ccd\_invalid\_reason} and the \texttt{ccd\_status} flags, and the
whole transit is invalidated (all its CCD spectra receive the reason).
Their epoch products, when computed, exist and are published, flagged as
invalid, but the transits are excluded from the combinations that produce
the source products.

\item[(iii) Data invalidated during the post-processing:] these
measurements, marked `PP' in the invalidation tables, were still used in
the upstream combinations (an epoch radial velocity invalidated in
post-processing has contributed to the source radial velocity) but they
are published with their validity flag set to false and the corresponding
invalidation reason. Contrary to the two previous levels, they have no
counterpart in \texttt{rvs\_transit\_description}.
\end{description}

A simple rule follows from levels (i) and (ii): as a rule, a CCD spectrum flagged as invalid in \texttt{rvs\_transit\_description} does not contribute to any source-level product, whatever its \texttt{ccd\_invalid\_reason}, and this holds for the combined spectra as well as for the combined parameters. A few exceptions exist, and are listed in Table~\ref{tab:inclusion}; the most notable concerns the emission-line transits of the assumed emission-line stars, which build the combined spectrum of these sources: it is their only source-level product, since they receive no multi-transit radial velocity, \grvs\ or \vbroad. The epoch products, in contrast, exist for all the
transits that reached STAMTA. Table~\ref{tab:inclusion} gives, for each cause of exclusion and each of the four products, whether the epoch product is produced and whether the transit contributes to the corresponding source product.

\begin{table*}[ht]
\caption{Which transits enter which product.}
\label{tab:inclusion}
\centering
\small
\setlength{\tabcolsep}{3pt}
\begin{tabular}{p{8.9cm} cccc c cccc}
\hline\hline
 & \multicolumn{4}{c}{Epoch product produced} & & \multicolumn{4}{c}{Contributes to source product} \\
\cline{2-5} \cline{7-10}
Cause & \vr & \grvs & \vbroad & spec. & & \vr & \grvs & \vbroad & spec. \\
\hline
\multicolumn{10}{l}{\textit{Transit level (\texttt{ccd\_invalid\_reason}, level (i) and (ii) above)}} \\
Spectrum removed before STAMTA (1--50, 56, 62, 91--94) & -- & -- & -- & -- & & -- & -- & -- & -- \\
No radial velocity produced by STA, BRIGHT only (54) & \no & \yes & \no & \yes & & \no & \yes & \no & \yes$^{a}$ \\
Cross-correlation failure, FAINT only (61) & \no & \yes & \no & \yes & & \no & \no & \no & \no$^{c}$ \\
Emission lines detected (58, 77) & \no & \yes & \no & \yes & & \no & \no & \no & \yes$^{b}$ \\
Double-lined transit (76) & \yes$^{d}$ & \yes & \yes$^{e}$ & \yes & & \no & \no & \no$^{e}$ & \no \\
Duplicated (71); bright contamination (78); WC0 blend (81) & \yes & \yes & \yes & \yes & & \no & \no & \no & \no \\
\hline
\multicolumn{10}{l}{\textit{Parameter level, stage P}} \\
\vr\ \texttt{contamination} (8) & \yes & \yes & \yes & \yes & & \no & \no & \no$^{g}$ & \no \\
\vr\ \texttt{other\_reasons}, assumed SB2 (62)$^{f}$ & \yes & \yes & \yes & \yes & & \no & \no & \no & \no \\
\grvs\ \texttt{contamination} arising from \texttt{ccd\_status} bit 15 (3) & \yes & \yes & \yes & \yes & & \yes & \no & \yes & \yes \\
\texttt{deblended} (\grvs\ 2, \vbroad\ 4) & \yes & \yes & \yes & \yes & & \yes & \no & \no & \yes \\
\vbroad\ \texttt{outside\_range} (2), \texttt{pre\_decontamination} (5), \texttt{other} (15) & \yes & \yes & \yes & \yes & & \yes & \yes & \no & \yes \\
\hline
\multicolumn{10}{l}{\textit{Parameter level, stage PP}} \\
Any post-processing invalidation & \yes & \yes & \yes & \yes & & \yes & \yes & \yes & \yes \\
\hline
\end{tabular}
\tablefoot{For each cause of exclusion, the left group indicates whether the epoch product is produced at all, and the right group whether the transit contributes to the corresponding source (multi-transit) product. \yes: produced / contributes; \no: not produced / excluded; --: the CCD spectra are removed from the pipeline, so nothing exists beyond the entry in \texttt{rvs\_transit\_description}. Epoch products that exist are always published, flagged as invalid where applicable. The codes in parentheses are the \texttt{ccd\_invalid\_reason} values of Table~\ref{tab:TDinvalidreason} in the upper block, and the invalidation bits of Tables~\ref{tab:cu6_epoch_rv_invalidreason}, \ref{tab:epoch_grvs_invalidreason}, and~\ref{tab:epoch_vbroad_invalidreason} in the lower ones. The source products follow the epoch \vr\ validity for the
combined spectra, because the epoch radial velocity provides the
rest-frame shift; invalidations affecting only \grvs\ or \vbroad\ are
therefore irrelevant for the spectra.
$^{a}$ Excluded for $\grvsext \le 12$, where the shift uses the epoch
radial velocity, but included for $\grvsext > 12$, where it uses the
multi-transit value (Table~\ref{tab:cu6spe_maglimits}).
$^{b}$ Included only for the stars assumed to be emission-line stars
(\texttt{fraction\_emission\_lines} $> 0.4$), whose combined spectrum is
built from these transits and remains in the barycentric frame
(Sect.~\ref{sec:meanspectra}); for all the other stars the detection is
considered spurious and the transit is excluded.
$^{c}$ Excluded from the combined spectrum as well, a cross-correlation
failure being taken to indicate a poor spectrum.
$^{d}$ Published in \texttt{rvs\_epoch\_parameters\_double}, without
invalidation.
$^{e}$ The epoch \vbroad\ of the two components
(\texttt{vbroad\_primary}, \texttt{vbroad\_secondary}) are free parameters
of the global multi-epoch fit and are therefore identical at all the
transits of the source (Sect.~\ref{sec:vbroad_measurement}); no separate
multi-transit \vbroad\ is produced, the epoch values already being
source-level quantities.
$^{f}$ The single-lined transits of the assumed SB2: their radial
velocities, and their \vbroad, are computed but set invalid internally by
\texttt{TodCorLight}.
$^{g}$ \vbroad\ has no contamination reason of its own: it inherits the
radial velocity invalidation through \texttt{invalid\_rv} (bit 0), at
stage P when the radial velocity was invalidated in P and at stage PP when
it was invalidated in PP.}
\end{table*}

The bookkeeping of these exclusions can be followed in the archive. The
fields \texttt{ccd\_is\_valid}, \texttt{ccd\_invalid\_reason}, and
\texttt{ccd\_status} of \texttt{rvs\_transit\_description} are arrays with
one element per CCD spectrum, so that a transit can have, for example, one
valid and two removed CCD spectra; a transit is lost only when all its CCD
spectra are removed, but it keeps its entry in
\texttt{rvs\_transit\_description} and remains counted in the total number
of transits of the source (\texttt{nb\_transits\_total} in
\texttt{all\_source\_rvs}). The transits surviving the exclusions of
levels (i) and (ii) are counted, per product, in \texttt{rv\_nb\_transits},
\texttt{grvs\_mag\_nb\_transits}, and \texttt{vbroad\_nb\_transits}. The
difference with respect to \texttt{nb\_transits\_total} can therefore be
traced back, transit by transit, through the reasons recorded in
\texttt{rvs\_transit\_description}, complemented, for \grvs\ and
$v_{\rm broad}$, by the product-specific epoch invalidations, which differ
between the two: for \grvs, the deblended and the background-contaminated
transits are excluded, whereas for $v_{\rm broad}$ the deblended transits
are excluded but the background-contaminated ones are kept, the main
additional exclusion being the values below $4.5$~\kms\
(Table~\ref{tab:epoch_vbroad_invalidreason}). None of these transits is
excluded from \vr\ (Sects.~\ref{sec:multigrvs}
and~\ref{sec:multivbroad}).

The validity flags and invalidation reasons are assigned to the three
principal astrophysical products (the radial velocities, the broadening
velocities, and the $G_{\rm RVS}$ magnitudes) at both the epoch and the
source level, following the same flagging scheme (a validity flag
accompanied by a bit-encoded invalidation reason).
The invalidation criteria are, however, defined separately at each level:
some act at the source level and then apply to all the epochs of the
source (e.g. the \texttt{hot\_star} criterion, based on the template
temperature of the star), others act on individual epochs, and criteria
carrying the same name may rely on different definitions at the two levels
(e.g. the outlier-probability criterion, whose epoch-level implementation
is described in Sect.~5 of \citet{DR4-DPACP-240}, and whose source-level implementation
is described in Sect.~\ref{sec:invalidmeanrv}, in Appendix~\ref{app:outlier_probability} and in \cite{DR4-DPACP-233}. 
The invalidation reasons are populated also for the sources and epochs for
which the parameter was not computed at all, a dedicated bit indicating in
that case that no value was produced; the statistics quoted in this paper
always refer to the measurements that were actually computed. The spectra
are never invalidated: their quality can be assessed through their
signal-to-noise ratio and dedicated quality flags
(Sect.~\ref{sec:spectra}). 

In total, the pipeline produced source radial velocities for
250\,019\,611 sources (84\,672\,577 of which are flagged as valid),
$v_{\rm broad}$ for 7\,139\,909 sources (2\,594\,988 valid), and
$G_{\rm RVS}$ magnitudes for 230\,201\,075 sources (130\,282\,133 valid).
In addition, about 250 million combined spectra and 7 billion epoch
spectra are published (Sects.~\ref{sec:meanspectra}
and~\ref{sec:epochspectra}), of which about 40\% and 83\%, respectively,
have $\mathrm{S/N} < 1$ (\texttt{rvs\_spec\_sig\_to\_noise} for the combined
spectra, \texttt{expected\_sig\_to\_noise} for the epoch ones).
The fraction of valid to produced measurements as a function of magnitude,
and the dominant invalidation criteria, are shown in
Fig.~\ref{fig:FractionValidAttempted} and discussed in the corresponding
sections. All the values, valid and invalid, are published in the
\texttt{all\_source\_rvs} table, whereas only the valid ones enter
\texttt{gaia\_source} (Sect.~\ref{sec:pubmeanrv}).

The validation and invalidation procedures described in this paper
concern the RVS products alone. In addition, before publication, the
entire \gaia\ DR4 catalogue (gathering the products of all the DPAC processing
pipelines, not only those of the RVS) underwent an independent,
catalogue-wide validation campaign, performed once the whole DPAC
processing was completed; its methods and results are described in
\citet{DR4-DPACP-215}.

\begin{figure}[ht!]
\centering
\includegraphics[width=\hsize]{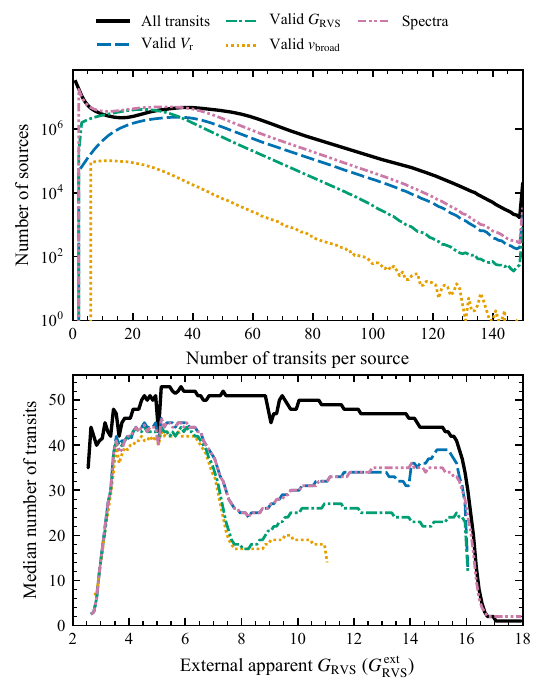}
\caption{Statistics of the RVS transits per source. \textit{Top:}
distribution of the number of transits per source, for all the available
transits of the input sources (black) and for the transits actually used
to compute the final validated products (colours): radial velocity (\vr),
broadening velocity ($v_{\rm broad}$), \grvs\ magnitude, and published
combined spectra (which are never invalidated; combined spectra with a low
number of transits typically have $\mathrm{S/N} < 1$). Sources with more
than 150 transits are accumulated in the last bin of the histogram. \textit{Bottom:}
median number of transits per source as a function of \grvsext, computed
in 0.1~mag bins containing more than three sources, for the same samples (the valid $v_{\rm broad}$ are
restricted to $\grvsext \le 11$). The features of both panels (the spike at a single available transit, the gap between the available and valid
samples, the drop in used transits at $\grvsext \sim 7$--9, and the rise of the used \vr\ transits at $\grvsext \sim 14$) are discussed in
Sect.~\ref{sec:postproc}.}
\label{fig:transit_distribution}
\end{figure}

 Figure~\ref{fig:transit_distribution} provides an overview of the data volume and the impact of the pipeline validation filters on the number of transits per source. The top panel displays the global transit distribution. In the raw all-transit distribution (solid black line), the broad peak around $\sim$40 transits reflects the nominal \gaia\ scanning law, whereas the prominent spike at a single available transit is heavily dominated by faint sources limited by onboard processing priorities. The filtering effect is highly apparent when comparing this raw input to the final validated products (coloured lines). 

 The vertical gap between the available and valid samples at low transit numbers illustrates the high invalidation rate for poorly observed targets. Additionally, the horizontal shift between the available and used transits quantifies the internal exclusion of corrupted or low-quality epoch spectra prior to combination (Sects.~\ref{sec:ccdspectra}, \ref{sec:epochrvinvalid}, \ref{sec:epoch_grvs_invalidation}, and \ref{sec:invalid_epochvbroad}). 

The bottom panel of Fig.~\ref{fig:transit_distribution} illustrates how this transit attrition behaves as a function of the source brightness (\grvsext). While the median total number of observed transits stays around 50 over most of the magnitude range, the number of used transits drops significantly to $\sim$17--25 around $\grvsext \sim 7$--$9$. This drop occurs at the transition from 2D to 1D acquisition windows: for these bright stars, spurious detections produced by structures in the PSF wings are recorded as additional sources, and their 1D windows overlap with those of the genuine bright sources. As a result, the deblending of the overlapping windows fails and the affected transits are excluded (with \texttt{ccd\_invalid\_reason} = 29 in \texttt{rvs\_transit\_description}, by far the most frequent cause of removal in the whole processing (Table~\ref{tab:TDinvalidreason})) which is why so many transits are lost in this specific magnitude range. The number of used transits recovers beyond $\grvsext \sim 9$, where such spurious detections become rare. The brightest sources ($\obgrvs \le 7$) are instead observed in 2D (WC0) windows, which are never truncated and therefore never deblended; thus, they are not affected by deblending-failure exclusions. Fewer transits survive for $v_{\rm broad}$ and \grvs\ than for \vr\ because of the additional exclusion of deblended and contaminated transits (Sects.~\ref{sec:multigrvs} and~\ref{sec:multivbroad}).

At the fainter end, the rise in the number of used \vr\ transits around $\grvsext \sim 14$ is due to the $3\times3$ box-car smoothing applied during deblending to sources fainter than $\grvsext = 14$ (step~9 of Sect.~\ref{sec:ccdspectra}). This smoothing reduces the deblending noise and improves its success rate, meaning fewer spectra are discarded for deblending failures. Finally, the source spectra, in contrast, are never invalidated (Sect.~\ref{sec:spectra}); all published combined spectra are included here. They are therefore not subject to the parameter-level invalidation criteria, although the number of combined transits still reflects the CCD-level exclusions applied when producing the spectra (Sect.~\ref{sec:meanspectra}). Together, these features drive the magnitude dependence of several invalidation criteria discussed throughout this paper.

Two further features of Fig.~\ref{fig:transit_distribution} deserve a
comment. First, in the top panel, the distributions of the used transits
are shifted towards lower values with respect to that of the available
transits, the shift being larger for the products that exclude more
transits: the mode is at about 35 transits for \vr, 23 for \grvs\ (which
additionally excludes the deblended and background-contaminated
transits), and 12 for $v_{\rm broad}$. Note that the black and the coloured curves are histograms of different
quantities (the transits available per source and the transits actually
combined) and not of the same quantity for nested samples: a source with
40 available transits contributes to the black curve at 40 and to the
\grvs\ curve at about 23. This is why a coloured curve can locally exceed
the black one, as the valid \grvs\ and the spectra curves do around
$\sim$20 transits, where the shift accumulates sources that the black
distribution counts at higher transit numbers. Second, the
combined spectra follow the same transit exclusions as \vr\ but undergo no
invalidation; this is why, in the bottom panel, combined spectra with only
two transits persist down to $\grvsext \sim 17$--18, while none is built
from a single transit (Sect.~\ref{sec:meanspectra}).

\section{Production of the RVS spectra}\label{sec:spectra}

This section describes the procedure used in the pipeline to obtain the
RVS spectra published in \gaia\ DR4. The first step consists of processing all
the CCD spectra obtained during the 66 months covering the \gaia\ DR4 timeline.
This is mostly performed in the FullExtraction stage, where approximately
27 billion CCD spectra were processed. The resulting cleaned and
calibrated CCD spectra are the input from which all the RVS
products are derived: grouped by \texttt{source\_id}, they are provided
to the STAMTA stage, where they are used to compute not only the
published spectra, but also the epoch and source radial velocities
(Sect.~\ref{sec:rv}), the $G_{\rm RVS}$ magnitudes
(Sect.~\ref{sec:grvs}), and \texttt{vbroad} (Sect.~\ref{sec:vbroad}).
In STA, the CCD spectra of each transit are combined to produce the
epoch spectra (\texttt{rvs\_epoch\_spectrum} in the \gaia\ DR4 archive), while
in MTA, all the CCD spectra of a given star are combined to produce the
source spectra (\texttt{rvs\_mean\_spectrum} in the \gaia\ DR4 archive).
During this processing, about 8 billion CCD spectra are invalidated and
excluded from further steps; because the CCD spectra feed every product,
these exclusions propagate to all of them. The individual CCD spectra
are not published; however, information regarding whether they were
invalidated, along with the corresponding invalidation reasons, is
stored in the table \texttt{rvs\_transit\_description}. This table also
stores the status of the valid CCD spectra (see
Table~\ref{tab:TDccdstatus} and Table~\ref{tab:TDinvalidreason}).

\subsection{Processing the CCD spectra}\label{sec:ccdspectra}

The outputs of this step are: 1) cleaned and wavelength-calibrated CCD spectra, 2) an epoch $G_{\rm RVS}$ magnitude derived from the transit flux,
3) emission-line detection flags for the transits, and 4) detailed processing and validation information stored in the \texttt{rvs\_transit\_description} table, including treatment flags, validation status, and invalid-reason indicators (Appendix~\ref{sec:appendix_ccd}).

Each RVS transit consists of up to three CCD spectra (see Fig.~1 of \citet{Sartoretti18}). During the FullExtraction stage (see Appendix~\ref{app:pipeline}), the RVS spectra are cleaned and calibrated, and prepared for the STAMTA stage, where the astrophysical information of the star is extracted. 

The data are processed in short batches of about $4000$ TDI periods ($\sim 3.9$~s). Within each batch, the CCD spectra are processed independently, except in a few specific modules that require combined information: cosmic ray removal and emission-line detection use the other CCD spectra from the same transit, the deblending module relies on the spectra of adjacent blended sources, and the BiasNu correction depends on the preceding spectra macrosamples read out in the same column.

During the FullExtraction workflow, the relevant information on the processing status of each CCD spectrum is stored as flags in the field \texttt{ccd\_status} of the \gaia\ archive table \texttt{rvs\_transit\_description} (see Table~\ref{tab:TDccdstatus}). During this stage, spectra deemed invalid are removed and have their invalid reason recorded in the field \texttt{ccd\_invalid\_reason} (see the Pre-processing and Full Extraction reasons in Table~\ref{tab:TDinvalidreason}).

The Processing steps include:

0. FullExtraction begins with a Preprocessing step, in which the astrometric information (the source coordinates from a preliminary run (version 4.1) of the Astrometric Global Iterative Solution \citep[AGIS;][and \citealt{DR4-DPACP-208}]{Lindegren2012}, the On-Ground Attitude reconstruction (OGA3) of the spacecraft, and the \gaia\ ephemeris) is used to assign the field-of-view coordinates $(\eta, \zeta)$ to each spectral sample at the time it crosses the CCD fiducial line, and to compute the barycentric velocity correction associated with each spectrum, which is applied later (step 12).
Note that the transits of sources with unreliable
astrometry have already been excluded upstream, in the \texttt{SourceInit}
pipeline (Appendix~\ref{app:sourceinit}): specifically, sources for which
AGIS did not converge, those with fewer than five IDU-matched or five
astrometrically matched observations, and those identified as duplicates
by AGIS. These spectra are removed without an associated entry in the
\texttt{rvs\_transit\_description} table. During Preprocessing, spectra
are further excluded if the OGA3 attitude is unavailable
(\texttt{ccd\_invalid\_reason} = 3), if the field-of-view coordinates
could not be computed or are too uncertain, with an error on the
along-scan field angle $\sigma_\eta > 200$~mas, corresponding to a radial
velocity error of roughly 30~\kms, one mas along scan being equivalent to
about $146$~\ms\ (\texttt{ccd\_invalid\_reason} = 10),
or if they fall within the bad-data intervals recorded in
\texttt{gaia\_gap} (\texttt{ccd\_invalid\_reason} = 1, the second most
frequent cause of removal; Sect.~\ref{sec:observations}). Contaminant transits
from sources without RVS windows, selected in \texttt{SourceInit} with
$\grvsext \leq 18$~mag, are also identified. Finally, atmospheric
parameters are assigned to each star
(Appendix~\ref{sec:appendix_atmparams}).

1. Bias and bias non-uniformity correction: Bias and bias non-uniformity \citep{DR2-DPACP-29} are corrected using calibration coefficients. The flag on bit 13 in \texttt{ccd\_status} is activated when the correction is of lower quality, while the spectra with negative flux after the correction are excluded with \texttt{ccd\_invalid\_reason}=24, and those partly outside the CCD edges are excluded with \texttt{ccd\_invalid\_reason}=46. See Fig.~10 of \citet{Sartoretti18} for an example of a CCD spectrum before correction.

2. Saturation: Samples whose flux exceeds $50\,000$~ADU are flagged as saturated, and the corresponding \texttt{ccd\_status} flag (bit 20, Table~\ref{tab:TDccdstatus}) is set. In practice such pixels carry the numerical saturation value of the 16-bit encoding, $65\,535$~ADU, because the physical full well of a \gaia\ pixel, about $190\,000$~e$^{-}$ \citep{Prusti2016}, that is about $336\,000$~ADU with the gain of step 3, lies far above the numerical maximum: numerical saturation is always reached first, so the threshold flags by default every physically saturated pixel. Spectra with more than 40 saturated samples are removed, with the reason recorded in \texttt{ccd\_invalid\_reason} (reason 27 in Table~\ref{tab:TDinvalidreason}). See Fig.~2 of \citet{Sartoretti23} for an example of a saturated spectrum.

3. Transform flux into photoelectrons: The fixed CCD gain measured on ground ($\sim$1.8 ADU per electron, slightly different for each CCD; see Table~6.11 of the online documentation, \citealt{CU6-DR4-documentation}) is applied, and the dark current measured on ground is subtracted.

 4. Background subtraction:  The straylight background flux is removed using the associated ScatterMap (Appendix~\ref{app:scatter}), interpolated to the window position, time, and pixel sampling. Spectra are removed if they have \grvsext $\le$ 12 mag and total negative flux after background subtraction (\texttt{ccd\_invalid\_reason}=25), or if the background exceeds 100~e$^-$\,pixel$^{-1}$\,s$^{-1}$, or 40~e$^-$\,pixel$^{-1}$\,s$^{-1}$ with uncertainty greater than 0.4~e$^-$\,pixel$^{-1}$\,s$^{-1}$(\texttt{ccd\_invalid\_reason}=28). 

 5. Flux loss estimation: Flux loss outside the spectrum window is estimated using the line-spread function in the AC direction (LSF-AC) calibration model. The LSF-AC is measured over $\pm$2.5 pixels beyond the 10-pixel window and extrapolated to zero at $\pm$20 pixels. Using this extrapolated profile, the flux loss outside the window is typically around 5\%. This flux loss is taken into account when estimating the total spectrum flux by summing the flux within the window and the estimated lost flux.

 6. Cosmetic defects: Spectra from windows including columns affected by cosmetic defects (see Table~6.11 of the online documentation \citealt{CU6-DR4-documentation}) are flagged and removed with \texttt{ccd\_invalid\_reason}=31 set. 

7.  Contaminant background sources:  A nearby source expected to fall in the target window but having no RVS window of its own cannot be deblended, because deblending requires the contaminant to have a window of its own (step~9); its flux therefore remains in the target window and biases the measured magnitude. Such contaminants are searched for down to $\grvsext = 18$, within approximately 2500 AL by 20 AC pixels of the target window. Two flags are set in \texttt{ccd\_status} according to the contaminant magnitude: bit~15 (\texttt{isMissingPointBgContrib}) when it is brighter than the target plus 2 mag, and bit~16 (\texttt{faintPBGContribution}) when it lies between the target plus 2 mag and $\grvsext = 18$. In practice these contaminants are almost always fainter than the target, a brighter neighbour normally having been allocated a window of its own, which is also why their contribution to the measured flux is modest. Since no contaminant fainter than $\grvsext = 18$ is considered, bit~16 cannot be set for targets fainter than $\grvsext = 16$, which is why it becomes increasingly rare towards the faint end of the FAINT sample (Table~\ref{tab:TDccdstatus}).
These flags do not remove the spectrum: neither of them invalidates the
radial velocities, and only bit~15 invalidates the epoch \grvs\ magnitude
and thereby excludes the transit from the multi-transit \grvs\ combination
(Sect.~\ref{sec:multigrvs}). Contamination by sources lying farther from
the target than this limit is treated independently in step~13.

 8. Cosmic ray removal and spectra extraction: Cosmic rays are removed from both 2D (WC0) and 1D  (WC1) windows. Saturation flags are cleared if the affected pixels are corrected. Spectra with 100 or more cosmic-ray-affected samples or more than 40 saturated samples are removed, with \texttt{ccd\_invalid\_reason}=50. 
 2D windows are optimally collapsed into 1D spectra if no saturated pixels are present; otherwise, a simple AC sum is applied. See Fig.~1 of \citet{Sartoretti18}  for a visualisation of 2D and 1D windows.

9. Deblending: Blended spectra are defined operationally as spectra whose windows are truncated due to overlaps with nearby sources during the onboard window allocation. An example of two overlapping windows is shown in Fig.~7 of \citet{Cropper2018}. Spectra obtained in truncated windows are processed through a deblending procedure, and the flags \texttt{isDeblended} (Bit~0) or \texttt{isReblended} (Bit~3) are set in \texttt{ccd\_status}. The detailed deblending procedure is described in \citet[Section~2.5]{EDR3-DPACP-121} and \citet{DR3-DPACP-154}.

WC0 (2D) windows are never truncated. Nevertheless, when a WC0 window overlaps with another window, the corresponding blending flags (Bit~8 or Bit~9: \texttt{wc0\_blended\_with\_wc0} or \texttt{wc0\_blended\_with\_wc1}) are set in \texttt{ccd\_status}, although no deblending is applied. The spectra flagged as \texttt{wc0\_blended\_with\_wc0} are excluded from per-source parameters in the Multi-Transit Analysis (MTA) stage, 
with \texttt{ccd\_invalid\_reason} = 81 (see Table~\ref{tab:TDinvalidreason}).

If a nearby contaminating source does not have an assigned window, no truncation occurs and no deblending is performed. In such cases, contamination is indicated in \texttt{ccd\_status} through the flags described in Point~7 (Contaminant background sources), and if the source is relatively bright, the target spectrum is excluded (see Point~13).

A $3 \times 3$ boxcar smoothing is applied during deblending for the
spectra of sources with $\grvsext > 14$ (Bit~10 set in
\texttt{ccd\_status}). The smoothing reduces the noise amplified by the
deblending, at the cost of a degraded spectral resolution; it is applied
only to the truncated (deblended) portion of the window, so that the
affected CCD spectrum has a degraded resolution in the deblended region
and the nominal resolution elsewhere (see Fig.~6.7 of the online
documentation, \citealt{CU6-DR4-documentation}, for an illustration).
For this reason, the smoothing is restricted to the faint sources, for
which the noise reduction outweighs the resolution loss. Note that,
because the deblended regions fall at different spectral positions in
different transits, the combined spectra built from these CCD
spectra can have an effective resolution that varies along the wavelength
axis (see also Sect.~\ref{sec:spectra_issues}).

 Individual poorly
deblended samples are flagged, and if more than 300 samples are affected,
the spectrum is rejected (\texttt{ccd\_invalid\_reason} = 91). Spectra for
which the deblending procedure fails entirely, or which are poorly
deblended as indicated by the reciprocal condition number of the
deblending matrix, are discarded with \texttt{ccd\_invalid\_reason} = 29,
the most frequent cause of rejection.

10. Wavelength calibration: Trended wavelength coefficients are applied to the field angles, and the spectra are trimmed to $846$--$870.5\,\mathrm{nm}$ to remove the low-signal wings. A small margin of $0.5\,\mathrm{nm}$ is deliberately retained on the red edge; this accommodates the radial velocity shift when the individual CCD spectra are later interpolated to the rest frame (which strictly spans $846$--$870\,\mathrm{nm}$) prior to combination, thereby preventing the loss of valid data at the boundary.

11. Flux calibration: The total CCD flux is calculated by summing the spectral samples between $846$ and $870\,\mathrm{nm}$, i.e. excluding the $0.5\,\mathrm{nm}$ margin retained on the red edge in the previous step. Before summation, any flagged samples (e.g. those saturated, affected by cosmic rays, or poorly deblended) are replaced by the median of the valid samples. The result is then corrected for flux loss (see Step 5) and divided by the 4.4\,s exposure time to yield the measured CCD flux, $f_{\rm meas}^{\rm CCD}$. 

This measured flux is then calibrated to the assumed global GRVS zero-point, $ZP_{\rm GRVS}$ (Sect.~\ref{sec:calibration}), using the observation-specific zero-point, $ZP_{t_{\rm obs}}$. This step corrects for instrumental effects that depend on the specific CCD, the field of view (FoV), and the time of the observation (see Sect. 4.1 in \citet{Sartoretti23} for a description of how $ZP_{t_{\rm obs}}$ is obtained). The final calibrated GRVS flux for the CCD, $f_{\rm GRVS}^{\rm CCD}$, is calculated as
\begin{equation}
    f_{\rm GRVS}^{\rm CCD} = f_{\rm meas}^{\rm CCD} \times 10^{\,0.4 \, (ZP_{\rm GRVS} - ZP_{t_{\rm obs}})}.
\end{equation}

12. Shift to the solar barycentric frame: The wavelength grid of
each spectrum is shifted using the barycentric radial velocity correction
computed during Preprocessing (step 0), transforming it from the
\gaia-centric frame to the solar-system barycentric frame. The correction
is computed following the scheme described in Sect.~3.4.6 of the online
documentation \citep{CU3-DR4-documentation}. 
This correction removes from the measured radial velocities the
contribution of the motion of \gaia\ itself, dominated by the
$\sim$30~\kms\ orbital velocity of the spacecraft around the solar-system
barycentre. Only the component of the spacecraft velocity along the
direction of the observed source is relevant: the correction is therefore
obtained by projecting the \gaia\ velocity vector, provided by the \gaia\
ephemeris in the BCRS, onto the line of sight of the source at the time of
the observation. Because this projection depends on the viewing direction,
a single correction computed for the centre of the field of view (defined
by the spacecraft attitude) would leave residual errors of up to
$\sim$200~\ms\ for sources at the field edges. In the RVS processing, the
correction is instead computed for the position of each individual source,
reducing the residual uncertainty to the order of 1\,cm\,s$^{-1}$. 
The barycentric velocity correction is stored in \texttt{rvs\_epoch\_parameters\_single} and \texttt{rvs\_epoch\_parameters\_double}.

13. Contamination flags: Contamination by a nearby bright source
(including sources farther from the target than the limit defined in
Step 7) is flagged when the following three conditions are met:
(a) the contaminant is brighter than the target, with an absolute
along-scan (AL) difference $< 1000$ pixels and an absolute across-scan
(AC) difference $\le 10 \exp(0.13 \, \Delta_{\rm mag} + 1.3)$ pixels,
where $\Delta_{\rm mag} = G_{\rm RVS}^{\rm ext,\,target} -
G_{\rm RVS}^{\rm ext,\,contaminant} > 0$;
(b) the measured epoch magnitude \grvsepoch\ (Sect.~\ref{sec:epochgrv})
is valid (not null) and $\le 14$~mag; and
(c) the epoch magnitude is anomalously bright compared to the external
magnitude of the target: $\grvsepoch - G_{\rm RVS}^{\rm ext,\,target}  < T(\grvsext)$, where the threshold $T$ is negative (i.e. the transit flux
exceeds the flux expected for the source by more than $|T|$~mag).\\
This transit-level contamination model is an epoch-level adaptation of the
source-level model described in Sect.~4.3.3 of \citet{Katz2023}. While the
filter is applied during the \gaia\ DR4 data reduction using \gaia\ DR4 measurements,
the mathematical model itself was calibrated using data from a preliminary
test run. This preliminary dataset was used to correlate
target--contaminant spatial separations (AL and AC) and magnitude
differences ($\Delta_{\rm mag}$) with the shifts between transit and
median radial velocities to define the contamination thresholds. For this
calibration, candidate contaminated transits were defined as those
exhibiting radial velocity shifts $> 100$~\kms.\\
The check requires $\grvsepoch \le 14$~mag (condition b) because, at
fainter measured fluxes, the single-epoch magnitudes are too imprecise for
reliable thresholding. Note that this is a cut on the measured
epoch magnitude, not on the magnitude of the source: a transit of a
fainter source ($\grvsext > 14$) can still be flagged if the contaminating
flux brings its measured epoch magnitude above the limit, which is precisely the signature the filter looks for.\\
For sources in the range $10 \le \grvsext \le 14$~mag, the threshold
$T(\grvsext)$ is defined by a cubic polynomial with coefficients
$a_3 = -1.95851691 \times 10^{-2}$,
$a_2 = 6.20258334 \times 10^{-1}$,
$a_1 = -6.62805202$, and
$a_0 = 2.37058799 \times 10^{1}$.
For stars outside this range, the threshold is fixed to the polynomial
boundary values: $T = -0.1339760$ for $\grvsext < 10$ and
$T = -1.2579189264$ for $\grvsext > 14$.\\
Spectra flagged as contaminated by this procedure have bit~12 (\texttt{isBrightContaminated}) set in \texttt{ccd\_status}; they are invalidated during the MTA processing and assigned $\texttt{ccd\_invalid\_reason} = 78$ (see Table~\ref{tab:TDinvalidreason}). Consequently, they are excluded from the computation of the per-source parameters, but they are retained in the epoch data, where they are explicitly flagged as invalid (marked with a "P" in the invalidation tables).

14. Emission line detection:
For sources with \grvsext $\le 13$, emission lines in the CCD spectra are detected using a deep-learning approach. For each CCD spectrum, the probability that it originates from an emission-line star is estimated and stored in the \texttt{els\_probability} field (\texttt{rvs\_epoch\_parameters\_single}). At the transit level, the boolean flag \texttt{emission\_lines} is set to \texttt{true} if $\texttt{els\_probability} \ge 0.5$ in at least two of the available CCD spectra. This per-transit information is subsequently aggregated to compute the total fraction of emission-line transits for the source (\texttt{fraction\_emission\_lines} in the \texttt{gaia\_source} and \texttt{all\_source\_rvs} tables). A source is definitively classified as an emission-line star if this fraction exceeds 0.4 \citep[for full details, see][]{DR4-DPACP-239}. Finally, during this step, spectra exhibiting artificial jumps are flagged for later removal ($\texttt{ccd\_invalid\_reason} = 62$), and those with significant detected gradients are flagged using bits~25 and 26 of the \texttt{ccd\_status} flag (see Table~\ref{tab:TDccdstatus}).

 15. Normalisation: The CCD spectra are normalised by dividing the flux array by a pseudo-continuum, which is modelled differently depending on the magnitude of the star and the associated template \teff, as well as on the flux recorded in the spectrum. The type of normalisation applied is stored in \texttt{ccd\_spectrum\_status}. The normalisation process is illustrated in Fig.~6.10 of the online documentation \citep{CU6-DR4-documentation} and described in Sect.~2.4 of \citet{DR4-DPACP-240}. Spectra of stars with \grvsext $\le 12$ and negative median flux (after background subtraction) are removed from the pipeline (\texttt{ccd\_invalid\_reason} = 24, 25, or 26). For fainter stars, a flux offset is applied to match the expected flux (\texttt{ccd\_status}, bit 23). Spectra are then normalised using a pseudo-continuum estimated either from the template (\texttt{ccd\_status}, bit 22), a polynomial fit, or the median flux (\texttt{ccd\_status}, bit 24). The latter is used for the vast majority of spectra (those with a median flux level $<30~\mathrm{e^-}$ per CCD in the $4.4$~s exposure, the flux of a star with \grvsepoch$\approx 11.7$) and for cool stars with possible TiO bands. Consequently, the typical positive gradient caused by TiO bands in these stars is not mitigated by the normalisation. Spectra with detected emission-lines are not normalised.

 16. Systematic and astrometric corrections:  The final processing step for the CCD spectra takes place in the STA stage. This involves a correction to mitigate a magnitude dependent and a time-dependent bias observed in the radial velocity values, which is achieved by shifting the wavelength grid of the spectra in a manner similar to the barycentric velocity correction. This systematic correction is estimated by comparing the radial velocities determined by STA in a preliminary dry run with values from the literature as described in Appendix.~B.3 of \citet{DR4-DPACP-240} and it is applied to all CCD spectra and stored in the \texttt{rv\_systematic\_corr} field within the \texttt{rvs\_epoch\_parameters\_single} table.

Furthermore, an additional correction (which is not stored) is applied exclusively to the spectra of approximately 1.5 million
stars assumed to be astrometric binaries, which are processed in the NSS
mode. The orbital models of these stars were produced by a dedicated,
preliminary run of the Non-Single-Star (NSS) astrometric pipeline, distinct from the
final NSS run performed for \gaia\ DR4; the selection criteria of the stars are described in Sect.~2.2 and
Appendix~A of \citet{2024A&A...686L...2G}. For these sources, the pipeline uses the
orbital motion from this preliminary astrometric solution to compute a
correction to the field angle $\eta$. The spectra are shifted accordingly
\citep[for further details, see Sect.~3.3.1 of][]{DR3-DPACP-164}. We
stress that this correction removes only the artificial wavelength shift
induced by the astrometric displacement of the photocentre on the focal
plane; the physical line-of-sight Doppler shift due to the orbital motion
remains in the spectra, and is measured downstream by the LIA analysis
(Sect.~\ref{sec:lia}). As a consequence of using the preliminary solutions,
some of these candidates were not confirmed as astrometric binaries in the
final NSS run and have no entry in the \texttt{nss\_two\_body\_orbit}
table of the \gaia\ DR4 archive (see also Sect.~\ref{sec:lia} and \citealt{DR4-DPACP-236}).

For each CCD spectrum, the uncertainty per sample is computed under the assumption of Gaussian errors. It involves adding in quadrature and then taking the square root of several measurements: Poisson noise, readout noise, bias non-uniformity noise (including common baseline, flush, and glitch), straylight background, and dark current (measured on-ground).
CCD spectra invalidated during the aforementioned steps are excluded from further processing and are not propagated downstream, although their invalid reason is recorded in the \texttt{rvs\_transit\_description} table.

17.  During the MTA stage, the transits that are unsuitable for the multi-transit combination are identified: the corresponding entries in the \texttt{rvs\_transit\_description} table are flagged as invalid, with the cause recorded in \texttt{ccd\_invalid\_reason} (the MTA codes 71--81 of Table~\ref{tab:TDinvalidreason}). These transits are excluded only from the multi-transit combinations: they keep their epoch products (in particular, their epoch spectra and their epoch radial velocities, computed in STA) which are published, flagged as invalid where relevant (Sect.~\ref{sec:postproc}).

\subsection{Production of the epoch spectra: \texttt{rvs\_epoch\_spectrum}}\label{sec:epochspectra}

In the STA stage, the available CCD spectra belonging to the same transit
are combined to produce the epoch spectra, whose properties and validation
are described in detail by \citet{DR4-DPACP-240}. Typically, a transit contains three CCD spectra; however, this number may be lower, as some CCD spectra may no longer be available if they were excluded during one of the processing steps described in the previous section (see Sect.~\ref{sec:ccdspectra}).

To produce the epoch spectra, the fluxes and squared uncertainties of the individual CCD spectra (processed as described in the previous section) are linearly interpolated onto a fixed, uniform wavelength grid. This grid comprises 961 spectral elements, spanning the range of 846--870~nm with a constant step size of 0.025~nm.

For each wavelength bin, the combined flux is computed as the simple
average of the interpolated fluxes of the valid contributing
samples: samples masked in the CCD spectra (due to cosmic rays,
saturation, bad deblending, or edge effects) are excluded from the
average. Denoting $n_s$ the number of valid contributing samples in a given
bin ($n_s$ may therefore be smaller than the number of combined CCD
spectra), the flux uncertainty of the bin is computed by propagating the
uncertainties of the contributing samples, as the square root of the sum
of their squared interpolated uncertainties divided by $n_s$. If no valid
sample is available in a bin ($n_s = 0$), the combined flux is assigned a
Not-a-Number (NaN) value. Following this combination, the resulting epoch
spectrum is renormalised by dividing the fluxes by their median value.

In the \gaia\ DR4 archive, the epoch spectra (\texttt{rvs\_epoch\_spectrum}) are
accessible via the DataLink protocol, as are all the epoch products and
the combined spectra of this paper; instructions on how to access and
download the DataLink data are given in \citet{DR4-DPACP-209} and
\citet{CU9-DR4-documentation}. In accordance with the \gaia\ DR4 policy, all
7 billion spectra are provided; however, approximately 83\% have an
S/N $< 1$. Users may therefore find it useful to assess the expected
quality of the epoch spectra of a given star before downloading them. The
\texttt{has\_epoch\_rvs} field of the \texttt{all\_source\_flags} table
indicates whether at least one epoch spectrum is published for the source
and, through its value (1 to 3), the expected signal level, based on the
magnitude of the star (Sect.~\ref{sec:pubmeanrv}). In addition, a
first-order estimate of the
expected S/N of the epoch spectrum of a star of magnitude \grvs\ (given by
\texttt{external\_apparent\_grvs}, or \texttt{grvs\_mag} when a valid
value is available)
can be obtained from
\begin{equation}
    \mathrm{S/N} = \frac{S_s}{N_s} = \frac{S_s \sqrt{n_{\mathrm{ccd}}}}{\sqrt{S_s + S_{\mathrm{stray}} + \sigma_{\mathrm{RON}}^{2}}} \, ,
\end{equation}
where $N_s$ is the corresponding noise per sample and the signal per
sample, $S_s$, is given by
\begin{equation}
    S_s = 10^{-0.4 (\grvs - ZP_{\rm GRVS})} \frac{t_{\mathrm{exp}}}{n_{\mathrm{samp}}} \, .
\end{equation}
In these expressions, $ZP_{\rm GRVS}$ is the $G_{\rm RVS}$ zero point
(Sect.~\ref{sec:calibration}), $t_{\mathrm{exp}} = 4.4$\,s is the exposure
time for a single CCD, and $n_{\mathrm{samp}} = 1000$ represents the
approximate number of samples in a CCD spectrum. Additionally,
$S_{\mathrm{stray}} \approx 70\,\mathrm{e}^{-}/\mathrm{sample}$ is the
average straylight for a 1D window in a CCD,
$\sigma_{\mathrm{RON}}^{2} = 9\,(\mathrm{e}^{-})^{2}$ is the read-out noise variance, and
$n_{\mathrm{ccd}} = 3$ is the number of CCDs. (A more specific \texttt{expected\_sig\_to\_noise} 
is available in \texttt{rvs\_epoch\_parameters\_single}, but that requires accessing this table through the DataLink protocol).

The epoch spectra do not undergo post-processing.

\subsection{Production of the combined source spectra: \texttt{rvs\_mean\_spectrum}}\label{sec:meanspectra}

The combined source spectra are produced in the MTA stage. A transit
contributes when its epoch radial velocity is valid at stage P, since
that velocity provides the rest-frame shift; the full input rule is given in Table~\ref{tab:inclusion}. The spectra are produced by combining all the valid CCD spectra of these transits, cleaned, calibrated, and initially normalised as described in Sect.~\ref{sec:ccdspectra}, onto the same
uniform wavelength grid used for the epoch spectra: 961 spectral elements
spanning 846--870~nm with a constant step of 0.025~nm.

No combined spectrum at all is produced for the assumed SB2
binaries (\texttt{rv\_assumed\_sb2 = True} in \texttt{all\_source\_rvs}
and \texttt{gaia\_source}), 
for sources with a single valid transit, and, owing to a known software
issue in the pipeline, for the 31 sources whose
\texttt{fraction\_emission\_lines} is exactly 0.4. For all these sources the epoch spectra are nevertheless published.

Unlike the epoch spectra, which are provided in the barycentric frame, the
CCD spectra are generally shifted to the rest frame of the star before
being averaged. The origin of the radial velocity used for the shift is
recorded in the \texttt{combination\_method} field: a value of 1 indicates
that each CCD spectrum was shifted by the radial velocity of its own
transit, which is the typical case for the brighter stars
($\grvsext \le 12$), where the epoch measurements are precise; a value of
2 indicates that all the CCD spectra were shifted by the same constant
radial velocity, the source value stored in
\texttt{radial\_velocity\_single} of \texttt{all\_source\_rvs}; and a
value of 0 indicates no shift. The latter applies exclusively to the
assumed emission-line stars (\texttt{fraction\_emission\_lines} $> 0.4$),
for which no radial velocity is computed: their combined spectrum is
produced (even from CCD spectra flagged as emission-line transits,
\texttt{ccd\_invalid\_reason} = 77) but remains in the barycentric
frame. For all the other stars, the transits in which emission lines or
double lines were detected are considered spurious and excluded from the
combination.

Once shifted, the combined flux of each wavelength bin is computed as the
simple average of the valid interpolated samples of the contributing CCD
spectra, and their number, $n_s$, is recorded. As for the epoch spectra,
$n_s$ can be smaller than the number of combined CCD spectra because of masked
samples; in the combined spectra, this effect is strongest at the edges of
the wavelength range, which, because of the applied radial velocity
shifts, are not sampled by all the CCD spectra. The flux uncertainty of
each bin is the standard error on the mean (the standard deviation of the
contributing fluxes divided by $\sqrt{n_s}$), so the flux errors typically
increase towards the edges of the spectrum, where $n_s$ is lower. 
The signal-to-noise ratio of the spectrum, published as
\texttt{rvs\_spec\_sig\_to\_noise} in \texttt{gaia\_source} and
\texttt{all\_source\_rvs}, is defined as the median of the
flux-to-flux-error ratio over the bins of the spectrum; it is set to null
when this median is negative, which can occur for some very faint spectra
(516\,213 sources).

After the combination, a second normalisation is applied, and the method
used is recorded in the \texttt{normalisation\_method} field. For the rare
assumed emission-line stars, the spectrum is divided by a pseudo-continuum
obtained from a polynomial fit. For the vast majority of the spectra, a
degraded normalisation is applied, as for the epoch spectra: the combined
fluxes and their errors are divided by the median flux of the spectrum.
The CCD spectra having already been divided by their own median (step 15 of
Sect.~\ref{sec:ccdspectra}), this median is expected to be close to unity.
For very noisy spectra it can instead come out close to zero, and dividing
the fluxes and their errors by such a small value inflates both, so that the
normalised spectrum can span several hundred in either direction. When the
median flux is negative, which happens for some very faint spectra, the
spectrum is left unnormalised and the method is recorded as `median
negative flux', a strong indicator of poor quality.

\begin{figure}[ht!]
\centering
\includegraphics[width=\hsize]{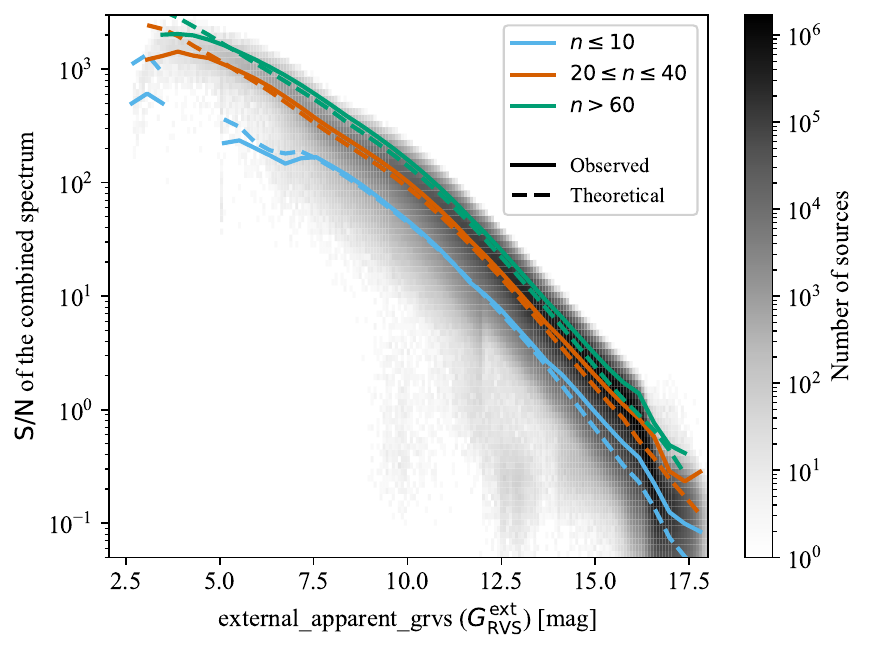}
\caption{Signal-to-noise ratio of the combined spectra
(\texttt{rvs\_spec\_sig\_to\_noise}) as a function of \grvsext. The grey
map shows the source density (logarithmic scale). The solid lines show
the median observed S/N for three ranges of the number of combined
transits, $n$, and the dashed lines the corresponding a priori
predictions described in the text. Medians are drawn only for the
0.4~mag bins containing at least 10 sources; sources with S/N below the
displayed range are not shown but are included in the statistics.}
\label{fig:spec_snr}
\end{figure}

Approximately 250 million (250\,022\,156) combined spectra are published
in \gaia\ DR4, about 40\% of which have $\mathrm{S/N} < 1$.
They are provided, as are the epoch spectra, via the DataLink protocol, and
their data model is similar to that of \texttt{rvs\_epoch\_spectrum}
(Sect.~\ref{sec:epochspectra}). The quality of a spectrum can be assessed
before downloading it through \texttt{rvs\_spec\_sig\_to\_noise},
available in both \texttt{all\_source\_rvs} and \texttt{gaia\_source}, or
more coarsely through the \texttt{has\_rvs} flag of
\texttt{all\_source\_flags}, which encodes the same information in four
classes (Sect.~\ref{sec:pubmeanrv}).
Figure~\ref{fig:spec_snr} shows the distribution of
\texttt{rvs\_spec\_sig\_to\_noise} (S/N) as a function of \grvsext: at
fixed magnitude, the S/N of the combined spectrum scales roughly with the
square root of the number of combined transits, so that well-observed
faint sources can reach a usable S/N. The theoretical S/N of a combined
spectrum can thus be estimated a priori by applying the relation of
Sect.~\ref{sec:epochspectra} (with \texttt{grvs\_mag} when a valid
value is available, and with \grvsext\ otherwise) scaled by
$\sqrt{n}$, where $n$ is the number of combined transits
(\texttt{combined\_transits} in \texttt{rvs\_mean\_spectrum}); the factor
accounting for the three CCD spectra of a transit is already included in
the per-transit relation.

\begin{figure*}
  \centering
  \includegraphics[width=\textwidth]{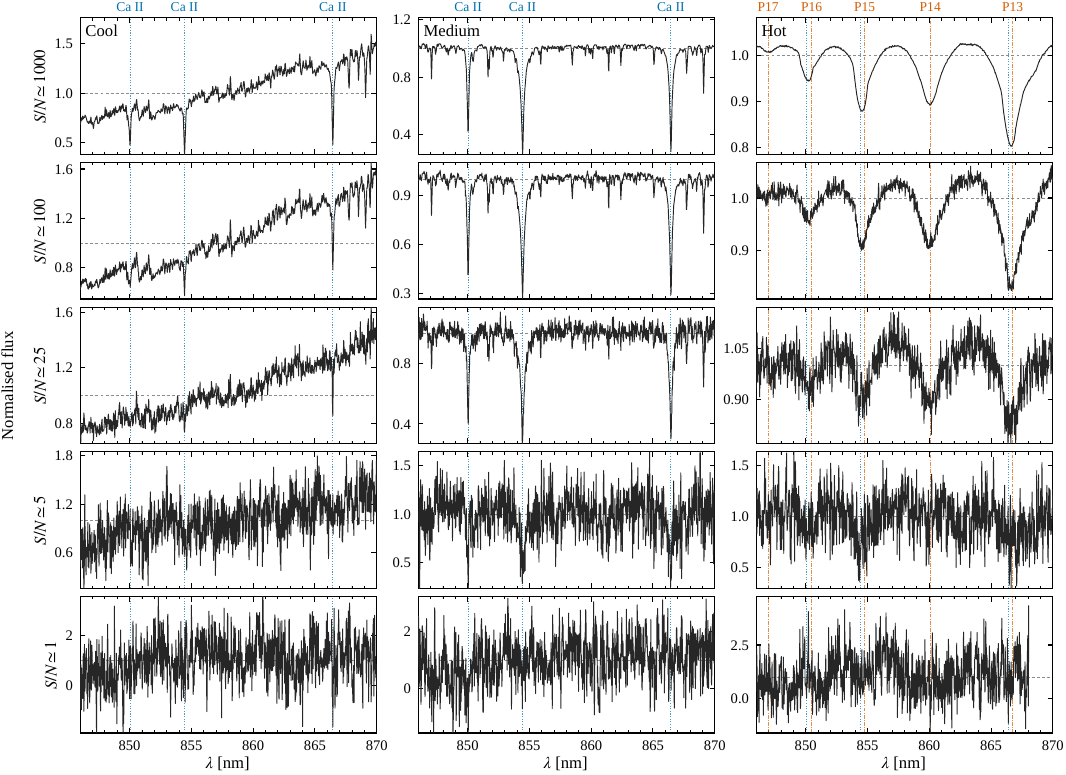}
  \caption{
  Examples of published combined RVS spectra, illustrating how the quality of the data depends on the signal-to-noise ratio (\texttt{rvs\_spec\_sig\_to\_noise}). Columns correspond to three effective-temperature regimes, from left to right: cool M-supergiants (\texttt{star\_teff}~$\simeq 3200$~K, \texttt{star\_logg}~$\simeq 0$), warm K-giants (\texttt{star\_teff}~$\simeq 4650$--$4750$~K, \texttt{star\_logg}~$\simeq 2.5$), and hot A-dwarfs (\texttt{star\_teff}~$\simeq 8500$--$9000$~K, \texttt{star\_logg}~$\simeq 4$). Rows correspond to decreasing S/N per pixel, from top to bottom: $\simeq 1000$, $100$, $25$, $5$, and $1$. All spectra are shifted to the rest frame and normalised by a pseudo-continuum, which for most of them is simply their median flux (Sect.~\ref{sec:ccdspectra}, step 15); the dashed horizontal line marks unity. The blue dotted vertical lines indicate the \ion{Ca}{ii} infrared triplet ($850.04$, $854.44$, and $866.45$~nm), and the orange dash-dotted lines indicate the \ion{H}{i} Paschen series (P13 to P17). The \ion{Ca}{ii} positions are also shown, unlabelled, in the hot-star column. The vertical scale is adjusted independently in each panel. The gap in the lower-right panel is due to a misalignment to the rest frame, explained in the text.}
  \label{fig:spec_examples}
\end{figure*}

The observed and predicted medians in Fig.~\ref{fig:spec_snr} agree over
most of the magnitude range, validating this a priori estimate. The main
deviation concerns the bright sources with few transits ($n \le 10$):
these are stars whose spectra were largely rejected during processing, and
whose surviving CCD spectra show an epoch-to-epoch scatter (and hence
empirical bin uncertainties) larger than the purely photonic noise
budget on which the prediction is based. At the faint end, where valid
\texttt{grvs\_mag} values are rare, the observed S/N slightly exceeds the
\grvsext-based prediction, indicating that the flux actually collected for
these sources is on average somewhat higher than implied by \grvsext.
Finally, a small fraction of sources lies well below the median trend
(including the extension at $\mathrm{S/N} < 1$ at intermediate
magnitudes); such spectra can be identified through their published S/N
and the quality flags described at the end of this section. Examples
of published combined spectra at different S/N levels and spectral types
are shown in Fig.~\ref{fig:spec_examples}. The figure also illustrates a property of the RVS wavelength domain that
is important for the velocity determination: in the hot stars, the
\ion{Ca}{ii} triplet is still present at $\teff \simeq 9000$~K, and each
of its components falls only $0.29$ to $0.45$~nm bluewards of P13, P15,
and P16, visibly deforming the blue wings of these Paschen lines, a blend that is a frequent source of template mismatch and of spurious
radial velocities (Sect.~\ref{sec:epochrvsingle}). The known issues
visible in the figure are discussed in Sect.~\ref{sec:spectra_issues}.

Finally, unlike the epoch spectra, the combined spectra undergo
post-processing. They are never invalidated, but three quality flags,
evaluated during post-processing, are stored in
\texttt{rvs\_mean\_spectrum}. The \texttt{is\_contaminated} flag is set
when the source is identified as contaminated by a relatively bright
neighbour during validation \citep[following the method of Sect.~4.3.3
of][]{Katz2023}; for these sources the radial velocity is also
invalidated (Sect.~\ref{sec:invalidmeanrv}). Note that the individual CCD
spectra flagged as contaminated during processing (Sect.~\ref{sec:ccdspectra},
step 13) have already been excluded from the combination. The
\texttt{invalid\_radial\_velocity} flag is set when the radial velocity of
the source is deemed invalid: in that case the spectrum is likely of poor
quality and, having been shifted with an unreliable velocity, incorrectly
aligned to the rest frame (Sect.~\ref{sec:spectra_issues}). The
\texttt{has\_spikes} flag is set when spurious structures, such as cosmic
rays or radiation tracks, are detected in the combined spectrum, using an
adaptation of the despiking algorithm originally developed for Raman
spectra by \citet{WhittakerHayes}.

\subsection{Known issues affecting the published spectra}\label{sec:spectra_issues}

The known issues affecting the epoch spectra are described in detail in
\citet{DR4-DPACP-240}. 
Because the mean spectra are derived from the same underlying CCD spectra, many of these single-epoch issues propagate into the combined data. The main features users should be aware of are the following. Low-amplitude undulations of the continuum can be present in the faint CCD spectra. These undulations are highly visible in faint epoch spectra; while combining data from multiple CCDs partially mitigates and washes out the effect, the residual undulations remain discernible in the combined spectra of many faint stars (see the bottom panels of Fig.~\ref{fig:spec_examples}). The physical origin of this effect is not definitively understood, but it is best considered a combination of several instrumental residuals, including biasNu effects and possibly crosstalk. 
Residual spurious structures (e.g. cosmic rays or radiation tracks that
escaped the cleaning) can also remain; their relative contribution is
larger in the epoch spectra, where only up to three CCD spectra are
averaged. For the mean spectra, an additional search for such structures
was performed in post-processing (flag \texttt{has\_spikes},
Sect.~\ref{sec:meanspectra}), but some residual artefacts remain. A third
family of issues is related to the normalisation of the CCD spectra
(Sect.~\ref{sec:ccdspectra}, step 15, and the second normalisation of the
combined spectra): the pseudo-continuum of hot stars can lie above unity (see Fig.~\ref{fig:spec_examples} right panel);
very noisy spectra can have extreme normalised values, the median used for
the normalisation being then close to zero (Sect.~\ref{sec:meanspectra});
spectra with a
negative median flux are left unnormalised (recorded as median negative
flux in \texttt{normalisation\_method}, a strong indicator of poor
quality); and the typical positive slope imprinted by the TiO bands in
M-type spectra is not mitigated by the degraded (median) normalisation (see Fig.~\ref{fig:spec_examples}, left panel).
Finally, two issues are specific to the mean spectra: since they are
combined in the rest frame, a poor radial velocity leads to a misaligned
combination: in the lower right panel of Fig.~\ref{fig:spec_examples},
for instance, an erroneous radial velocity ($\sim 861$~\kms) has shifted
the spectrum by $\sim 2.4$~nm towards the blue, leaving a gap at its red
edge; such cases can be identified through the \texttt{invalid\_radial\_velocity} flag. For these sources the epoch spectra remain usable: they are published in the barycentric frame, so users can shift and combine them with a velocity of their own choosing and recover the wavelength range lost in the published combination. The $3\times3$ boxcar
smoothing applied when deblending the spectra of faint sources
($\grvsext > 14$; Sect.~\ref{sec:ccdspectra}, step 9) degrades the
effective resolution of the corresponding combined spectra, in a way that varies along the wavelength axis since the deblended regions differ from transit to transit.

\section{Production of the radial velocities}\label{sec:rv}
\subsection{Production of the epoch radial velocities}\label{sec:epochrv}

The epoch radial velocities are measured during the STA stage (Appendix~\ref{app:stamta}), starting from the CCD spectra of each transit produced as described in Sect.~\ref{sec:ccdspectra}. Only the CCD spectra that have not been invalidated and removed during this earlier treatment reach the STA stage. Depending on these exclusions, a valid transit may contain one, two, or three usable CCD spectra; in practice, if all three CCD spectra are invalidated, the entire transit is completely discarded. The computation is limited to the BRIGHT sample ($\grvsext \le 14$; Sect.~\ref{sec:notation}).

Different methods are used depending on the nature of the spectra: one
module (TodCor) is dedicated to the analysis of double-lined spectra
(Sect.~\ref{sec:epochrvdouble}), while three modules treat the
single-lined spectra (Sect.~\ref{sec:epochrvsingle}). The Integrator
module then combines their results into a single epoch radial velocity
per transit, giving precedence to the TodCor solution when the transit is
identified as double-lined. The results are stored in the DataLink tables
\texttt{rvs\_epoch\_parameters\_single} and
\texttt{rvs\_epoch\_parameters\_double}, depending on whether double-lined
features are detected in the transit.

\subsubsection{Epoch radial velocity for double-lined spectra}\label{sec:epochrvdouble}

A double-lined spectrum is characterised by the presence of spectral
features originating from two distinct sources. While such composite
spectra are commonly produced by gravitationally bound systems, such as
binary or multiple stars, they do not strictly require a physical
association between the components: composite spectra can also result from
accidental source confusion along the line of sight and, because the
instrument records the two fields of view on the same focal plane, from
the superposition of unrelated stars from each field of view.

The detection and analysis of double-lined spectra is restricted to bright
stars ($\grvsext \le 12$) without detected emission lines. The method,
initially based on the two-dimensional TodCor approach of \citet{Zucker}
\citep[see][]{Sartoretti18}, has been significantly extended for \gaia\ DR4 to a
global multi-epoch formalism: all the transits of a source are fitted
together, with the radial velocities of the two components, $V_1$ and $V_2$, and
their flux ratio $\alpha$ derived at each transit, while the remaining
parameters are common to the source: the template pair and one broadening
velocity per component. Two competing hypotheses are evaluated.
In the single-star model, the multi-epoch CCD spectra are processed
as a single-lined source, with a single template and a single per-source
broadening velocity; the radial velocity obtained under this hypothesis is
stored in the field \texttt{radial\_velocity\_single} of
\texttt{rvs\_epoch\_parameters\_double}. In the double-star model,
the spectra are modelled as the combination of two templates: to limit the
processing time, the pair is not fully optimised but selected, via nested
loops, from a predefined grid of 28 synthetic spectra, as the pair
yielding the best overall goodness-of-fit. Not all the template pairs of
the grid are explored: the effective temperatures of the two components
are constrained to differ by no more than 30\%.
 The limited size of this grid
is a known limitation of the method and can result in template mismatches
for the components.

For both models, the optimal parameters are derived in two steps. First,
an approximate solution is obtained in Fourier space from a one- or
two-dimensional cross-correlation function (CCF) computed on the
normalised CCD spectra: in the double-star model, the 2D CCF
evaluates the correlation between the observed spectra and a linear
combination of the two templates over a grid of independent radial
velocity shifts ($V_1$, $V_2$), and the coordinates of its global maximum
provide the initial estimates for the two components. Second, this first
guess is refined directly on the observed (non-normalised) CCD
spectra with a Levenberg--Marquardt minimisation in the wavelength domain,
in which each CCD spectrum is modelled as

\begin{equation}
S(\lambda) = P(\lambda) \times T_{\mathrm{comp}}(V_1, V_2, \alpha, v_{\rm broad,1}, v_{\rm broad,2}) + b \, ,
\end{equation}
where $T_{\mathrm{comp}}$ is the composite template, constructed by
broadening the two selected templates by the broadening velocities of the
components ($v_{\rm broad,1}$, $v_{\rm broad,2}$), shifting them by the
radial velocities of the components at that transit, and weighting them by
the flux ratio $\alpha$. The continuum polynomial $P(\lambda)$, specific
to each CCD spectrum, is thus fitted simultaneously with the per-transit
parameters (the radial velocities of the components and their flux ratio)
and the per-source parameters (the broadening velocities of the two
components).

The decision on the double-lined nature of each transit relies on an
F-test comparing the goodness-of-fit of the two models, supplemented (to
minimise false positives) by an empirically defined rejection envelope
that discards non-physical solutions. For the transits that pass these
criteria, flagged as double-lined, the radial and broadening velocities of
both models are published in \texttt{rvs\_epoch\_parameters\_double}. The
two components are labelled `primary' and `secondary'; however, this
labelling is not guaranteed to be physically consistent across the
transits of a source: in particular when the two components are similar,
the star labelled primary in one transit may correspond to the secondary
in another. No reordering is performed within the RVS pipeline.

A source is classified as an SB2 candidate when more than 10 of its
transits are flagged as double-lined; it is then assigned the
\texttt{rv\_assumed\_sb2} flag in \texttt{gaia\_source} and
\texttt{all\_source\_rvs}. For these candidates, only the epoch data are
provided: no combined spectrum, radial velocity, broadening velocity, or
$G_{\rm RVS}$ magnitude is produced (see the corresponding sections).
Because a candidate may exhibit both types of transits, its double-lined
transits are published in \texttt{rvs\_epoch\_parameters\_double}, its
single-lined ones in \texttt{rvs\_epoch\_parameters\_single}, and the
epoch spectra of all its transits in \texttt{rvs\_epoch\_spectrum}.

This classification is a preliminary filter: the candidates are
subsequently processed by the Non-Single-Star (NSS) pipeline, which
confirms or refutes their SB2 nature, and less than one third of them are
ultimately confirmed. The confirmed systems correspond to specific
solutions in the NSS tables: \texttt{solution\_type} equal to
\texttt{SB2}, \texttt{SB2ScanAngleK1}, \texttt{SB2ScanAngleK12},
\texttt{AstroSpectroSB2}, or \texttt{EclipsingSpectroSB2} in
\texttt{nss\_two\_body\_orbit}; \texttt{TrendSB2} in
\texttt{nss\_non\_linear\_spectro}; or \texttt{SB2SB1} and
\texttt{SB2TrendSB1} in \texttt{nss\_multiple\_orbits}. For the confirmed
SB2 systems, the orbital solution potentially allows the two components to be
identified consistently across the transits: the \texttt{is\_reordered}
flag indicates whether the primary and secondary listed in a given epoch
table should be swapped to maintain this consistency (in the NSS
convention, the primary is the more massive component, $M_1 > M_2$, i.e.
$K_1 < K_2$). For the candidates
not confirmed by the NSS pipeline, the flag is null and no consistent
ordering is enforced.

\begin{figure}[ht!]
\centering
\includegraphics[width=\hsize]{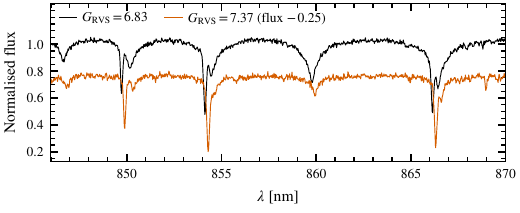}
\caption{Epoch spectra of the prototype RR Lyrae star RR~Lyr
(\gaia\ DR4 2125982599343482624) at two pulsation phases: near maximum
light (black; transit 27454172738249285) and near minimum light (orange;
transit 123004429508429274, shifted down by $0.25$ in normalised flux).
The changes of the spectrum over the pulsation cycle are discussed in
Sect.~\ref{sec:epochrvdouble}.}
\label{fig:rrlyr_sb2}
\end{figure}

Beyond the template-mismatch limitation of the 28-template grid mentioned
above, single stars whose line profiles vary with time can also be
spuriously detected as double-lined. This is the case of the large-amplitude pulsating stars, and in particular of the RR Lyrae stars, including the prototype RR~Lyr itself (Fig.~\ref{fig:rrlyr_sb2}), whose effective temperature and line profiles change substantially over the pulsation cycle. Between the two epochs shown in Fig.~\ref{fig:rrlyr_sb2}, which differ by $0.54$~mag in \grvs, the whole spectrum is displaced by $57$~\kms, the pulsation radial velocity, and the hydrogen Paschen lines (isolated at $859.8$~nm and blended with the \ion{Ca}{ii} triplet elsewhere) strengthen markedly at the brighter and hotter phase, making the \ion{Ca}{ii} profiles strongly asymmetric and, at that phase, resolved into two components. It is these transient two-component profiles that the fit interprets as a companion: the transit near minimum light was detected as single-lined and is published in \texttt{rvs\_epoch\_parameters\_single}, the one near maximum light as double-lined, in \texttt{rvs\_epoch\_parameters\_double}. The template pair selected by TodCor is common to all the transits of the source and cannot follow these variations: the double-lined model then absorbs part of them, and the transits are classified as double-lined although the two velocities differ by only a few tens of \kms. The source is thereby classified as an SB2 candidate (\texttt{rv\_assumed\_sb2}), and receives no combined products at all (Sect.~\ref{sec:pubmeanrv}). In addition, the sensitivity of the F-test
decreases for hot stars, whose broad lines prevent the detection of small
velocity separations: for these stars, only the pairs with a large
$|V_1 - V_2|$ are identified as double-lined. The validation and the
properties of the double-lined spectroscopic binaries are presented in
\citet{DR4-DPACP-269}.

\subsubsection{Epoch radial velocities for single-lined spectra}\label{sec:epochrvsingle}

For the single-lined spectra, each transit is processed independently. The
observed CCD spectra are compared with a synthetic template spectrum
(Appendix~\ref{sec:appendix_atmparams}) by three radial velocity modules
run in parallel: RvDir, which employs the Pearson correlation coefficient;
RvFou, based on the standard cross-correlation in Fourier space; and
RvMDM, which uses the minimum distance method. The theoretical background
of these algorithms is detailed in \citet{David2014}, and their
implementations in \citet{Sartoretti18}.

Each module first computes a CCF, or a distance function for RvMDM, for each individual CCD spectrum, and combines them onto a common velocity
grid to construct the epoch CCF. The epoch radial velocity is estimated
from the extremum of this combined CCF (a maximum for RvDir and RvFou, a
minimum for RvMDM), with sub-pixel precision achieved through parabolic
fits around the extremum: RvFou combines three- and four-point parabola
fits to mitigate the discretisation of its fixed grid; RvDir evaluates a
refined, high-resolution velocity grid before a three-point fit; and RvMDM
iteratively halves the search grid step until a precision of roughly
$0.08$~\kms\ is reached. The final epoch radial velocity of the transit
depends on the brightness of the source: for the brightest stars
($\grvsext \le 11$) it is the median of the results of the three modules,
while for fainter stars only the RvFou result is retained, as preliminary
analyses revealed systematic patterns in the RvDir and RvMDM velocities in
this lower signal-to-noise regime.

Several systematic effects were identified and mitigated during the
preliminary validation: a general magnitude- and time-dependent radial
velocity bias, corrected by shifting the wavelength grid of each CCD
spectrum (Step 16, Sect.~\ref{sec:ccdspectra}); the specific systematic
shifts of bright hot stars ($\grvsext \le 12$), mitigated by a dedicated
template treatment \citep{Blomme2023}; and the systematic underestimation
of the raw formal uncertainties, corrected with the model described in
Sect.~3.3 of \citet{DR4-DPACP-240}. The final epoch radial velocities and
their corrected uncertainties are published in
\texttt{rvs\_epoch\_parameters\_single}.

In some cases the epoch radial velocity is not published. The computation
is bypassed when emission lines are detected (code 58), when spurious jump
structures are identified in the spectrum (code 62, Step 14,
Sect.~\ref{sec:ccdspectra}), or when the transit was observed in
Calibration Faint Star mode (code 56, a faint-star transit acquired with a
2D window and, consequently, with a lower signal-to-noise ratio). The
computation is attempted but no velocity is returned by the module, for
reasons that are not recorded individually (code 54).
Table~\ref{tab:inclusion} lists which transits enter each of the epoch and
source radial velocity products, and Table~\ref{tab:TDinvalidreason} gives
the meaning of the codes, which are recorded for every transit in
\texttt{rvs\_transit\_description}.

The quality of the epoch radial velocities depends strongly on the
magnitude and on the spectral type. In the narrow near-infrared RVS range,
early-type stars exhibit shallow and broad lines (predominantly the
hydrogen Paschen lines), while late M-type spectra are dominated by
complex TiO molecular bands; both extremes result in lower precision and a
higher susceptibility to systematics. The quality is generally good for
bright ($\grvsext \lesssim 12.5$) medium-temperature stars (F, G, and K
types), where the dense narrow absorption lines (notably the \ion{Ca}{ii}
triplet) and their strong contrast with the continuum provide robust
constraints for the template matching. Early-type stars are also
particularly vulnerable to severe errors caused by template mismatch: if
the atmospheric parameters of a hot star are underestimated (often
because of uncorrected interstellar reddening) a medium-temperature
template dominated by \ion{Ca}{ii} lines may be assigned to a spectrum
dominated by Paschen lines; the cross-correlation then misaligns the two
sets of lines, producing spurious radial velocities with errors of the
order of 100~\kms. Similar biases can occur in intermediate cases where H
and \ion{Ca}{ii} lines are both present and blended. For
medium-temperature stars, in contrast, template mismatch introduces much
smaller offsets, provided the assigned template remains in the appropriate
temperature regime and lacks hydrogen lines (for visual examples of RVS
spectra across spectral types, see the \gaia\ `Image of the
Week'\footnote{\url{https://www.cosmos.esa.int/web/gaia/iow_20141124}}).

\subsubsection{Invalidation of the epoch radial velocities}\label{sec:epochrvinvalid}

Both valid and invalid epoch radial velocities are published in
\texttt{rvs\_epoch\_parameters\_single}: invalid measurements have
\texttt{rv\_validity\_flag} set to \texttt{False} and one or more bits
activated in the \texttt{rv\_invalid\_reason} field. No invalidation
reason is provided for the double-lined epoch data, whose invalidation
arises only from algorithmic failures during the double-lined processing.

As for the other products (Sect.~\ref{sec:postproc}), some epoch radial
velocities are invalidated during the main processing (P): these epochs
are then excluded from the computation of the multi-transit radial
velocity, i.e. their epoch radial velocities are excluded from the median
of Method 1, and their epoch CCFs from the combination of Method 2
(Sect.~\ref{sec:mtarvsingle}). Others are invalidated only during
post-processing (PP): these epochs had already been used, and remain
included, in the multi-transit combination.

Table~\ref{tab:cu6_epoch_rv_invalidreason} lists the invalidation reasons,
their occurrence rates, and the stage at which they are set. The criteria,
detailed below, are defined from fields published in
\texttt{rvs\_epoch\_parameters\_single},
\texttt{rvs\_transit\_description}, \texttt{all\_source\_rvs}, \texttt{gaia\_source}; their rationale and validation are described in
Sect.~5 of \citet{DR4-DPACP-240}. Some reasons are set at the source level,
meaning that all the epoch radial velocities of the source are invalidated
(see also Sect.~\ref{sec:invalidmeanrv}).

\begin{table}[ht]
\caption{Invalidation reasons of the epoch radial velocities.}
\label{tab:cu6_epoch_rv_invalidreason}
\centering
\small
\setlength{\tabcolsep}{4pt}
\begin{tabular}{r l c r}
\hline\hline
Bit &RV Invalid Reason & Stage & Inv. [\%] \\
\hline
1 & \texttt{hot\_star} & PP & 3.231 \\
3 & \texttt{emission\_line} & PP & 0.035 \\
6 & \texttt{large\_uncertainty} & PP & 0.004 \\
8 & \texttt{contamination} & P & 0.685 \\
9 & \texttt{outlier\_probability} & PP & 96.538 \\
10 & \texttt{scan\_angle\_signal} & PP & 0.024 \\
12 & \texttt{excessive\_stddev} & PP & 0.448 \\
13 & \texttt{template\_mismatch} & PP & 2.891 \\
14 & \texttt{method\_discrepancy} & PP & 0.003 \\
15 & \texttt{duplicated\_transit} & P & 0.036 \\
16 & \texttt{only\_one\_transit} & PP & 0.419 \\
17 & \texttt{no\_atm\_params} & PP & $<0.001$ \\
62 & \texttt{other\_reasons} (SB2) & P & 0.021 \\
\hline
\end{tabular}
\tablefoot{The invalidation reasons are stored in the \texttt{rvs\_epoch\_parameters\_single} table under the \texttt{rv\_invalid\_reason} bit flag. Only non-NaN RV values are considered. Percentages are given with respect to the total number of invalid RV measurements ($N_{\mathrm{inv}} = $653\,867\,580). Out of all 1\,349\,351\,185 RV measurements, $48.5\%$ are invalid. An RV measurement can be invalidated for multiple reasons. Missing bit indices correspond to unused criteria, except bit~11, which flags the epochs for which no value was produced and which are not included in these statistics.}
\end{table}

\begin{description}
    \item[\texttt{hot\_star}:] $\grvsext \le 12$ and
\texttt{rv\_template\_teff} $> 14\,500$~K, or $\grvsext > 12$ and
\texttt{rv\_template\_teff} $> 8500$~K (source level); see
\citet{Blomme2023, LL:RHB-013, DR4-DPACP-240}.

    \item[\texttt{emission\_line}:] \texttt{emission\_lines} is
\texttt{True}, or \texttt{fraction\_emission\_lines} $> 0.4$, or the
source was identified as an emission-line star during validation. The
transits in which emission lines are detected during the main processing
(Step 14, Sect.~\ref{sec:ccdspectra}) have no radial velocity (NaN);
however, the transits without detected emission lines that belong to
assumed emission-line sources do have a computed radial velocity, which is
invalidated with this reason during post-processing (source level).

    \item[\texttt{large\_uncertainty}:] \texttt{radial\_velocity\_error}
$> 1000$~\kms.

    \item[\texttt{contamination}:] contamination by a bright neighbour:
at least one CCD spectrum of the epoch was flagged during the main
processing (Step 9 for WC0 windows, or Step 13,
Sect.~\ref{sec:ccdspectra}; \texttt{ccd\_invalid\_reason} = 78 or 81). 

 \item[\texttt{outlier\_probability}:] \texttt{rv\_outlier\_probability}
$= 2$, or $\ge 7.0 - 0.5 \, \grvsext$, or \texttt{rv\_outlier\_condition}
$\ge 0.76$ \citep{DR4-DPACP-240}. The probability for an epoch radial
velocity to be spurious is computed with a machine-learning technique (a
balanced random forest trained on parameters describing the shape of the
CCF), evaluated for the stars with $\grvsext > 11$ and
$3700 \le \texttt{rv\_template\_teff} \le 6500$~K \citep{DR4-DPACP-233};
\texttt{rv\_outlier\_condition} is instead computed from the statistical
information of the time series \citep{DR4-DPACP-243}. Note that this
criterion differs from the one applied to the source radial velocities
(Sect.~\ref{sec:invalidmeanrv} and Appendix~\ref{app:outlier_probability});
the epoch-level score is published as \texttt{rv\_outlier\_probability} in
\texttt{rvs\_epoch\_parameters\_single} (it is not provided for the
double-lined data), while the source-level score is published as
\texttt{rv\_single\_outlier\_probability}.

    \item[\texttt{scan\_angle\_signal}:] the scan-angle model has been
adopted for the source (\texttt{rv\_single\_method\_used} = 5;
Sect.~\ref{par:scanangle}).
All the epoch radial velocities of the source are invalidated, but only
during post-processing: they have therefore already contributed to the
multi-transit value, which is then overwritten by the systemic velocity
$V_0$ fitted to those same epochs.

    \item[\texttt{excessive\_stddev}:] \texttt{rv\_std\_dev}
$\ge 577$~\kms.

    \item[\texttt{template\_mismatch}:] template mismatch identified via
UMAP (Appendix~\ref{app:template_mismatch}), or
\texttt{rv\_atm\_param\_origin} = 888 (source level).

    \item[\texttt{method\_discrepancy}:] two of the three modules (RvDir,
RvFou, RvMDM) differ by $> 200$~\kms, for the stars with
$\grvsext \le 11$, where all three modules are used.

    \item[\texttt{duplicated\_transit}:] duplicated transit (also flagged
with \texttt{ccd\_invalid\_reason} = 71): when two transits of the same
source are closer than 1 second, the fainter one is flagged.

  \item[\texttt{only\_one\_transit}:] only one transit remains valid
after post-processing.

    \item[\texttt{no\_atm\_params}:] missing atmospheric parameters
(\texttt{rv\_atm\_param\_star\_teff} = 0; source level).

    \item[\texttt{other\_reasons}:] \texttt{rv\_assumed\_sb2} is
\texttt{True} (assumed SB2). 
\end{description}

\subsubsection{Statistical parameters of the radial velocity time series}\label{sec:rvtimeseries}

Several statistical parameters, published in \texttt{all\_source\_rvs},
are derived from the radial velocity time series of each source. The time
series consists of the single-lined epoch radial velocities that remain
valid after the main processing (i.e. excluding the epochs invalidated at
stage P in Table~\ref{tab:cu6_epoch_rv_invalidreason}); the sources
classified as SB2 are entirely excluded from the analysis. Outliers in the
time series are identified with the classical interquartile-range (IQR)
criterion (values falling more than three times the IQR from the
quartiles) applied to both the epoch radial velocity and the maximum of
the associated CCF; the classification of each epoch is recorded in the
\texttt{outlier\_status} field of \texttt{rvs\_epoch\_parameters\_single},
and the robust statistical parameters are computed after excluding the
identified outliers. A detailed description of the time-series statistics
is provided in \citet{DR4-DPACP-243}.
Note that these statistics are directly related to the multi-transit
radial velocity (Sect.~\ref{sec:mtarvsingle}) only when Method 1 is used,
in which the source radial velocity is the median of the time series; the
relation does not necessarily hold for Method 2.

\subsection{Production of the multi-transit radial velocities}\label{sec:meanrv}

The multi-transit radial velocity \vrmulti\ (Sect.~\ref{sec:notation}) is
derived during the MTA stage from the products of the single-transit
processing (Sect.~\ref{sec:epochrv}): the epoch radial velocities, for the
brightest stars, or the epoch CCFs, for the fainter ones.
Not all the inputs enter the combination. At the transit level, the CCD
spectra judged unreliable have already been discarded during the upstream
processing (Sect.~\ref{sec:ccdspectra}), although a transit
disappears only when all its CCD spectra are discarded. In addition, entire
transits are flagged as invalid during STA or at the beginning of MTA,
among them the transits with detected double or emission lines, the duplicated transits, and those contaminated by a bright neighbour.
Table~\ref{tab:inclusion} summarises which transits contribute to the
multi-transit radial velocity, and
Table~\ref{tab:TDinvalidreason} gives the meaning of the individual codes.
At least two valid transits must remain
(\texttt{rv\_nb\_combined\_transits} $\ge 2$) for the source to be processed. At the
source level, the assumed SB2 binaries (\texttt{rv\_assumed\_sb2};
Sect.~\ref{sec:epochrvdouble}) and the assumed emission-line stars
(\texttt{fraction\_emission\_lines} $> 0.4$; see \citealt{DR4-DPACP-239})
receive no multi-transit radial velocity.
Consequently, not all processed sources yield a multi-transit radial velocity: 658\,745 sources in the BRIGHT
sample and 61\,569\,224 in the FAINT sample have none. 

\subsubsection{Derivation of the single-star radial velocity}\label{sec:mtarvsingle}

For the sources passing these criteria, the pipeline derives a
multi-transit radial velocity based on a single-star model, published as
\texttt{radial\_velocity\_single}. The method depends on the magnitude of
the source and on the possible presence of scan-angle-dependent
systematics, and is recorded in the \texttt{rv\_single\_method\_used}
flag (the numerical indices correspond to the archive values; values 3 and
4 refer to algorithms not used for this release).
The raw uncertainties produced by the methods, stored in
\texttt{raw\_rad\_vel\_single\_error} and denoted $\sigma_{V_R}^{\rm raw}$,
are subsequently calibrated to obtain the published uncertainties
$\sigma_{V_R}$ (see below).

\paragraph{Method 1: median of the epoch radial velocities ($\grvsext \le 11$).}
For the bright sources (\texttt{rv\_single\_method\_used} = 1), \vrmulti\
is the median of the valid epoch radial velocities, with formal
uncertainty given by the standard error on the median,
\begin{equation}
\sigma_{V_R}^{\rm raw} = \sqrt{\frac{\pi}{2}} \,
\frac{\sigma}{\sqrt{\texttt{rv\_nb\_transits}}} \, ,
\end{equation}
where $\sigma$ is the standard deviation of the valid epoch radial
velocities.

\paragraph{Method 2: combination of the epoch CCFs ($\grvsext > 11$).}
For the fainter sources (\texttt{rv\_single\_method\_used} = 2), \vrmulti\
is derived by combining the epoch CCFs computed with the RvFou method
(Sect.~\ref{sec:epochrvsingle}), rather than from the median of the
individual velocity measurements as in Method 1. The epoch CCFs are constructed differently in the
two magnitude regimes: for $11 < \grvsext \le 14$, a CCF is extracted from
each CCD spectrum and the (up to) three CCD-level CCFs are combined into
the epoch CCF, whereas for $\grvsext > 14$ (the FAINT mode,
Appendix~\ref{app:stamta}) the CCD spectra are first merged into a single
epoch spectrum, from which the epoch CCF is extracted directly. In both
regimes, the epoch CCFs are then averaged into a final combined CCF, from
which \vrmulti\ is extracted with the RvFou method; the formal uncertainty
follows \citet{Zucker},
\begin{equation}
\sigma_{V_R}^{\rm raw} = \sqrt{\frac{C^2 - 1}{M \, N \, C'' C}} \, ,
\end{equation}
where $C$ and $C''$ are the combined CCF and its second derivative at the
maximum, $N$ is the number of spectral bins, and $M$ is the number of
combined transits (\texttt{rv\_nb\_combined\_transits}).

\paragraph{Method 5: scan-angle model.}\label{par:scanangle}
For a subset of about 6000 sources, the epoch radial velocities exhibit a
strong dependence on the scan angle, a systematic effect often indicative
of a partially resolved binary or an extended source. The pipeline models
the epoch velocities as a function of the scan position angle $\theta$,
\begin{equation}
V(\theta) = V_0 + c \cos\theta + s \sin\theta \, ,
\end{equation}
and evaluates the robustness of the signal through its amplitude
$\sqrt{c^2 + s^2}$ (published as \texttt{scan\_angle\_signal\_amplitude}
in \texttt{all\_source\_rvs}), the fit quality metric
\texttt{scan\_angle\_signal\_significance} \citep[see Sect.~2.3.2
of][]{DR3-DPACP-163}, and the astrometric indicator
\texttt{ipd\_frac\_multi\_peak} of \texttt{gaia\_source} (the percentage
of transits with a double peak in the raw window, suggesting a visually
resolved double star). The model is adopted when
$|V_0| < 150$~\kms\ and either
\texttt{scan\_angle\_signal\_significance} $> 25$, or
\texttt{scan\_angle\_signal\_significance} $> 15$ together with
\texttt{ipd\_frac\_multi\_peak} $> 50$, so that moderate scan-angle
dependencies are accepted only with independent astrometric confirmation
of a complex morphology. The limit on $|V_0|$ is a prudential rather than a
physical choice: spurious radial velocities become much more frequent at
large $|\vr|$ (Appendix~\ref{app:umap}), and the limit prevents
\texttt{radial\_velocity\_single} from being overwritten by a spurious
scan-angle solution. When the model is adopted, \texttt{radial\_velocity\_single}
is overwritten by the fitted systemic velocity $V_0$ (also published as
\texttt{radial\_velocity\_scan\_angle}, with its fit uncertainty in
\texttt{radial\_velocity\_scan\_angle\_error}), and the epoch radial
velocities of the source are flagged as invalid
(Table~\ref{tab:cu6_epoch_rv_invalidreason}). Although the model is
adopted for only $\sim$6000 sources, the scan-angle parameters are
published for all sources with $\grvsext \le 14$, so that different
criteria can be applied. We caution that they are
highly sensitive to poor sampling and to spurious epoch radial velocities,
which can bias $V_0$, inflate the amplitude, and distort the significance;
before drawing physical conclusions from large amplitudes or significances,
users are advised to inspect the underlying epoch radial velocities.

\begin{figure}[ht!]
   \centering
   \includegraphics[width=\hsize]{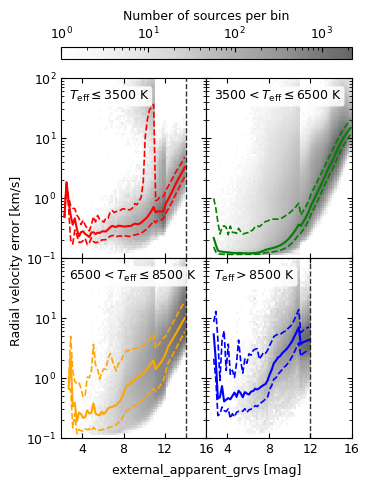}
            \caption{Valid radial velocity uncertainty as a function of the external apparent magnitude (\grvsext) for different regimes of the template effective temperature (\teff; provided by the \texttt{rv\_template\_teff} field). The background greyscale illustrates the spatial density of the 84.7 million sources with valid radial velocity in \texttt{all\_source\_rvs}, while the solid and dashed lines represent their median and 16th--84th percentile bounds, respectively.  The vertical black dashed lines indicate the limits of the valid radial velocities (Sect.~\ref{sec:invalidmeanrv}), which truncate the data at $\grvsext > 12$ for the hottest stars and at $\grvsext > 14$ for both the coolest stars and the $6500 < \teff \leq 8500$~K group.}
         \label{fig:mtarverror}
\end{figure}

\paragraph{Calibration of the uncertainties.}
The raw uncertainties $\sigma_{V_R}^{\rm raw}$ (published as \texttt{raw\_rad\_vel\_single\_error} in \texttt{all\_source\_rvs}), are generally
underestimated. Following the methodology of Sect.~7 of \citet{Katz2023},
an empirical two-step calibration, based on comparisons with APOGEE~DR17,
is applied
\begin{equation}
\sigma_{V_R} = f_{\mathrm{scale}}
\sqrt{ \left(\sigma_{V_R}^{\rm raw}\right)^2 + 0.112^2 } \, ,
\end{equation}
where $0.112$~\kms\ is a constant calibration floor and the scaling factor
$f_{\mathrm{scale}}$ depends on \grvsext: $f_{\mathrm{scale}} = 1$ for
$\grvsext \le 11$; $f_{\mathrm{scale}} = 1.3$ for
$11 < \grvsext \le 14$, where the ratio of external to internal precision
is roughly constant (this also mitigates the discontinuity at
$\grvsext = 11$ caused by the transition from Method 1 to Method 2); and,
for $\grvsext > 14$, a third-degree polynomial anchored to 1.3 at
$\grvsext = 14$ and evaluated as a function of $x = \grvsext$
\begin{equation}
f_{\mathrm{scale}} = 3.9478 \times 10^{-3} x^{3} + 0.14786\, x^{2}
- 6.5161\, x + 52.7110 \, .
\end{equation}
This calibration is applied during the post-processing, and not during the
main processing (Sect.~\ref{sec:postproc}). The calibrated uncertainties are published as
\texttt{radial\_velocity\_single\_error} in \texttt{all\_source\_rvs} and
\texttt{radial\_velocity\_error} in \texttt{gaia\_source}; their
distribution as a function of magnitude and template temperature is shown
in Fig.~\ref{fig:mtarverror}. Two features are visible in that figure: the discontinuity at $\grvsext = 11$, which follows the change of derivation method, and a rise that sets in at $\grvsext \simeq 8$ and persists towards fainter magnitudes, most marked for the hot stars; the drop in the number of combined transits at these magnitudes (Sect.~\ref{sec:postproc}, Fig.~\ref{fig:transit_distribution}) contributes to it.

\subsubsection{Systemic velocities and semi-amplitudes for astrometric binaries (LIA)}\label{sec:lia}

In addition to the single-star processing, a Line Integral Analysis (LIA)
is used to derive the systemic radial velocity and the spectroscopic
semi-amplitude of 638\,966 sources
preliminarily identified as astrometric binaries; the method and the
validation of its results are described in \citet{DR4-DPACP-236}. These
sources are a subset of the $\sim$1.5 million candidates treated in the
NSS mode of the (CU6) \texttt{STAMTA} pipeline
(Appendix~\ref{app:stamta}); the candidates themselves, and their orbital
elements, were obtained from a dedicated, preliminary run of the
Non-Single-Star (NSS) pipeline (distinct from the final NSS run performed
for \gaia\ DR4; see Chapter~11 of the online documentation,
\citealt{CU4-DR4-documentation}). LIA uses
the epoch CCFs produced by RvFou together with the orbital elements
(period, eccentricity, phase) from this preliminary NSS solution:
exploring a grid of systemic velocities $V_{\mathrm{sys}}$ (denoted
$\gamma$ in \citealt{DR4-DPACP-236}) and semi-amplitudes $K$, it predicts the radial velocity at each epoch,
samples the corresponding epoch CCFs, and adopts the
$(V_{\mathrm{sys}}, K)$ pair maximising the total correlation.

The results are stored in \texttt{rvs\_two\_body\_orbit}; the systemic
velocity is also provided as \texttt{radial\_velocity\_sys} in
\texttt{all\_source\_rvs} and, for a subset of sources, promoted to the
\texttt{radial\_velocity} field of \texttt{gaia\_source}, as indicated by
\texttt{radial\_velocity\_origin}. Because the orbital elements come from
the preliminary NSS solution, 51\,717 of the LIA targets (8.1\%) were not
confirmed as astrometric binaries in the final NSS run and have no entry
in the \texttt{nss\_two\_body\_orbit} table \citep{DR4-DPACP-236}.

\subsubsection{Invalidation of the multi-transit radial velocities}\label{sec:invalidmeanrv}

During post-processing, a set of quality filters is applied to the
computed multi-transit radial velocities; the invalidation reasons are
recorded in the \texttt{rv\_invalid\_reason} bit flag, detailed in
Table~\ref{tab:rvinvalidreason}, and a source can be flagged for several
reasons simultaneously. The applicability of the filters depends on the
processing mode: some criteria can be implemented only in the BRIGHT
sample, where the S/N is relatively high, while others, such as the
outlier-probability filter, are dedicated to the low-S/N regime of the
FAINT sample. The invalidated measurements remain published in
\texttt{all\_source\_rvs} (Sect.~\ref{sec:postproc}).

\begin{table*}[ht]
\caption{Invalidation reasons of the multi-transit radial velocities.}
\label{tab:rvinvalidreason}
\centering
\small 
\setlength{\tabcolsep}{6pt}
\begin{tabular}{r l p{8.5cm} r r}
\hline\hline
Bit & \texttt{rv\_invalid\_reason} & Criterion & BRIGHT [\%] & FAINT [\%] \\
\hline
0 & \texttt{hot\_star} & $\grvsext \leq 12$ mag and \texttt{rv\_template\_teff} $>$ 14500 K; or $\grvsext > 12$ mag and \texttt{rv\_template\_teff} $>$ 8500 K \citep{Blomme2023, LL:RHB-013, DR4-DPACP-240}. & 33.216 & 2.040 \\
2 & \texttt{suspected\_sb2} & \texttt{fraction\_double\_lined} $\geq$ 0.1 (double lines are detected only for $\grvsext \leq 12$ mag; Sect.~\ref{sec:epochrvdouble}). & 0.150 & -- \\
3 & \texttt{emission\_line} & \texttt{fraction\_emission\_lines} $>$ 0.4, or source is in a predefined list of emission-line stars (emission lines are detected only for $\grvsext \leq 12$ mag). & 0.342 & -- \\
5 & \texttt{faint\_star} & $\grvsext > 16$ mag. & -- & 50.589 \\
8 & \texttt{excessive\_uncertainty} & \texttt{radial\_velocity\_single\_error} $>$ 1000 \kms. & 0.003 & 0.012 \\
9 & \texttt{invalid\_ccf} & Identified via UMAP dimensionality reduction technique (evaluated only in the BRIGHT sample; see Appendix~\ref{app:bad_ccf}). & 1.312 & -- \\
12 & \texttt{out\_of\_range} & \texttt{radial\_velocity\_single} $> 1000$ \kms\ or $< -1000$ \kms. & 0.000 & 0.000 \\
20 & \texttt{template\_mismatch} & Identified via UMAP dimensionality reduction technique (see Appendix~\ref{app:template_mismatch}; evaluated only in the BRIGHT sample), or \texttt{rv\_atm\_param\_origin} = 888. & 57.763 & 0.082 \\
22 & \texttt{contamination} & List of 54\,929 stars identified as contaminated using the method described in Sect.~4.3.3 of \citet{Katz2023}. & 0.513 & 0.027 \\
23 & \texttt{outlier\_probability} & \texttt{rv\_single\_outlier\_probability} = 2 (all mag); or $> 1 - 0.5 \times (\grvsext - 14)$, evaluated only in the FAINT sample for stars with $3700 \leq \texttt{rv\_template\_teff} \leq 6500$ K (Appendix~\ref{app:outlier_probability}; \citealp{DR4-DPACP-233}). & 7.437 & 88.945 \\
25 & \texttt{excessive\_stddev} & $\grvsext \leq 11$ mag and \texttt{rv\_std\_dev} $\geq$ 577 \kms\ \citep{DR4-DPACP-240}. & 0.044 & -- \\
26 & \texttt{no\_outlier\_probability} & Faint source with \texttt{rv\_single\_outlier\_probability} = NaN, i.e. with \texttt{rv\_template\_teff} outside the range in which the outlier probability is computed (Appendix~\ref{app:outlier_probability}; \citealp{DR4-DPACP-233}). & 0.000 & 10.989 \\
27 & \texttt{no\_atm\_params} & \texttt{rv\_star\_teff} = 0; no transits reached the STAMTA pipeline stage. & 0.001 & 0.000 \\
28 & \texttt{only\_one\_transit} & $\grvsext \leq 11$ mag and only one valid transit remains after post-processing. & 0.003 & -- \\
\hline
\end{tabular}
\tablefoot{Occurrence percentages of the per-source \texttt{rv\_invalid\_reason} bit flags in the BRIGHT ($\grvsext \le 14$) and FAINT samples. In the Criterion column, \grvsext\ denotes the archive field
\texttt{external\_apparent\_grvs}; the remaining quantities are given
under their archive field names. A dash (--) indicates that the
corresponding filter was not applied to that sample, either because the
magnitude range over which the criterion is evaluated lies outside that of
the sample (bits 2, 3, 5, 25, and 28) or because the test is performed in
one processing mode only (bits 9 and 26). A value of $0.000$ instead means
that the filter was applied but invalidated no source, as for bit 12
(\texttt{out\_of\_range}) in both samples, or too few to appear at this
precision, as for bit 27 (\texttt{no\_atm\_params}) in the FAINT sample,
where 8 sources are concerned. Only the sources with a
computed multi-transit radial velocity are considered; the sources without
one (mainly because fewer than two valid transits remained;
Sect.~\ref{sec:invalidmeanrv}), whose radial velocity fields are empty in
the archive, amount to 658\,745 in the BRIGHT sample and 61\,569\,224 in
the FAINT sample. Percentages are given with respect to the total number
of invalidated sources in each sample (2\,030\,475 in BRIGHT and
163\,316\,559 in FAINT, i.e. $5.1\%$ and $77.8\%$ of the 40\,001\,921 and
210\,017\,690 sources with a computed value, respectively). A source can be
invalidated for multiple reasons. Missing bit indices correspond to unused
criteria, except bit~24, which flags the sources for which no value was
produced and which are not included in these statistics.}
\end{table*}
  \begin{figure*}[ht!]
   \centering
   \includegraphics[width=\hsize]{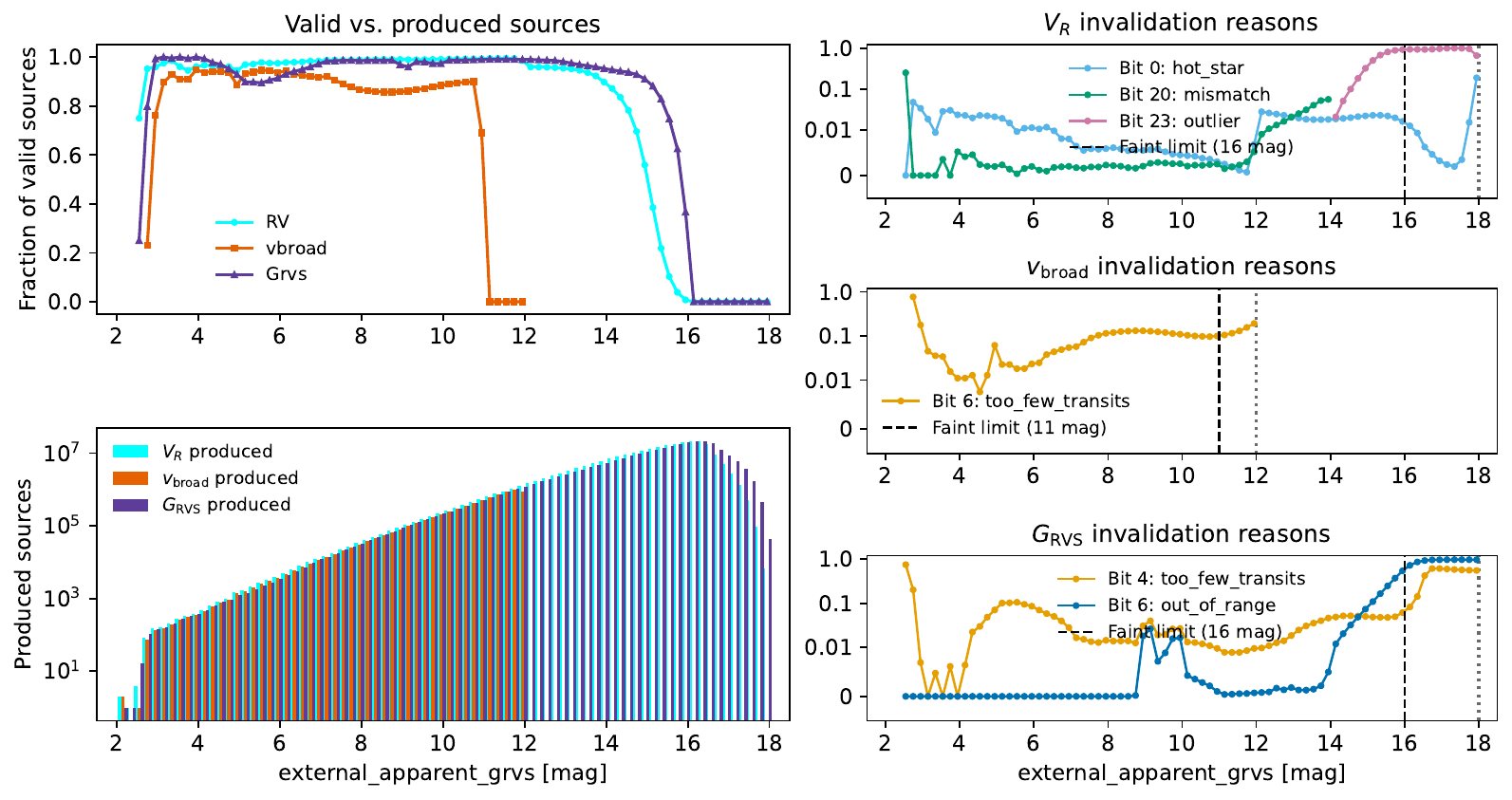}
    \caption{Validation statistics and dominant invalidation reasons for the
multi-transit radial velocity (\vr; cyan circles), line broadening
($v_{\rm broad}$; orange squares), and $G_{\rm RVS}$ magnitude (purple
triangles), as a function of \grvsext\ (0.2~mag bins). \textit{Left
panels:} fraction of valid sources relative to the produced sources (top)
and number of produced sources (bottom, logarithmic scale). \textit{Right
panels:} fraction of the produced sources flagged by the dominant
invalidation criteria (Table~\ref{tab:rvinvalidreason} for \vr,
Table~\ref{tab:grvsinvalidreason} for $G_{\rm RVS}$, and
Table~\ref{tab:multitransit_vbroad_invalidreason} for $v_{\rm broad}$);
their magnitude trends mirror, in anti-correlation, the valid fractions of
the top-left panel. All fractions are computed only in the magnitude bins
containing at least three produced values. The dashed vertical lines
indicate the faint validity limits (mag 16 for \vr\ and $G_{\rm RVS}$;
mag 11 for $v_{\rm broad}$), beyond which all produced values are
invalidated; the dotted lines indicate the production limits, beyond which
$v_{\rm broad}$ is not computed (mag 12) and the RVS data are not
processed (mag 18).}
         \label{fig:FractionValidAttempted}
   \end{figure*}

Figure~\ref{fig:FractionValidAttempted} shows, as a function of \grvsext,
the fraction of valid-to-produced multi-transit radial velocities and the
number of produced sources (left panels), together with the relative
impact of the dominant invalidation criteria (right panels). For the
BRIGHT sample, the invalidation fraction is very low ($5.1\%$ of the
produced sources) and is driven by two criteria:
\begin{itemize}
    \item Template mismatch (Bit 20): the most frequent cause of radial velocity invalidation for bright stars ($57.8\%$ of the invalidated bright sample), identified using the UMAP dimensionality-reduction technique detailed in Appendix~\ref{app:template_mismatch}.
  \item Hot stars (Bit 0): the second most frequent cause of radial velocity invalidation ($33.2\%$), occurring when a star's assigned template temperature is too hot to yield a reliable RVS measurement \citep{Blomme2023, LL:RHB-013, DR4-DPACP-240}.
  \end{itemize}
At $\grvsext = 14$ the pipeline transitions to the FAINT sample: the
template-mismatch check, restricted to the BRIGHT sample, drops to zero,
and the overall invalidation rate rises steeply as the S/N degrades,
ultimately flagging $77.8\%$ of the produced faint sources. The
invalidations are driven by two limits:

\begin{itemize}
\item Outlier probability (Bit 23): the dominant filter for the
faint sample (accounting for $88.9\%$ of these invalidated sources). It is based on the
machine-learning parameter \texttt{rv\_single\_outlier\_probability}
\citep{DR4-DPACP-233}. The adopted magnitude-dependent threshold and its
justification are detailed in Appendix~\ref{app:outlier_probability}.

\item Faint-star limit (Bit 5): All sources fainter than
$\grvsext = 16$ have their \vr\ systematically invalidated, accounting
for $50.6\%$ of the invalidations in the faint sample. This limit does not correspond to
a sharp instrumental cutoff: while the onboard selection nominally limits
RVS observations to $\obgrvs \leq 16.2$, the onboard magnitude
estimates are imprecise, meaning the external magnitudes (\grvsext) of the
observed sources extend well beyond this value. At these magnitudes, the
expected S/N of the combined spectra is well below unity, and the vast
majority of the measurements are noise-dominated. Indeed, most of the
sources fainter than $\grvsext = 16$ are simultaneously flagged by the
outlier-probability filter (Bit 23), because its magnitude-dependent threshold
(Appendix~\ref{app:outlier_probability}) reaches zero at exactly
$\grvsext = 16$ for the stars to which it applies. Furthermore, the validation effort available for \gaia\ DR4 did not allow for a thorough
characterisation of the reliability of the results beyond this limit. The
faint-star criterion therefore acts as an overarching safety filter, applied
independently of the template temperature.
\end{itemize}

The \vr\ invalidation fractions (Fig.~\ref{fig:FractionValidAttempted}, top-right panel) exhibit two notable behaviours. First, both the \texttt{hot\_star} and \texttt{template\_mismatch} fractions step up abruptly at $\grvsext = 12$. The hot-star threshold tightens at this magnitude (from $\teff > 14\,500$~K to $\teff > 8500$~K; Table~\ref{tab:rvinvalidreason}). Meanwhile, stars fainter than $\grvsext = 12$ lacking available atmospheric parameters are assigned default solar values (Appendix~\ref{sec:appendix_atmparams}), making this default-template subset by far the largest contributor to the UMAP mismatch identifications (Appendix~\ref{app:template_mismatch}). Additionally, the high fraction of \texttt{template\_mismatch} invalidations at the very bright end ($\grvsext \lesssim 3$) simply reflects the extremely small number of sources per bin.
In terms of global data volume, the overall invalidation is dominated by
the outlier-probability and faint-limit criteria, because the produced
sources are heavily concentrated at the faint end
(Fig.~\ref{fig:FractionValidAttempted}, bottom-left panel).

\begin{figure*}
\sidecaption
    \includegraphics[width=12cm]{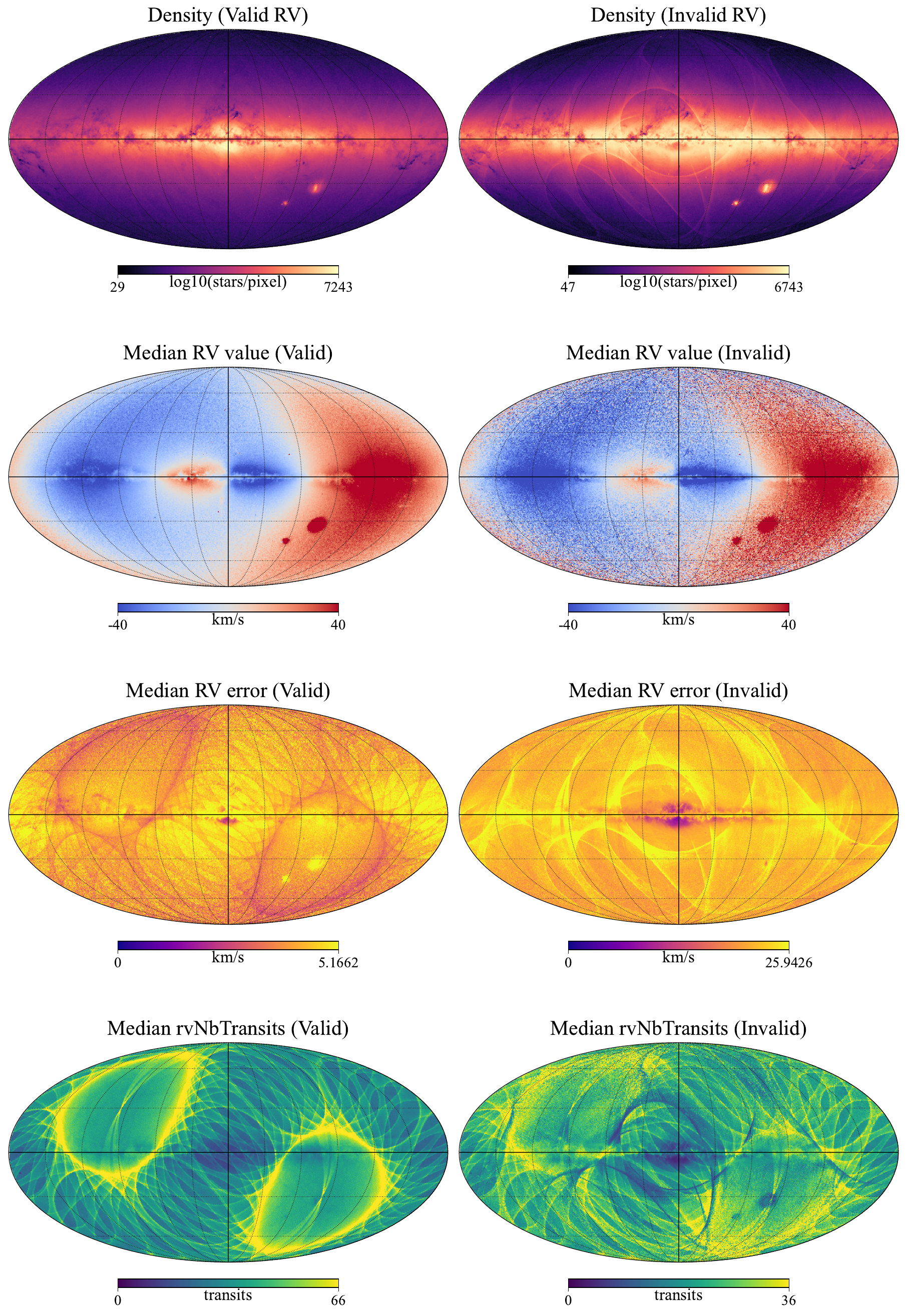}
    \caption{Distribution and median properties of the radial velocity
sample across the sky, in HEALPix maps in Galactic coordinates at level 7
($N_{\rm side} = 128$, i.e. 196\,608 pixels of about $0.21$ deg$^2$ each).
The left column shows the valid radial velocities, the right column the
invalid (but published) ones. From top to bottom: source density, median
radial velocity, median radial velocity error, and median number of
transits. Note that, except for the median radial velocity, the colour
scales of the two columns differ, in order to preserve the visibility of
the features in each sample.}
    \label{fig:rv_maps}
\end{figure*}

Figure~\ref{fig:rv_maps} compares the sky distributions and the median
properties of the valid and invalid samples. Both density maps (top row)
are concentrated towards the Galactic plane, but in the invalid sample the
imprint of the scanning law is much more prominent, with the caustic arcs
standing out against a smoother background: the regions covered by fewer
transits yield noisier measurements, which are more frequently
invalidated. The maps of the median number of transits (bottom row) show
the same complementarity: the valid sample reproduces the well-ordered
pattern of the scanning law, whereas the invalid sample is dominated by
small transit numbers and appears far less structured. The median
uncertainties of the invalid sample (third row) are about five times
larger than those of the valid one (note the different colour scales of
the two columns) and are less clearly correlated with the number of
transits; the smallest invalid uncertainties are found towards the
Galactic plane and bulge, where relatively bright stars are invalidated by
criteria unrelated to the measurement noise (e.g. contamination in crowded
fields).

Remarkably, the map of the median radial velocity of the invalid
sample (second row) displays the same large-scale kinematic structure as the valid one
(the Galactic rotation pattern, the Magellanic Clouds). This reflects two
facts: the per-pixel median is robust, so an ensemble of individually
unreliable but statistically unbiased measurements can still trace the
mean velocity field (the noisy speckle at high latitudes, where each pixel
contains few stars, shows the actual scatter of the individual values);
and the FAINT-sample filters deliberately prioritise purity over
completeness, so that a substantial number of genuinely valid measurements
are among the invalidated ones (Appendix~\ref{app:outlier_probability}).
Both aspects support the \gaia\ DR4 choice of publishing the invalid
measurements: statistical analyses may still exploit them, provided the
individual values are treated with the appropriate caution. The properties
of the valid multi-transit radial velocities are described in
\citet{DR4-DPACP-249}.

\section{Production of the $G_{\rm RVS}$ photometry (\texttt{grvs\_mag})}\label{sec:grvs}

The $G_{\rm RVS}$ magnitude quantifies the flux collected in the RVS
spectra over the narrow RVS bandwidth, which extends over 24~nm from 846
to 870~nm around the \ion{Ca}{ii} triplet \citep[see][for the definition
and properties of the passband]{Sartoretti23}. It should not be confused
with the external magnitude estimate \grvsext\ derived from the $G$ and
$G_{\rm RP}$ photometry, nor with the onboard magnitude \obgrvs\ (see
Sect.~\ref{sec:notation}). The measured magnitudes are stored in the field
\texttt{grvs\_mag}: the epoch values in the DataLink tables
\texttt{rvs\_epoch\_parameters\_single} and
\texttt{rvs\_epoch\_parameters\_double}, and the source values in the TAP
tables \texttt{all\_source\_rvs} and \texttt{gaia\_source}.
Unlike the other RVS products, the $G_{\rm RVS}$ photometry has no
dedicated \gaia\ DR4 companion paper; this section therefore provides a
self-contained description of its derivation, its invalidation, and the
properties of the published values.

\subsection{Production of the epoch \texttt{grvs\_mag}}\label{sec:epochgrv}

The calibrated CCD fluxes ($f_{\rm GRVS}^{\rm CCD}$) associated with a given transit, produced as described in Step 11 of Sect.~\ref{sec:ccdspectra}, are combined to derive the total epoch flux, $f_{\rm GRVS}^{\rm epoch}$. The combination method depends on the number of available CCDs for the transit: $f_{\rm GRVS}^{\rm epoch}$ is taken directly as the single CCD flux if only one is available, as the mean of the fluxes if two are available, and as the median if all three CCDs are available. Note that transits detected as double-lined also receive a single epoch $G_{\rm RVS}$, corresponding to the total flux of the system. Because this combination is executed during the Full Extraction stage, no magnitude limit is imposed, unlike the radial velocity extraction performed later in the STA stage. Consequently, epoch fluxes are computed for all transits, including those of very faint sources. We note that negative values for $f_{\rm GRVS}^{\rm epoch}$ can occasionally occur, generally for these faint stars when the subtracted background has been overestimated. In such cases, the epoch magnitude cannot be computed and is therefore not provided. For strictly positive fluxes, the epoch flux is converted into an epoch magnitude, $G_{\rm RVS}^{\rm epoch}$, using the following relation
\begin{equation}
G_{\rm RVS}^{\rm epoch} = -2.5\log_{10}\left(f_{\rm GRVS}^{\rm epoch}\right) + ZP_{\rm GRVS} \, .
\end{equation}

\subsubsection{Computation and calibration of flux uncertainties}\label{sec:epochgrv_errors}

The uncertainty associated with the epoch flux, denoted $\sigma_{f_{\rm GRVS}}^{\rm epoch}$, is evaluated in two steps: computation of an internal error, followed by an empirical calibration. This uncertainty is not populated when $f_{\rm GRVS}^{\rm epoch} \leq 0$.

First, the internal flux error of each CCD spectrum $i$ of the transit,
$\sigma_{{\rm int}, i}^{\rm CCD}$, is obtained from the quadratic sum of the
flux errors of its samples, divided by the exposure time and propagated through
the same flux-loss correction as the flux itself. The rescaling to the
reference zero point is a multiplication by a constant and therefore leaves the
relative error unchanged; only the error on the zero point of the CCD has to be
added in quadrature
\begin{equation}
\sigma_{{\rm int}, i}^{\rm CCD} = f_{{\rm GRVS}, i}^{\rm CCD}
\sqrt{\left(\frac{\sigma_{F, i}}{F_{i}}\right)^{2}
+ \left(\frac{\ln 10}{2.5}\,\sigma_{ZP, i}\right)^{2}} \, ,
\end{equation}
where $F_{i}$ and $\sigma_{F, i}$ are the flux and its propagated error before
the rescaling, $f_{{\rm GRVS}, i}^{\rm CCD}$ is the rescaled flux, and
$\sigma_{ZP, i}$ is the error on the zero point of that CCD.

The internal epoch flux error, $\sigma_{\rm int}^{\rm epoch}$, then depends on
the number of available CCD spectra. With a single CCD it is the propagated
error itself,
\begin{equation}
f_{\rm GRVS}^{\rm epoch} = f_{{\rm GRVS}, 1}^{\rm CCD} \, , \qquad
\sigma_{\rm int}^{\rm epoch} = \sigma_{{\rm int}, 1}^{\rm CCD} \, .
\end{equation}
With two CCDs the epoch flux is their mean and the error is the error on that
mean, estimated from the dispersion of the two fluxes,
\begin{equation}
f_{\rm GRVS}^{\rm epoch} = \mathrm{mean}\left(f_{{\rm GRVS}, i}^{\rm CCD}\right) \, , \qquad
\sigma_{\rm int}^{\rm epoch} =
\frac{\mathrm{std}\left(f_{{\rm GRVS}, i}^{\rm CCD}\right)}{\sqrt{2}} \, ,
\end{equation}
and with three CCDs the epoch flux is their median and the error is derived from
the median of the absolute deviations from that median,
\begin{equation}
\sigma_{\rm int}^{\rm epoch} =
\mathrm{median}\left(\left|f_{{\rm GRVS}, i}^{\rm CCD}
- f_{\rm GRVS}^{\rm epoch}\right|\right) \times \frac{\sqrt{\pi/2}}{\sqrt{3}} \, .
\end{equation}
Estimating a dispersion from two or three values is both noisy and biased low.
For two CCDs the sample standard deviation is used without the small-sample
correction $c_4(2) = \sqrt{2/\pi}$, and is therefore low on average by the
factor $1/c_4(2) = 1.25$; having a single degree of freedom, it also returns
values close to zero from time to time. For three CCDs the median absolute
deviation is used unscaled, without the usual $1.4826$ consistency factor;
$\sqrt{\pi/2}$ is in any case the conversion factor of the mean, not of the
median, absolute deviation; one of the three absolute deviations from the
median is always zero; and the factor $1.16$ relating the uncertainty of the
median of three values to that of their mean is missing. Together these
effects make the estimator low on average by about a factor of $2$. Unlike the
two-CCD case, this bias has no simple analytic form and was obtained from
Monte Carlo simulations of Gaussian CCD fluxes. Being a dispersion among the CCD
spectra of the same transit, the estimator is in addition blind to any error
component common to those spectra, which cancels in the deviations; these
small-number and common-mode effects need not exhaust the reasons for the
underestimation. The empirical
calibration described below is what brings the published uncertainties to the
right scale; applying the small-sample corrections appropriate to the number of
CCDs, together with a floor given by the propagated CCD errors, is foreseen for
\gaia\ DR5.

Because these internal flux errors were found to be systematically underestimated, an empirical calibration, applied during the post-processing (Sect.~\ref{sec:postproc}), is used to derive the published epoch flux error. This calibration was established by analysing the statistical distribution of the transit flux residuals. For each transit, a residual is calculated as $(f - f_{\rm ref}) / \sigma_{\rm int}$, where $f$ and $\sigma_{\rm int}$ are the transit flux and its internal error, and $f_{\rm ref}$ is the median of all transit fluxes for a given source. A source-level z-score is then derived by computing the robust standard deviation of these transit residuals. Finally, the source z-scores are grouped into magnitude bins, and the median z-score within each bin is used to fit the calibration model, resulting in the following correction at the epoch level
\begin{equation}
\sigma_{f_{\rm GRVS}}^{\rm epoch} = \sqrt{A^2 + \left(B \times \sigma_{\rm int}^{\rm epoch}\right)^2} \, .
\end{equation}

In this model, the parameter $A$ is formulated as
\begin{equation}
A = 0.4 \ln(10) \, \sigma_{\rm min} \exp\left[0.4 \ln(10) \left(ZP_{\rm GRVS} - \grvsext\right)\right] \, ,
\end{equation}
with a minimum magnitude error limit of $\sigma_{\rm min} = 0.01$ mag and the
\grvs\ zero point $ZP_{\rm GRVS} = 21.318467$. Note that $A$ is built from the
flux expected from \grvsext\ and not from the measured epoch flux: it
corresponds to a floor of $0.01$~mag only when the two agree.

The parameter $B$ is a fifth-degree polynomial function of \grvsext. This polynomial is strictly valid within the magnitude range $\grvsext \in [7, 14]$; outside this domain, $B$ is held constant at its boundary values, such that $B(\grvsext < 7) = B(7)$ and $B(\grvsext > 14) = B(14)$. The polynomial is given by
\begin{equation}
B\left(\grvsext\right) = \sum_{i=0}^{5} c_i \left(\grvsext\right)^i \, ,
\end{equation}
where the coefficients, in ascending order of degree, are $c_0 = 747.268332816703$, $c_1 = -355.532508002744$, $c_2 = 66.925944991950$, $c_3 = -6.193871514068$, $c_4 = 0.282508353791$, and $c_5 = -0.005091433694$.

Finally, the uncertainty associated with the epoch magnitude, $\sigma_{G_{\rm RVS}}^{\rm epoch}$, is derived from the calibrated flux error using standard error propagation
\begin{equation}
\sigma_{G_{\rm RVS}}^{\rm epoch} = \frac{2.5}{\ln(10)} \frac{\sigma_{f_{\rm GRVS}}^{\rm epoch}}{f_{\rm GRVS}^{\rm epoch}} \, .
\end{equation}
As with the flux uncertainty, the magnitude error cannot be computed and is therefore not populated when $f_{\rm GRVS}^{\rm epoch} \leq 0$.
Within the \texttt{rvs\_epoch\_parameters\_single} and \texttt{rvs\_epoch\_parameters\_double} archive tables, the calibrated epoch flux ($f_{\rm GRVS}^{\rm epoch}$) and magnitude ($G_{\rm RVS}^{\rm epoch}$), together with their respective uncertainties ($\sigma_{f_{\rm GRVS}}^{\rm epoch}$ and $\sigma_{G_{\rm RVS}}^{\rm epoch}$), correspond to the columns \texttt{grvs\_flux}, \texttt{grvs\_mag}, \texttt{grvs\_flux\_error}, and \texttt{grvs\_mag\_error}, respectively.

\subsubsection{Invalidation of the epoch \texttt{grvs\_mag}}\label{sec:epoch_grvs_invalidation}

Both valid and invalid epoch \grvs\ measurements (\texttt{grvs\_mag}) are published in the \texttt{rvs\_epoch\_parameters\_single} and \texttt{rvs\_epoch\_parameters\_double} tables. Measurements deemed invalid have their \texttt{grvs\_validity\_flag} set to \texttt{False}, and the specific causes for rejection are encoded as activated bits in the \texttt{grvs\_invalid\_reason} field. 

As with the other epoch measurements, epoch \grvs\ measurements are invalidated during two distinct phases: the main pipeline processing (P) or the subsequent post-processing validation (PP). When a measurement is invalidated during the main processing phase, its corresponding epoch flux ($f_{\rm GRVS}^{\rm epoch}$; \texttt{grvs\_flux}) is excluded from the computation of the multi-transit \grvs\ magnitude. Conversely, if a measurement is only flagged during post-processing, its $f_{\rm GRVS}^{\rm epoch}$ value has already been included in the multi-transit flux and magnitude calculations. Table~\ref{tab:epoch_grvs_invalidreason} lists the per-transit \grvs\ invalidation reasons, their relative occurrence rates, and indicates whether the invalidation took place during the P or PP phase. The criteria are the following: \texttt{star\_too\_faint} invalidates the epoch magnitudes of sources with $\grvsext > 14.4$ (Table~\ref{tab:cu6spe_maglimits}); \texttt{deblended} and \texttt{contamination} flag transits in which at least one CCD spectrum was deblended (Step~9, Sect.~\ref{sec:ccdspectra}) or affected by a contaminant (Steps~7 and~13); \texttt{large\_uncertainty} flags measurements with an excessive magnitude error (\texttt{grvs\_mag\_error} $> 16$~mag); \texttt{outside\_range} flags epoch fluxes falling below the minimum-flux threshold (a criterion also applied to the multi-transit \grvs, as described in Sect.~\ref{sec:multigrvsinvalid}); \texttt{duplicated\_transit} flags duplicated transits (\texttt{ccd\_invalid\_reason} = 71); and \texttt{unreliable\_interval} flags the transits of sources fainter than $\grvsext = 10$ acquired in two time intervals, OBMT $5496.00$--$5576.00$ and OBMT $5853.96$--$5904.63$~rev, in which the epoch \grvs\ residuals were found during the validation to be much larger than in the rest of the mission; the origin of this degradation is not understood.

\begin{table}[ht]
\caption{Invalidation reasons of the epoch \grvs\ magnitudes.}
\label{tab:epoch_grvs_invalidreason}
\centering
\small 
\setlength{\tabcolsep}{4pt} 
\begin{tabular}{r l c r}
\hline\hline
Bit & \texttt{grvs\_invalid\_reason}  & Stage & Invalid [\%] \\
\hline
1 & \texttt{star\_too\_faint} & PP & 82.73 \\
2 & \texttt{deblended} & P & 36.91 \\
3 & \texttt{contamination} & P & 19.42 \\
5 & \texttt{large\_uncertainty} & PP & 3.53 \\
7 & \texttt{outside\_range} & PP & 75.40 \\
8 & \texttt{duplicated\_transit} & P & 0.005 \\
9 & \texttt{unreliable\_interval} & PP & 3.04 \\
\hline
\end{tabular}
\tablefoot{Only the transits with a computed epoch magnitude are considered. Percentages are given with respect to the total number of invalid \grvs\ measurements ($N_{\mathrm{inv}} = 4\,968\,929\,976$). Out of all $6\,075\,345\,849$ computed measurements, $81.8\%$ are invalid. A \grvs\ measurement can be invalidated for multiple reasons. Stage abbreviations: P = invalidation during processing; PP = invalidation during post-processing. Missing bit indices correspond to unused criteria, except bit~4, which flags the epochs for which no value was produced and which are not included in these statistics.}
\end{table}
\subsubsection{Statistical parameters of the \texttt{grvs\_mag} time series}

Several statistical parameters are derived for stars with $\grvsext \le 14$. These parameters are computed using only the valid epoch \grvs\ measurements that remain after the main processing. Specifically, measurements invalidated during the main processing (marked with P in Table~\ref{tab:epoch_grvs_invalidreason}) are excluded, as are any transits flagged as double-lined or as containing emission lines. Furthermore, sources classified globally as double-lined spectroscopic binaries (flagged as \texttt{rv\_assumed\_sb2} in \texttt{all\_source\_rvs}) are entirely excluded from the time-series analysis.

The computed parameters include the median, mean, median absolute deviation (MAD), standard deviation, and the 5th and 95th percentiles. Two caveats concern the MAD: unlike \texttt{vbroad\_mad} and \texttt{rv\_mad}, \texttt{grvs\_mag\_mad} is not normalised, i.e. it is not multiplied by the factor $1.4826$ that makes the MAD a consistent estimator of the standard deviation of a normal distribution; and, owing to a coding error, its value is meaningless when $\texttt{grvs\_mag\_nb\_transits} = 0$ and must be ignored. Outliers are identified with the same IQR criterion as for the radial velocity time series (Sect.~\ref{sec:rvtimeseries}) and recorded in \texttt{outlier\_status}; the amplitude of the time series is computed after removing them. This robust amplitude is stored in the \texttt{grvs\_mag\_amplitude\_robust} parameter, which is published alongside the other statistical parameters in the \texttt{all\_source\_rvs} table.

Note that the median of this time series (\texttt{grvs\_mag\_median}) differs from the multi-transit \texttt{grvs\_mag}, as the latter is computed from the median of the epoch fluxes rather than the epoch magnitudes (see Sect.~\ref{sec:multigrvs}).
Because the median commutes with the monotonic flux-to-magnitude conversion,
the two are equivalent as long as all the epoch fluxes are positive; they
differ for the faint sources, for which the transits with a negative measured
flux have no epoch magnitude and are therefore missing from the magnitude time
series, whereas they still contribute to the median flux. Combining in flux
avoids the bias towards brighter magnitudes that would result from retaining
only the upward fluctuations.

\subsubsection{Properties of the valid epoch \texttt{grvs\_mag}}
\label{sec:epochgrvsproperties}

The epoch magnitudes are invalidated beyond $\grvsext = 14.4$~mag
(Table~\ref{tab:cu6spe_maglimits}), and are therefore almost all invalid in
the FAINT sample. The following assessment concerns the BRIGHT sample, and
uses the valid epoch magnitudes of the sources that also have a valid
multi-transit magnitude. Given the size of the epoch dataset, it was
carried out on a random subsample of one source in a hundred (those whose
\texttt{source\_id} is a multiple of 100, a selection unrelated to the
properties of the sources): 1\,395\,972 sources, of which
1\,196\,554 have at least ten valid epoch magnitudes, for a total of about
34.6 million epoch measurements.

The repeatability of the epoch magnitudes can be measured internally, without
any external catalogue. For each source with at least ten valid transits, the
epoch magnitudes were compared with their median
$\widetilde{G}^{\mathrm{epoch}}_{\mathrm{RVS}}$ (\texttt{grvs\_mag\_median}),
and each difference was divided by its own per-transit uncertainty
\begin{equation}
r_i = \frac{G^{\mathrm{epoch}}_{\mathrm{RVS},i}
          - \widetilde{G}^{\mathrm{epoch}}_{\mathrm{RVS}}}
           {\sigma^{\mathrm{epoch}}_{G_{\mathrm{RVS}},i}} .
\end{equation}
The multi-transit \texttt{grvs\_mag} was not used as the reference, because it
comes from a slightly different set of transits (Sect.~\ref{sec:multigrvs}).
Each transit is divided by its own uncertainty because this uncertainty varies
from transit to transit, depending on how many CCD spectra survived the
processing. The robust dispersion $z$ of the $r_i$ (half the 16th--84th
percentile interval) was then computed for each source, and its median taken
in bins of $\grvsext$. If the published uncertainties matched the observed
scatter, $z$ would be equal to one.

\begin{figure}[ht!]
\centering
\includegraphics[width=\hsize]{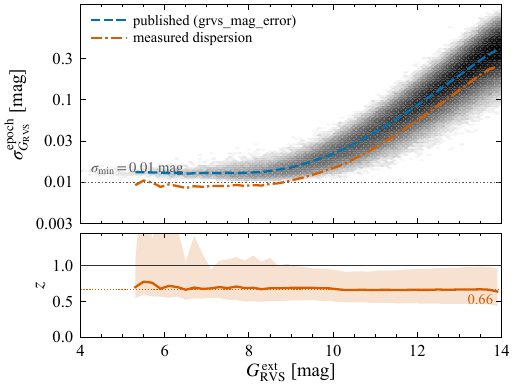}
\caption{Published and measured uncertainty of the epoch \texttt{grvs\_mag},
 as a function of the external apparent magnitude, for the valid epoch
magnitudes of the BRIGHT sample. \emph{Top:} the grey map shows the density
of the published median epoch uncertainty per source
(\texttt{grvs\_mag\_error}); the blue dashed line is its median in bins of
$0.2$~mag and the orange dash-dotted line the corresponding measured
dispersion of the epoch magnitudes, $z\,\sigma^{\mathrm{epoch}}_{G_{\rm RVS}}$.
The dotted horizontal line marks the floor
$\sigma_{\mathrm{min}} = 0.01$~mag adopted in the $A$ term of the error
model, which dominates the quoted uncertainty up to
$\grvsext \simeq 12.5$~mag. \emph{Bottom:} the ratio $z$ of the measured dispersion to the published uncertainty, that is
the robust dispersion of the residuals of the epoch magnitudes about their
median, each normalised by its own uncertainty; the shaded band encloses the
16th--84th percentiles of the source distribution, and the dotted line the
median value of $0.66$. Unity, indicated by the solid line, would be
obtained if the published uncertainties described the observed
transit-to-transit scatter.
}
\label{fig:epochgrvserrors}
\end{figure}

Figure~\ref{fig:epochgrvserrors} shows the result: $z = 0.66$, constant to
within $\pm 0.03$ from $\grvsext = 5$ to $14$~mag. The real scatter of the
epoch magnitudes is thus about two thirds of the published uncertainties,
which are conservative by a factor of $\simeq 1.5$. Two regimes of the error
model (Sect.~\ref{sec:epochgrv_errors}) must be distinguished. The term $A$ is
a fixed fractional flux error,
$A/f_{\mathrm{G_{RVS}}} = 0.4\ln(10)\,\sigma_{\mathrm{min}} = 0.0092$, that is
the floor $\sigma_{\mathrm{min}} = 0.01$~mag. The upper panel shows that the
published uncertainty follows this floor up to $\grvsext \simeq 12.5$~mag, and
that the photometric term $B\,\sigma^{\mathrm{epoch}}_{\mathrm{int}}$ dominates
beyond. For the brighter stars the published uncertainty is therefore the
floor itself, and the true repeatability is better: about $0.007$~mag. For the
fainter stars, the factor $1.5$ is a real overestimation of the calibrated
uncertainties. Users can thus take the published uncertainties 
 \texttt{grvs\_mag\_error} as an upper limit
of the random uncertainty. Note that no variability filter was applied: part
of the measured scatter is intrinsic, so $0.66$ is itself an upper limit.

Because the internal error is built differently depending on the number of
CCD spectra available (Sect.~\ref{sec:epochgrv_errors}), $z$ was also
computed separately for the three cases, on a subsample of $3.3\times 10^{7}$
valid epoch magnitudes belonging to $1.2$ million BRIGHT sources with
$7 < \grvsext < 14$ and at least ten valid epoch magnitudes each. These come
overwhelmingly from three-CCD transits (about $91\%$), the remainder from
two-CCD (about $9\%$) and single-CCD ($0.04\%$) transits. We obtain
$z \simeq 0.72$ for three CCDs, $0.44$ for two, and $1.6$ for the single
CCD. The calibration is therefore not equally conservative in the three
cases: it is tuned on the dominant three-CCD population, whose internal
error is the most underestimated, and consequently over-corrects the
two-CCD transits, whose dispersion estimate is closer to the truth. Since $B$ is fitted on the three-CCD
population, $z$ should scale with the bias of the internal estimator: the
predicted ratio between the two- and three-CCD classes, $1.25/2 = 0.63$,
matches the measured $0.61$. The
single-CCD transits are the only ones whose published uncertainties are
underestimated, by about a factor $1.6$; they start from a propagated error
rather than from a dispersion, to which the empirical term $B$, fitted on
dispersion-based estimates, does not transfer. Users
needing per-transit uncertainties for these rare transits should treat them
accordingly. 

This result concerns the epoch uncertainties only. The multi-transit
uncertainty is not propagated from them, but is the standard error of the
median of the epoch fluxes (Sect.~\ref{sec:multigrvs}).

\subsection{Production of the multi-transit \texttt{grvs\_mag}}\label{sec:multigrvs}

To derive the multi-transit stellar flux for a given source, we combine its corresponding calibrated epoch fluxes, $f_{\rm GRVS}^{\rm epoch}$, produced as described in Sect.~\ref{sec:epochgrv}. This combination is performed during the multi-transit analysis (MTA) stage of the STAMTA pipeline (Appendix~\ref{app:stamta}).

Before combining the epoch fluxes, a filtering process is applied to ensure photometric quality. Epochs for which \grvs\ is flagged as invalid at the beginning of the STAMTA processing (marked with P in Table~\ref{tab:epoch_grvs_invalidreason}) are discarded; Table~\ref{tab:inclusion} summarises the resulting input. To prevent flux contamination from nearby sources, deblended transits (i.e. transits for which at least one CCD required deblending; see Step~9 in Sect.~\ref{sec:ccdspectra}) and transits for which at least one CCD is affected by a background source (see Step~7 in Sect.~\ref{sec:ccdspectra}) are also excluded. These transits are not excluded from the multi-transit \vr\ computation because, statistically, they show no significant impact on the \vr\ measurements, whereas they introduce systematic shifts in \grvs.

In addition, sources assumed to be SB2 systems (flagged with \texttt{rv\_assumed\_sb2}) or emission-line stars (with \texttt{fraction\_emission\_lines}$>0.4$) are excluded entirely from the MTA processing. Consequently, they do not receive a combined multi-transit \grvs, even if their individual epoch values are valid. However, the individual epoch flux and magnitude measurements for these sources are still published in the \texttt{rvs\_epoch\_parameters\_double} and \texttt{rvs\_epoch\_parameters\_single} tables and can be used to compute a multi-transit \grvs\ externally.

In addition, sources that have zero valid transits remaining after filtering have no multi-transit magnitude computed. In total, 3\,344\,607 sources in the BRIGHT sample ($\texttt{external\_apparent\_grvs} \le 14$) and 78\,701\,898 in the FAINT sample ($\texttt{external\_apparent\_grvs} > 14$) are in this situation. For all these sources, the external magnitude \grvsext\ (\texttt{external\_apparent\_grvs}), available for essentially all the sources (Sect.~\ref{sec:notation}), can be used instead.

If at least one transit remains after filtering, the multi-transit flux, $f_{\rm GRVS}^{\rm multi}$, is computed as the median of the valid epoch fluxes. As with the epoch photometry, negative values for $f_{\rm GRVS}^{\rm multi}$ can occasionally occur for faint stars due to an overestimation of the subtracted background. The uncertainty associated with the multi-transit flux, $\sigma_{f_{\rm GRVS}}^{\rm multi}$, is defined as the standard error of the median of the epoch measurements used in the combination, $\sqrt{\pi/2}\,\mathrm{sd}(f_{\rm GRVS}^{\rm epoch})/\sqrt{N}$, where $N$ is the number of epoch fluxes combined (\texttt{grvs\_mag\_nb\_transits}). When a single transit remains, this expression is undefined and the flux and its uncertainty are simply those of that transit, $f_{\rm GRVS}^{\rm multi} = f_{\rm GRVS}^{\rm epoch}$ and $\sigma_{f_{\rm GRVS}}^{\rm multi} = \sigma_{f_{\rm GRVS}}^{\rm epoch}$; the corresponding magnitude uncertainty is then formed exactly as for the other sources, with Eqs.~(\ref{eq:sigmagmulti}) and (\ref{eq:sigmamulti}). This uncertainty is not computed when $f_{\rm GRVS}^{\rm multi} \le 0$.

For strictly positive multi-transit fluxes, the flux is converted into a multi-transit magnitude, $G_{\rm RVS}^{\rm multi}$, using the established zero point ($ZP_{\rm GRVS} = 21.318467$)
\begin{equation}
G_{\rm RVS}^{\rm multi} = -2.5 \log_{10}\left(f_{\rm GRVS}^{\rm multi}\right) + ZP_{\rm GRVS} \, .
\end{equation}

The uncertainty associated with the multi-transit magnitude, $\sigma_{G_{\rm RVS}}^{\rm multi}$, is calculated by adding in quadrature a flux-derived uncertainty, denoted $\sigma$, and a constant calibration floor of $0.002$ mag
\begin{equation}
\sigma_{G_{\rm RVS}}^{\rm multi} = \sqrt{\sigma^2 + 0.002^2} \, .
\label{eq:sigmagmulti}
\end{equation}
Under standard error propagation, $\sigma$ is defined as
\begin{equation}
\sigma = \frac{2.5}{\ln(10)} \frac{\sigma_{f_{\rm GRVS}}^{\rm multi}}{f_{\rm GRVS}^{\rm multi}} \, .
\label{eq:sigmamulti}
\end{equation}
However, we note a coding error in the processing of faint sources, specifically those with an external apparent magnitude $\grvsext > 14$. For these faint sources, the published value of $\sigma$ was incorrectly computed as
\begin{equation}
\sigma = \frac{2.5}{\ln(10)} \frac{\sigma_{f_{\rm GRVS}}^{\rm multi}}{1.016 f_{\rm GRVS}^{\rm multi} + 25} \, .
\end{equation}
Consequently, the magnitude uncertainties for faint sources may be slightly underestimated in the published catalogue.

Within the \texttt{all\_source\_rvs} archive table, the multi-transit flux ($f_{\rm GRVS}^{\rm multi}$) and magnitude ($G_{\rm RVS}^{\rm multi}$), along with the flux uncertainty ($\sigma_{f_{\rm GRVS}}^{\rm multi}$) and the magnitude uncertainty ($\sigma_{G_{\rm RVS}}^{\rm multi}$), correspond to the column names \texttt{grvs\_flux}, \texttt{grvs\_mag}, \texttt{grvs\_flux\_error}, and \texttt{grvs\_mag\_error}. The number of valid transits used is stored as \texttt{grvs\_mag\_nb\_transits}, and the non-RVS photometric estimate as \texttt{external\_apparent\_grvs}. 

\subsubsection{Invalidation of the multi-transit \texttt{grvs\_mag}}\label{sec:multigrvsinvalid}

As with all multi-transit products, the invalidation of the computed combined $G_{\rm RVS}$ magnitudes occurs entirely during the post-processing stage. Both valid and invalid \grvs\ magnitudes are published, with their validity flags and invalidation reasons (Sect.~\ref{sec:pubmeanrv}).

The invalidation flags described in this section apply to the computed multi-transit values. Of these, 36\,367\,135 sources are successfully validated in the BRIGHT sample (with 948\,924 invalidated) and 93\,914\,998 in the FAINT sample (with 98\,970\,018 invalidated).

\begin{figure}[ht!]
   \centering
   \includegraphics[width=\hsize]{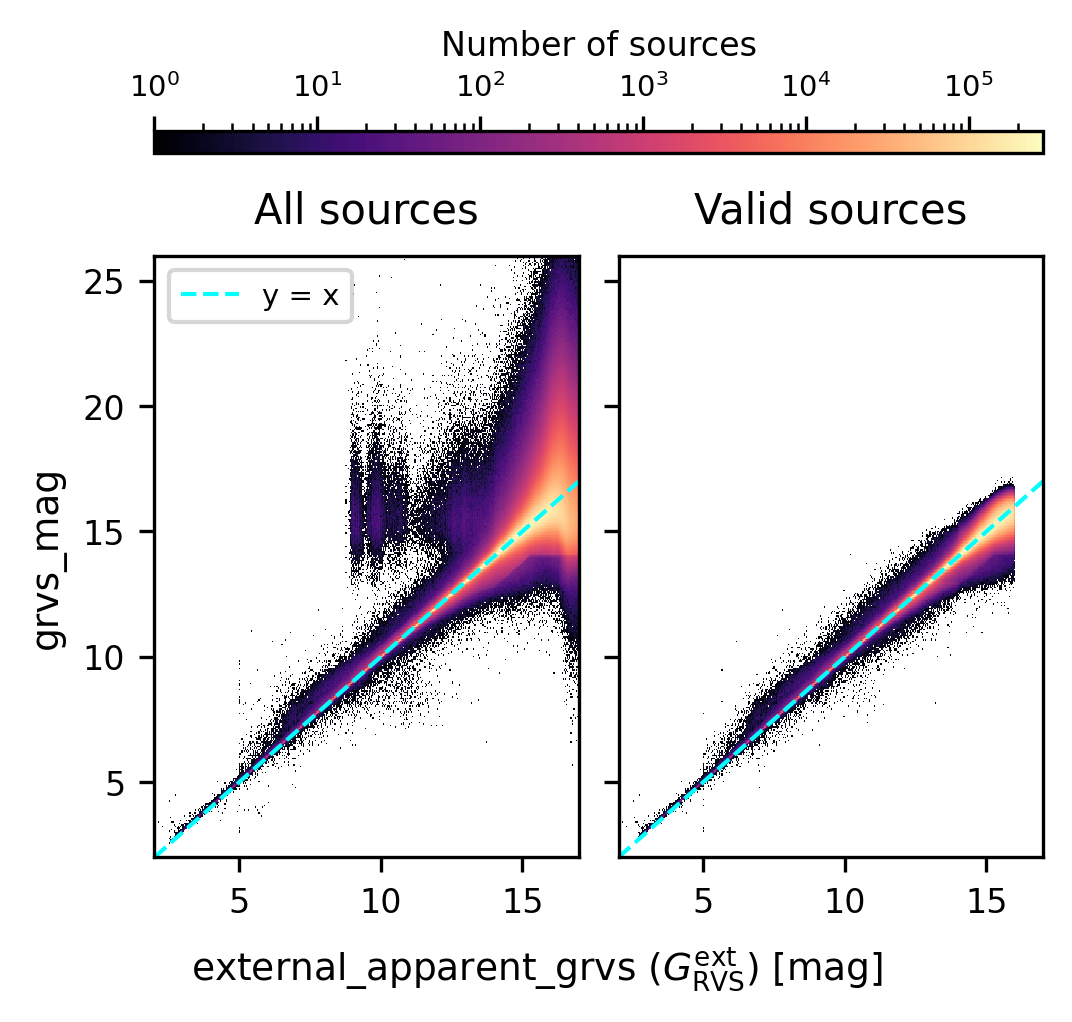}
      \caption{Density distribution of the computed multi-transit \texttt{grvs\_mag} magnitude as a function of the external estimate (\texttt{external\_apparent\_grvs}). \emph{Left:} All computed sources prior to validation, revealing prominent artefact clouds primarily caused by insufficient transit sampling or flux overestimations at the faint end. \emph{Right:} The cleaned sample after applying the post-processing invalidation criteria detailed in Table~\ref{tab:grvsinvalidreason}. The dashed cyan line denotes the exact 1:1 relation ($y=x$). The colour scale indicates the number of sources per bin on a logarithmic scale.}
         \label{fig:grvs_validation_impact}
   \end{figure}

Figure~\ref{fig:FractionValidAttempted} shows the fraction of valid to produced multi-transit \texttt{grvs\_mag} values as a function of the external apparent magnitude, \grvsext. The overall effectiveness of this validation process is demonstrated in Fig.~\ref{fig:grvs_validation_impact}, which compares the computed $G_{\rm RVS}$ against the external photometric estimate before and after all invalidation filters are applied. Finally, Table~\ref{tab:grvsinvalidreason} details the specific invalidation criteria responsible for this cleaning and their occurrence rates in both regimes.

The reasons for invalidation differ strongly between the two magnitude regimes. In the BRIGHT sample, almost all invalidations (99.6\%) are caused by the source having too few valid transits to compute a reliable multi-transit value (bit~4 \texttt{too\_few\_transits} Table~\ref{tab:grvsinvalidreason}). This criterion is necessary to filter out the spurious outlier structures visible in the un-filtered data. The filter evaluates two distinct parameters: the number of valid epochs retained for the final combination (\texttt{grvs\_mag\_nb\_transits}) and the total number of transits physically observed by the RVS instrument for that source (\texttt{nb\_transits\_total}), both published in \texttt{all\_source\_rvs}. We impose a magnitude-dependent threshold on \texttt{grvs\_mag\_nb\_transits}, based on the measured \texttt{grvs\_mag}, because fainter stars inherently require more transits to yield a reliable median flux. However, a small \texttt{grvs\_mag\_nb\_transits} does not necessarily imply a small \texttt{nb\_transits\_total}; it often simply indicates that most epochs were discarded during prior filtering stages. Consequently, we also place an absolute minimum threshold on \texttt{nb\_transits\_total}. A source with an anomalously low total number of observed transits is statistically suspicious and is therefore rejected.
The magnitude dependence of the \texttt{too\_few\_transits} and \texttt{out\_of\_range} fractions (Fig.~\ref{fig:FractionValidAttempted}, bottom-right panel) is largely driven by the number of transits usable for the computation of \grvs, which is smaller than for \vr: deblended transits and those affected by a point-background contaminant are excluded (Sect.~\ref{sec:multigrvs}). 

The bump shown by the \texttt{too\_few\_transits} invalidation between \grvsext\ 4 and 6 is due to the low number of usable transits (in many cases, only one remains) caused by the point-background contamination exclusion (Step 7 of Sect.~\ref{sec:ccdspectra}; flag stored in \texttt{ccd\_status} bit 15, Table~\ref{tab:TDccdstatus}, which results in an invalid epoch \grvs, Table~\ref{tab:epoch_grvs_invalidreason}). Note that the error in the magnitude estimation due to a background source is expected to be systematic; thus, in certain variability studies, the epoch data may still be useful even if flagged as invalid. At the very bright end ($\grvsext \lesssim 3$), both the small number of
produced sources (Fig.~\ref{fig:FractionValidAttempted}, bottom-left
panel) and the high invalidation fraction of the few remaining ones have
the same origin: most of the transits of these stars are removed because
their CCD spectra contain too many saturated samples (step 2 of
Sect.~\ref{sec:ccdspectra}). The sources whose transits are all removed
have no product at all, while those retaining only one or two transits are
treated differently by the three products: \vr\ and $v_{\rm broad}$
require at least two combined transits to be computed, whereas a
multi-transit \grvs\ is computed even from a single transit, and is then invalidated by the \texttt{too\_few\_transits} criterion, which requires
at least two valid transits (three beyond $\grvs = 13$) and more than five
observed ones (Table~\ref{tab:grvsinvalidreason}). For $v_{\rm broad}$ the
requirement is more stringent still, more than five valid transits
(Table~\ref{tab:multitransit_vbroad_invalidreason}), which explains its
high \texttt{too\_few\_transits} fraction at the bright end
(Fig.~\ref{fig:FractionValidAttempted}, middle-right panel). 

The bump shown by both criteria between \grvsext\ 9 and 11 reflects the
dip in usable transits caused by the 2D-to-1D window transition and the
associated deblending failures, described in Sect.~\ref{sec:postproc} and
visible in Fig.~\ref{fig:transit_distribution}. The dip acts directly for
\texttt{too\_few\_transits}, and through the minimum-flux threshold for
\texttt{out\_of\_range}, since the latter scales inversely with the square
root of the number of transits used.

In the FAINT sample, invalidations are heavily dominated by two overlapping criteria related to flux limitations (\texttt{out\_of\_range} and \texttt{too\_faint\_star} in Table~\ref{tab:grvsinvalidreason}): sources having a measured flux below a physical noise threshold (bit~6, 85.5\%) and sources strictly exceeding the expected magnitude limit (bit~1, 75.8\%).  The measured flux limitation (bit~6) invalidates the \texttt{grvs\_mag} measurement if the flux falls below \texttt{MinFlux}, which is defined as
\begin{equation}
\text{MinFlux}=\frac{\text{MinFlux}_{\text{CCD}}}{\sqrt{3 \times \texttt{grvs\_mag\_nb\_transits}}}
\end{equation}
where $\text{MinFlux}_{\text{CCD}}=1024\,e^-/\text{s}$. This numerator represents twice the estimated average precision of the straylight background flux integrated over a single CCD spectrum. For very faint stars, we are attempting to extract a signal that is buried in this background noise. For context, a magnitude 16 star yields an expected flux of only $\sim134\,e^-/\text{s}$ per CCD. Because the uncertainty in the background subtraction is so large relative to the signal, the measured fluxes of these faint sources frequently scatter to negative values or fall below the \texttt{MinFlux} threshold, leading to their invalidation. This rejection mechanism creates the selection effect discussed previously. Near the detection limit, only sources whose fluxes randomly scatter to extreme positive values manage to survive the bit~6 filter. To prevent these artificially brightened, noise-dominated measurements from polluting the valid dataset, the strict faint limit at $\grvsext = 16$~mag (bit~1) acts as an overarching safety filter. The motivation for the faint limit is discussed in Sect.~\ref{sec:invalidmeanrv}; for the photometry it corresponds to the empirical point where the asymmetric survival of positive noise fluctuations causes the median systematic bias ($G_{\rm RVS} - \grvsext$) to exceed our tolerance limit of approximately $-0.15$~mag.

Finally, we note that the multi-transit \texttt{contamination} flag (bit~2) must not be confused with the per-transit contamination flag applied to epoch measurements (Table~\ref{tab:epoch_grvs_invalidreason}). While the epoch-level flag excludes individual contaminated transits from the combination, the multi-transit bit~2 flag operates globally at the source level. It identifies contaminated stars by comparing the distance and magnitude difference between the target and its neighbouring sources, following the method described in Sect.~4.3.3 of \citet{Katz2023}. If this source-level contamination bit is activated, the multi-transit \texttt{grvs\_mag}, radial velocity, and \texttt{vbroad} measurements are all invalidated.

\begin{table*}[ht]
\caption{Invalidation reasons of the multi-transit \grvs\ magnitudes.}
\label{tab:grvsinvalidreason}
\centering
\small 
\setlength{\tabcolsep}{6pt}
\begin{tabular}{r l p{8.5cm} r r}
\hline\hline
Bit & \texttt{grvs\_invalid\_reason} & Criterion & BRIGHT [\%] & FAINT [\%] \\
\hline
1 & \texttt{too\_faint\_star} & \texttt{external\_apparent\_grvs} $>$ 16 mag. & -- & 75.799 \\
2 & \texttt{contamination} & List of 54\,929 contaminated stars identified using the method described in Sect.~4.3.3 of \citet{Katz2023}. & 0.380 & 0.036 \\
4 & \texttt{too\_few\_transits} & Too few valid transits: \texttt{nb\_transits\_total} $\le 5$; or \texttt{grvs\_mag\_nb\_transits} $< 2$ for sources with \texttt{grvs\_mag} $< 13$ and $\grvsext \le 14$; or \texttt{grvs\_mag\_nb\_transits} $< 3$ for sources with \texttt{grvs\_mag} $\ge 13$ or $\grvsext > 14$. & 99.664 & 39.298 \\
5 & \texttt{excessive\_uncertainty} & \texttt{grvs\_mag\_error} $>$ 16 mag. & 0.680 & 0.041 \\
6 & \texttt{out\_of\_range} & \texttt{grvs\_flux} $<$ \texttt{MinFlux}, with $\texttt{MinFlux} = \frac{1024\,e^-/\text{s}}{\sqrt{3 \times \texttt{grvs\_mag\_nb\_transits}}}$. & 7.997 & 85.543 \\
\hline
\end{tabular}
\tablefoot{Occurrence percentages in the BRIGHT ($\texttt{external\_apparent\_grvs} \le 14$) and FAINT samples. Only sources with a computed multi-transit magnitude are considered. The percentages are relative to the total number of invalidated sources in each respective sample (948\,924 in the BRIGHT sample and 98\,970\,018 in the FAINT sample). Out of the 37\,316\,059 sources with a computed \texttt{grvs\_mag} in the BRIGHT sample, $2.5\%$ are invalid; for the 192\,885\,016 such sources in the FAINT sample, $51.3\%$ are invalid. A single source can be invalidated for multiple reasons simultaneously. Missing bit indices correspond to unused criteria, except bit~3, which flags the sources for which no value was produced and which are not included in these statistics.}
\end{table*}
\subsubsection{Properties of the valid multi-transit \texttt{grvs\_mag}}\label{sec:multigrvsproperties}

\begin{figure*}
    \centering
    \includegraphics[width=\hsize]{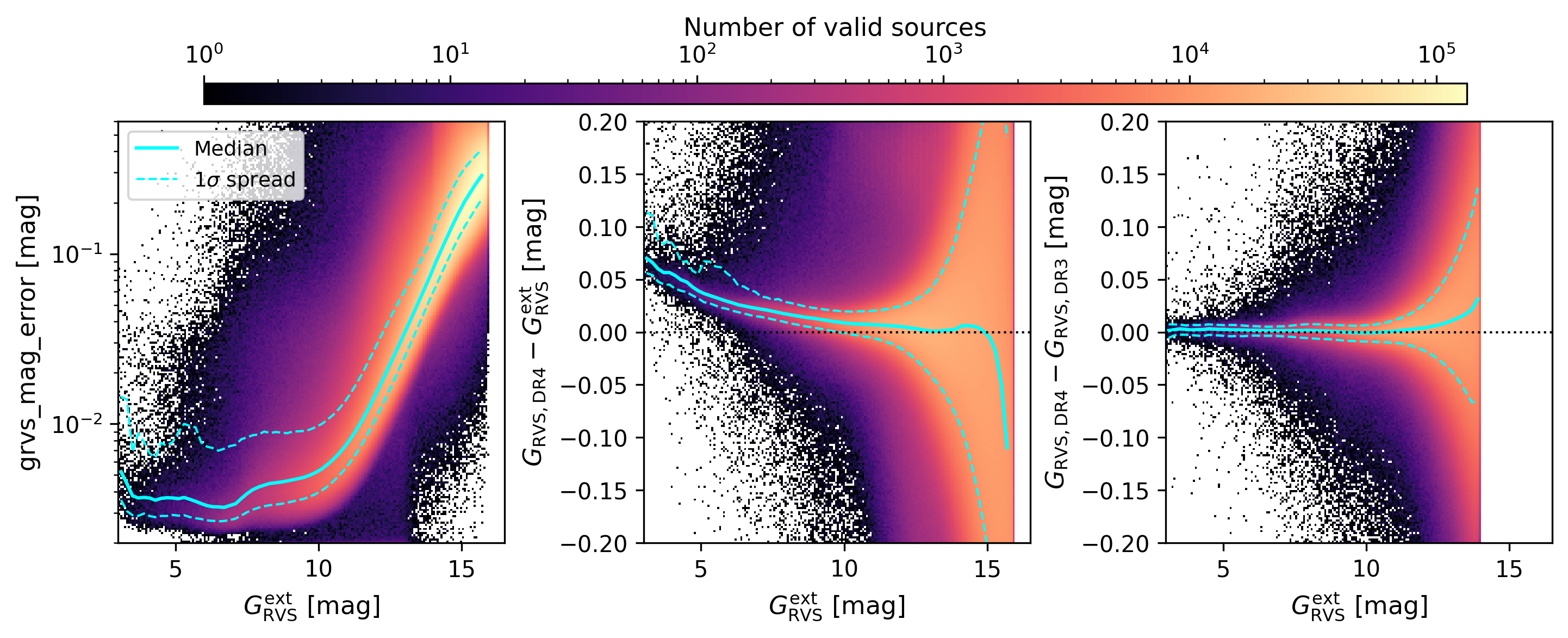}
      \caption{Performance and validation of the \gaia\ DR4 \texttt{grvs\_mag} measurements as a function of the external apparent magnitude, $\grvsext $. The background colour map indicates the number density of sources with valid \texttt{grvs\_mag} on a logarithmic scale. In all panels, the solid cyan line represents the running median, while the dashed cyan lines denote the $1\sigma$ spread (16th and 84th percentiles) calculated in 0.2 mag bins. \textit{Left:} Uncertainties of the \gaia\ DR4 measurements. \textit{Middle:} Residuals between the \gaia\ DR4 magnitudes and the external photometric catalogue $\grvsext$. \textit{Right:} Residuals between the \gaia\ DR4 and \gaia\ DR3 magnitudes.}
    \label{fig:grvs_performance}
\end{figure*}

Figure~\ref{fig:grvs_performance} illustrates the photometric performance of
the RVS. The left panel displays the median uncertainty
(\texttt{grvs\_mag\_error}) associated with valid \texttt{grvs\_mag}
measurements as a function of the external apparent magnitude, \grvsext. The
uncertainty reaches a minimum of approximately $0.004$~mag for bright stars
($\grvsext \lesssim 8$~mag) and rises steadily with magnitude, reaching
roughly $0.3$~mag at $\grvsext \approx 16$~mag. The middle and right panels
present the median residuals of the \gaia\ DR4 \texttt{grvs\_mag} values with
respect to \grvsext\ and to the \gaia\ DR3 \texttt{grvs\_mag} values,
respectively, both as a function of \grvsext. The comparison with \gaia\ DR3 is
necessarily limited to $\grvsext \le 14$~mag, the faint limit of that
catalogue.

At the faint extremes of the middle and right panels, the residuals exhibit
prominent tails. These deviations arise from a selection effect near the
faint magnitude limit. As sources approach the detection threshold,
background subtraction noise can cause the measured fluxes of some faint
stars to scatter to negative values; these sources cannot be assigned a
magnitude and thus drop out of the catalogue entirely. Furthermore, both the
\gaia\ DR3 and \gaia\ DR4 validation criteria implicitly impose a secondary
signal-to-noise (S/N) threshold: sources whose measured fluxes randomly
scatter towards brighter values possess a higher S/N and are therefore more
likely to survive validation, whereas those scattering fainter are rejected.
This asymmetric truncation artificially shifts the median of the surviving
valid sample towards brighter magnitudes. The effect accounts for the
behaviour at the faint end of both residual comparisons: \gaia\ DR4 measurements
appear artificially brighter than \grvsext, and \gaia\ DR3 measurements, subject to
an even stricter faint limit, appear artificially brighter than \gaia\ DR4. We
confirmed this interpretation by repeating the comparison on the raw
dataset, which also includes the invalid \texttt{grvs\_mag} measurements:
in this unfiltered sample the tail is strongly reduced, but it does not
disappear entirely, because the sources whose combined flux is negative
have no magnitude at all and are therefore absent from the comparison
irrespective of their validity flag. Away from the faint end, in the
range where the residuals are flat ($\grvsext < 12$), the median
\gaia\ DR4 $-$ \gaia\ DR3 difference is $+0.001$~mag, with a 16--84\%
scatter of $0.012$~mag: the two releases are on the same photometric
scale to within a few millimagnitudes.

The middle panel also reveals a systematic deviation at the bright end
($\grvsext \lesssim 6$~mag), where the \gaia\ DR4 \texttt{grvs\_mag} values are
systematically fainter than the external estimates. This discrepancy
originates, at least in part, in the external magnitudes themselves rather
than in the RVS photometry: a saturation correction is applied to the $G$
and $G_{\rm RP}$ bands before \grvsext\ is computed \citep{Riello2021}, and
this correction ultimately proved inappropriate for this particular
transformation.
The reliability of the published multi-transit uncertainties was assessed
in two ways, described in Appendix~\ref{app:grvserrors}: a split-half test
using \gaia\ DR4 alone, which shows them to be conservative by about
$20\%$, and a comparison with \gaia\ DR3, which shows the two releases to
be on the same scale and reveals an additional source-to-source term,
$\sigma_{\mathrm{sys}} \simeq 0.6\,\sigma_{\rm DR4}$, to be added in
quadrature to the quoted uncertainty, that is an inflation of about
$17\%$, when \texttt{grvs\_mag} is compared with an independent
determination of the same magnitude.

\begin{figure*}
\sidecaption
    \includegraphics[width=12cm]{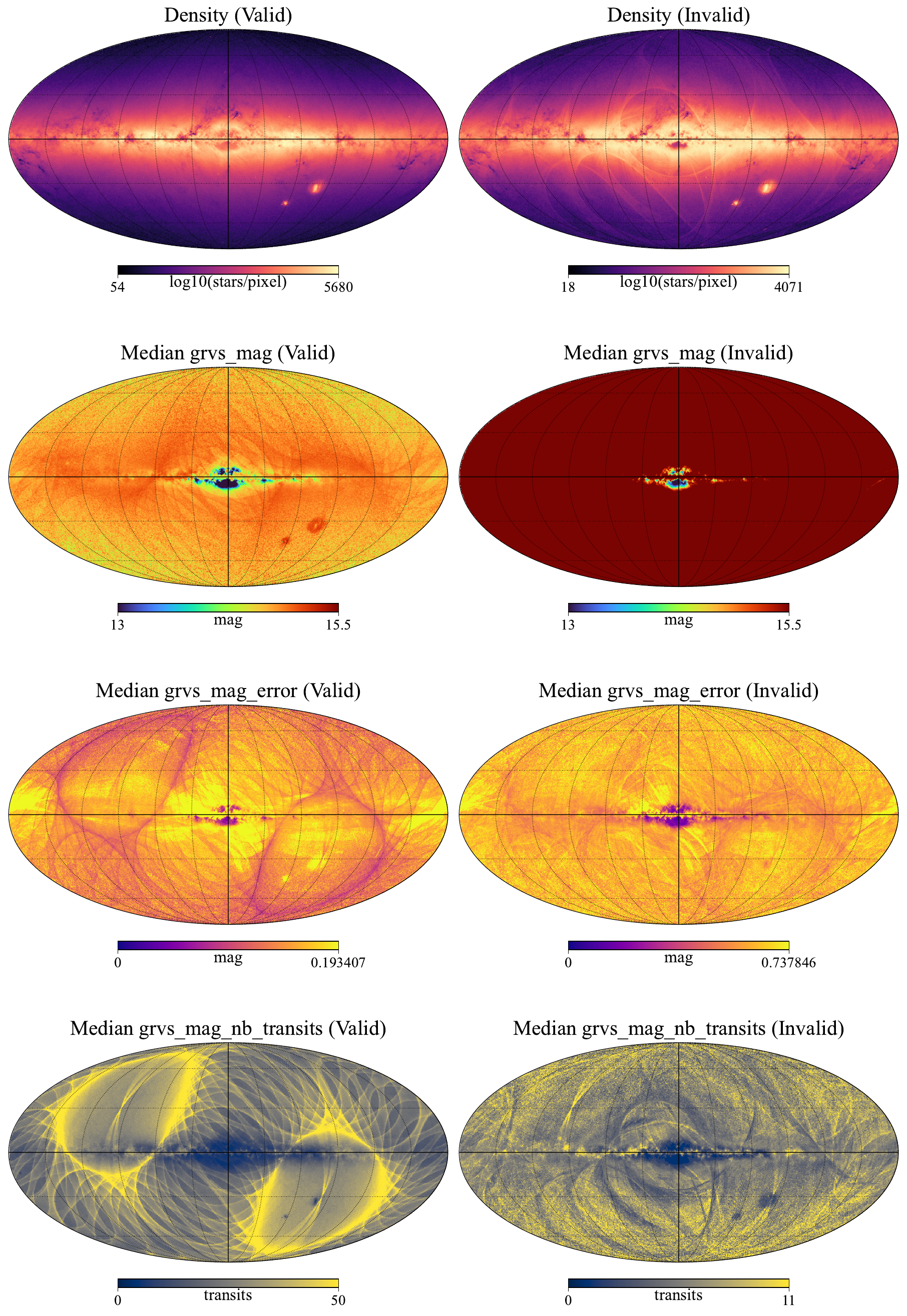}
    \caption{Distribution and median properties of the \texttt{grvs\_mag} sample across the sky in HEALPix maps in Galactic coordinates at level 7
($N_{\rm side} = 128$, i.e. 196\,608 pixels of about $0.21$ deg$^2$ each). The left column displays valid \texttt{grvs\_mag} measurements, while the right column shows invalid (but published) \texttt{grvs\_mag} data. From top to bottom, the maps illustrate the density of sources with a \texttt{grvs\_mag} measurement, the median \texttt{grvs\_mag}, the median uncertainty (\texttt{grvs\_mag\_error}), and the median number of transits (\texttt{grvs\_mag\_nb\_transits}).}
    \label{fig:grvs_maps}
\end{figure*}

Finally, Fig.~\ref{fig:grvs_maps} compares the sky distributions of the
valid and invalid \texttt{grvs\_mag} samples. The invalid sample is
dominated by the faint limit: its median \texttt{grvs\_mag} is fainter
than 15.5 almost everywhere, except in the crowded regions of the Galactic
plane and bulge, where brighter sources are invalidated mainly by the
contamination and too-few-transits criteria. Its median uncertainties are
several times larger than those of the valid sample, and its median number
of used transits much smaller, as expected from the
\texttt{too\_few\_transits} and \texttt{out\_of\_range} criteria. The
valid sample, in turn, shows the characteristic imprint of the scanning
law in both the uncertainties and the number of transits. Note that the
colour scales of the two columns differ, in order to preserve the
visibility of the features in each sample.
The complementarity between the valid and invalid samples seen in the
radial velocity maps (Fig.~\ref{fig:rv_maps}) (the valid maps ordered by
the scanning-law pattern, the invalid ones dominated by small transit
numbers and larger uncertainties) is also apparent here, with one
difference: the invalid \texttt{grvs\_mag} sample contains a larger
proportion of relatively bright sources in the crowded regions of the
Galactic plane and bulge, where the deblending and contamination
exclusions concentrate (Sect.~\ref{sec:multigrvs}).

\section{Production of the line-broadening velocity (\texttt{vbroad})}\label{sec:vbroad}

\subsection{Production of the epoch \texttt{vbroad}}
\label{sec:vbroad_measurement}

For sufficiently bright sources ($\grvsext \le 12$), the epoch line broadening is evaluated. This quantity is purposely designated as $v_{\rm broad}$ instead of the projected rotational velocity, $v \sin i$. For most targets, the total observed line broadening at the median resolving power of the RVS ($R = 11\,500$, corresponding to $\sim 26 \, \mathrm{km\,s^{-1}}$) is heavily dominated by the instrumental along-scan Line Spread Function (LSF). However, because the instrumental profile is explicitly forward-modelled into the synthetic templates (see Appendix~\ref{sec:appendix_atmparams}), $v_{\rm broad}$ represents the additional intrinsic broadening of the star. Consequently, the algorithm can theoretically recover macroscopic broadening that falls well below the $26 \, \mathrm{km\,s^{-1}}$ instrumental threshold. Intrinsic spectral features are often widened by macroscopic mechanisms beyond pure rotation, including macroturbulence, convective flows, stellar winds, pulsations, and unresolved binarity. Thus, $v_{\rm broad}$ serves as a comprehensive measure of the total intrinsic macroscopic broadening, encapsulating these physical effects alongside any residual unmodelled instrumental imprecisions. Because measurements in the sub-LSF regime become increasingly uncertain, a lower-limit threshold of $4.5 \, \mathrm{km\,s^{-1}}$ is adopted (see Sect.~\ref{sec:invalid_epochvbroad}).

The computation of this $v_{\rm broad}$ quantity for single-star transits is performed in the STA stage (Appendix~\ref{app:stamta}), at which point the CCD spectra discarded during the earlier processing (Sect.~\ref{sec:ccdspectra}) are no longer available; Table~\ref{tab:inclusion} gives the transits that enter the epoch and the source $v_{\rm broad}$.
The radial velocity module RvFou (Sect.~\ref{sec:epochrvsingle}) is employed. The determination relies on optimising the Cross-Correlation Function (CCF) over a predefined grid of trial broadening velocities. For each candidate velocity, the synthetic template, which has already been convolved with the instrumental LSF, is further broadened by the corresponding theoretical rotational profile. This modified template is subsequently cross-correlated against the individual observed spectra from each CCD (Sect.~\ref{sec:ccdspectra}). To combine the resulting single-CCD CCFs, the algorithm uses a maximum-likelihood approach \citep{Zucker}. This involves a quadratic summation of the correlation coefficients, effectively weighting the individual CCDs according to their signal-to-noise ratios. The peak height of this combined CCF, mapped as a function of the trial broadening velocities, allows for the identification of the broadening velocity that maximises the correlation for the given transit.

To locate this maximum efficiently and precisely, the grid of trial broadening velocities is explored over three iterations. Initially, the grid spans from zero up to an upper boundary, using ten uniform steps. To achieve sub-grid precision, the exact position of the CCF maximum is estimated by fitting a parabola to the highest peak and its two adjacent points. The velocity derived from this parabolic fit then serves to define a narrower, higher-resolution grid in the subsequent pass, culminating in a final established $v_{\rm broad}$ value after the third iteration. The search spans $0$ to $600$~\kms\ with a minimum step of $5$~\kms\ in the trial grid, which is not to be confused with the $\sim 4$~\kms\ sampling of the spectra that sets the resolution limit of the method (Sect.~\ref{sec:invalid_epochvbroad}).

The method is the one used for \gaia\ DR3, described in Sect.~2.1 of \citet{DR3-DPACP-149}, with two improvements for \gaia\ DR4: the template resampling is redone for each trial $v_{\rm broad}$, and the values below $4.5$~\kms\ are now invalidated per transit during the processing, so that they no longer contribute to the multi-transit median (\texttt{outside\_range} in Table~\ref{tab:epoch_vbroad_invalidreason}), whereas in \gaia\ DR3 this threshold was applied only to the multi-transit value, which could therefore still be derived from epoch values below it. This improves the behaviour of the multi-transit values as a function of \teff\ and magnitude \citep{DR4-DPACP-242}.

Once the optimal broadening velocity is determined, its formal
uncertainty, $\sigma_{v_{\rm broad}}$, is estimated with the formalism of
\citet{Zucker}, adapted by taking the curvature of the correlation with
respect to $v_{\rm broad}$ rather than to the radial velocity. For an
individual CCD spectrum, the variance of the $v_{\rm broad}$ measurement
is
\begin{equation}
\sigma^2_{\rm CCD} = -\frac{1 - C^2}{N \, C'' C} \, ,
\end{equation}
where $C$ is the correlation coefficient at the maximum of the CCF
computed for a given trial $v_{\rm broad}$ \citep[see Fig.~1
of][]{DR3-DPACP-149}, $C''$ is the second derivative of the function
$C = f(v_{\rm broad})$ at its maximum, and $N$ is the number of wavelength
bins in the input spectrum prior to any resampling.

Because the final combined CCF is derived from the available valid CCD spectra within a single transit, the overall epoch uncertainty, $\sigma_{\rm epoch}$, is computed by combining the individual CCD variances. Note that, unlike the uncertainties associated with the epoch radial velocities and \grvs\ magnitudes, this theoretically propagated $v_{\rm broad}$ uncertainty is adopted directly without any further empirical corrections.
These epoch $v_{\rm broad}$  together with their associated uncertainty, validity flag and invalid reason are published in the table \texttt{rvs\_epoch\_parameters\_single}.

For the transits detected as double-lined, the broadening velocities of
the two components (\texttt{vbroad\_primary} and
\texttt{vbroad\_secondary}, published in
\texttt{rvs\_epoch\_parameters\_double}) are not measured independently at
each transit: they are free parameters of the global multi-epoch fit
described in Sect.~\ref{sec:epochrvdouble}, common to all the transits of
the source and optimised together with the radial velocities and the flux
ratio of the components, which are instead fitted per transit.
The published epoch values of a given
source are therefore identical at all its transits. This choice reduces
the number of free parameters of the fit (the intrinsic broadening of
each component is not expected to vary between transits) and makes the
determination more robust at the modest signal-to-noise ratio of the
individual transits.

\subsubsection{Invalidation of epoch \texttt{vbroad}}
\label{sec:invalid_epochvbroad}

Both valid and invalid epoch $v_{\rm broad}$ measurements are published in the \texttt{rvs\_epoch\_parameters\_single} table. Measurements deemed invalid have their \texttt{vbroad\_validity\_flag} set to \texttt{False}, and the specific causes for rejection are encoded as activated bits in the \texttt{vbroad\_invalid\_reason} field. Note that for double-lined data, which are published in the \texttt{rvs\_epoch\_parameters\_double} table, no post-processing is performed and no specific invalidation reason is provided; instead, the validity flags are set internally by the double-lined processing itself, when the fit fails, for example when the minimisation does not converge or the solution falls outside the allowed parameter ranges.

Some epoch $v_{\rm broad}$ measurements are invalidated during the main pipeline processing, and their corresponding values are therefore excluded from the computation of the multi-transit $v_{\rm broad}$. Conversely, other measurements are only flagged as invalid later during the post-processing validation phase. Because this check occurs after the main pipeline execution, their values remain included in the multi-transit $v_{\rm broad}$. Table~\ref{tab:epoch_vbroad_invalidreason} lists the per-transit $v_{\rm broad}$ invalidation reasons, their relative occurrence rates, and indicates whether the invalidation took place during processing (P) or post-processing (PP). Most of these criteria were already applied in \gaia\ DR3, and the validation analysis that established them is described by \citet{DR3-DPACP-149}. The main changes for \gaia\ DR4 are the faint validity limit, tightened from $\grvsext = 12$ to $\grvsext = 11$, and the per-transit application of the $4.5$~\kms\ lower limit (Sect.~\ref{sec:vbroad_measurement}); see also \citet{DR4-DPACP-242}.

Several of these filters address specific systematic trends and algorithmic constraints observed during the validation phase. Although $v_{\rm broad}$ is computed for sources down to $\grvsext \le 12$, measurements fainter than $\grvsext = 11$ are ultimately invalidated due to the emergence of strong systematic trends at low signal-to-noise ratios. Similarly, deblended transits (Step 9, Sect.~\ref{sec:ccdspectra}) are invalidated because they exhibit low precision and systematic biases. The lower limit of $4.5 \, \mathrm{km\,s^{-1}}$ is governed by algorithmic limitations: for processing-time reasons, the rotational convolution is performed in Fourier space on a 1024-point grid, with the spectral sampling optimised for radial-velocity determination ($\sim 4$~\kms); values smaller than this sampling step are therefore poorly constrained, and several steps are needed for a reliable measurement. This threshold is a resolution limit of the method rather than a statistical detection limit: a value below $4.5$~\kms\ means that the intrinsic broadening is not resolved, and should not be read either as a measurement or, strictly, as an upper limit, since noise or template mismatch can also displace a genuinely larger broadening below the threshold. Such epoch values are therefore not measurements of the stellar broadening, and they are invalidated during the processing and excluded from the median giving the multi-transit $v_{\rm broad}$ (Sect.~\ref{sec:multivbroad}). Removing them improves the multi-transit values, which in \gaia\ DR3 could be derived in part from unresolved epochs. Furthermore, as for \gaia\ DR3 \citep{DR3-DPACP-149}, $v_{\rm broad}$ determinations for cool stars ($\teff < 3500$ K) and transits lacking a valid radial velocity are invalidated. Because hot stars ($\teff > 25\,000$ K) lack valid RVS radial velocities, the dedicated hot-star filter is redundant. Consequently, the effective temperature range yielding valid epoch $v_{\rm broad}$ measurements spans from $3500$ K to $14\,500$ K. Finally, measurements that pile up identically at the exact upper or lower boundaries of the predefined trial grids are flagged as artificial grid-edge artefacts.

\begin{table*}[ht]
\caption{Invalidation reasons of the epoch $v_{\rm broad}$.}
\label{tab:epoch_vbroad_invalidreason}
\centering
\small 
\setlength{\tabcolsep}{6pt} 
\begin{tabular}{r l p{8.5cm} c r}
\hline\hline
Bit & \texttt{vbroad\_invalid\_reason} & Criteria & Stage & Invalid [\%] \\
\hline
0 & \texttt{invalid\_rv} & Invalid radial velocity (includes all \texttt{rv\_invalid\_reason} cases). & P, PP & 1.20 \\
1 & \texttt{star\_too\_faint} & $\grvsext > 11$; invalidated due to systematic trends. & PP & 78.22 \\
2 & \texttt{outside\_range} & Below $4.5 \mathrm{\,km\,s^{-1}}$; limited by $\sim 4 \mathrm{\,km\,s^{-1}}$ Fourier sampling. & P & 47.87 \\
4 & \texttt{deblended} & Deblended or reblended transit (\texttt{ccd\_status} bit 0 or 3, Table~\ref{tab:TDccdstatus}); bias and low precision. & P & 26.58 \\
5 & \texttt{pre\_decontamination} & Transit before decontamination at OBMT revolution 1317. & P & 2.78 \\
6 & \texttt{cool\_star} & $\teff < 3500 \mathrm{\,K}$; consistent with \gaia\ DR3 masking. & PP & 1.40 \\
9 & \texttt{hot\_star} & $\teff > 25\,000 \mathrm{\,K}$; redundant with \texttt{invalid\_rv}. & PP & 0.08 \\
10 & \texttt{grid\_edge} & Value falls identically on a velocity grid boundary. & PP & 0.32 \\
15 & \texttt{other} & Other reasons. & P & 1.05 \\
\hline
\end{tabular}
\tablefoot{Only the transits of the bright sources ($\grvsext \le 12$) with a computed $v_{\rm broad}$ are considered. Percentages are given with respect to the total number of invalid $v_{\rm broad}$ measurements ($N_{\mathrm{inv}} = 190\,870\,223$). Out of all $247\,159\,539$ computed measurements, $\sim77\%$ are invalid. A $v_{\rm broad}$ measurement can be invalidated for multiple reasons. Stage abbreviations: P = invalidation during processing; PP = invalidation during post-processing. Missing bit indices correspond to unused criteria, except bit~8, which flags the epochs for which no value was produced and which are not included in these statistics.}
\end{table*}

 \subsubsection{Statistical parameters of the \texttt{vbroad} time series}

The mean, standard deviation, median absolute deviation (MAD), and the 5th and 95th percentiles are derived for the \texttt{vbroad} time series and published in the \texttt{all\_source\_rvs} table. These statistical parameters are computed for the single stars using the valid epochs remaining after the main processing (i.e. those marked with P in Table~\ref{tab:epoch_vbroad_invalidreason}), explicitly excluding any transits flagged as double-lined and emission-lines.
Outliers are identified with the same IQR criterion as for the radial velocity time series (Sect.~\ref{sec:rvtimeseries}) and recorded in \texttt{outlier\_status}. 

Note that the multi-transit \texttt{vbroad} published in the main catalogue is computed directly as the median of this valid epoch time series, meaning these time-series statistics are directly representative of the final multi-transit value.

\subsection{Production of the multi-transit \texttt{vbroad}}
\label{sec:multivbroad}

The multi-transit line broadening, $v_{\rm broad}$, is derived by aggregating the individual epoch single-star measurements accumulated over the 66-month observation period of \gaia\ DR4, obtained as described in Sect.~\ref{sec:vbroad_measurement}. To ensure the statistical robustness of the final published value against extreme outliers, a median operator is applied to the time series of each source.

Prior to this aggregation, as is done for other multi-transit products, the epoch data are explicitly filtered based on their validity flags. As established in Sect.~\ref{sec:vbroad_measurement}, all transits invalidated during the main pipeline processing (designated as stage P in Table~\ref{tab:epoch_vbroad_invalidreason}) are excluded from the calculation. This includes transits rejected via the \texttt{invalid\_rv} criterion, which inherits the stage P invalidations from the radial velocity processing (Table~\ref{tab:cu6_epoch_rv_invalidreason}). The median is therefore computed over the epochs valid at stage P (Table~\ref{tab:inclusion}), which include those invalidated only later, during the post-processing validation (stage PP).

Sources that have fewer than two valid transits remaining after the epoch-level filtering applied during the main pipeline processing (see Sect.~\ref{sec:invalid_epochvbroad}) do not receive a multi-transit measurement. These stars account for the vast majority of the $645\,563$ stars with $\grvsext \le 12$ for which the multi-transit $v_{\rm broad}$ is not populated. Furthermore, consistent with other multi-transit parameters (such as radial velocity and \texttt{grvs\_mag}), the multi-transit $v_{\rm broad}$ is not calculated for assumed double-lined spectroscopic binaries or emission-line stars.
The formal uncertainty associated with this final multi-transit measurement is computed as the standard error on the median. 

\subsubsection{Invalidation of multi-transit \texttt{vbroad}}
\label{sec:invalid_meanvbroad}

As with all multi-transit products, the invalidation of the combined $v_{\rm broad}$ occurs entirely during the post-processing stage.  Both valid and invalid $v_{\rm broad}$ values are published, with their validity flags and invalidation reasons (Sect.~\ref{sec:pubmeanrv}). Figure~\ref{fig:FractionValidAttempted} shows the fraction of valid to produced multi-transit $v_{\rm broad}$ measurements as a function of \grvsext.

Most of the invalidation criteria are identical to those applied to the epoch $v_{\rm broad}$ (Sect.~\ref{sec:invalid_epochvbroad}), which were previously applied for \gaia\ DR3 and are described by \citet{DR3-DPACP-149}. Table~\ref{tab:multitransit_vbroad_invalidreason} lists these invalidation reasons and their relative occurrence rates. As with the epoch data, the most frequent invalidation reason is \texttt{star\_too\_faint}. This occurs because $v_{\rm broad}$ is actively computed for sources down to $\grvsext \le 12$, but all measurements fainter than $\grvsext = 11$ are subsequently invalidated due to the emergence of systematic trends. Furthermore, consistent with the epoch-level processing, the \texttt{hot\_star} filter is redundant with the \texttt{invalid\_rv} filter, which propagates all invalidation reasons associated with the multi-transit radial velocities (detailed in Table~\ref{tab:rvinvalidreason}). 

The magnitude dependence of the fraction of valid to produced $v_{\rm broad}$ (Fig.~\ref{fig:FractionValidAttempted}, top-left panel) is largely driven by the corresponding magnitude dependence of the \texttt{too\_few\_transits} invalidation fraction (Fig.~\ref{fig:FractionValidAttempted}, middle-right panel). This behaviour closely tracks the number of transits usable for the $v_{\rm broad}$ computation. As detailed in Sect.~\ref{sec:invalid_epochvbroad}, while deblended transits are excluded from this computation, transits affected by point-background contamination are retained (in contrast to the \grvs\ processing). The resulting dip in usable transits at intermediate magnitudes (a feature shared with the photometry) is described in Sect.~\ref{sec:postproc} and visible in Fig.~\ref{fig:transit_distribution}.
At the conclusion of the post-processing stage, we obtain a total of $2\,594\,988$ valid multi-transit $v_{\rm broad}$ measurements.

The properties and astrophysical validation of the valid $v_{\rm broad}$ values are presented in \citet{DR4-DPACP-242}.

\begin{table}[ht]
\caption{Invalidation reasons of the multi-transit $v_{\rm broad}$.}
\label{tab:multitransit_vbroad_invalidreason}
\centering
\small
\setlength{\tabcolsep}{6pt}
\begin{tabular}{r l r}
\hline\hline
Bit & \texttt{vbroad\_invalid\_reason} & Invalid [\%] \\
\hline
0 & \texttt{invalid\_rv} & 0.70 \\
1 & \texttt{star\_too\_faint} & 92.76 \\
4 & \texttt{cool\_star} & 1.86 \\
6 & \texttt{too\_few\_transits} & 20.04 \\
8 & \texttt{hot\_star} & 0.08 \\
\hline
\end{tabular}
\tablefoot{Only the sources with a computed multi-transit value are considered. Percentages are given with respect to the total number of invalid multi-transit measurements ($N_{\mathrm{inv}} = 4\,544\,921$). Out of all $7\,139\,909$ computed multi-transit measurements, $63.7\%$ are invalid. A measurement can be invalidated for multiple reasons. The criteria are those applied at the epoch level (Table~\ref{tab:epoch_vbroad_invalidreason}), with the notable addition of bit~6 (\texttt{too\_few\_transits}), which invalidates the aggregated values of the sources with five or fewer valid transits; as at the epoch level, \texttt{invalid\_rv} propagates all the \texttt{rv\_invalid\_reason} cases of Table~\ref{tab:rvinvalidreason}. Missing bit indices correspond to unused criteria, except bit~7, which flags the sources for which no value was produced and which are not included in these statistics.}
\end{table}

\section{The RVS products in the \gaia\ DR4 archive}\label{sec:pubmeanrv}

The source-level (multi-transit) products are published in standard TAP
tables, whereas the epoch products and the spectra are accessible via the
DataLink protocol; instructions on how to access and download the DataLink
data are provided in \citet{DR4-DPACP-209} and \citet{CU9-DR4-documentation}.
Table~\ref{tab:archivetables} summarises the archive tables containing the
RVS pipeline products.

A complete and homogeneous catalogue of all the source-level results
generated by the RVS pipeline is provided in the \texttt{all\_source\_rvs}
table. A key new feature of \gaia\ DR4 is that this table contains the
entirety of the RVS pipeline outputs: both the valid measurements and
those flagged as invalid during post-processing, the latter constituting
the majority of the entries. Invalid results can be identified and
filtered using the validity flags or the \texttt{rv\_invalid\_reason},
\texttt{vbroad\_invalid\_reason}, and \texttt{grvs\_mag\_invalid\_reason}
fields. The table also contains the associated quality indicators, the
atmospheric and template parameters, and the time-series statistical
parameters.

A restricted subset of these data is duplicated in the main
\texttt{gaia\_source} table: only the radial velocities, broadening
velocities, and $G_{\rm RVS}$ magnitudes that are deemed valid by the RVS
pipeline (and, for the radial and broadening velocities, that
subsequently pass the global catalogue-level consolidation process \citep{Consolidation-DR4-documentation}) are
published there. The consolidation aggregates the results from all DPAC
processing pipelines; for a small number of bright sources, the final
radial velocity and broadening velocity adopted in \texttt{gaia\_source} may originate from a
pipeline other than the RVS (e.g. the NSS or variability pipelines). The
provenance of the published values can be verified through the
\texttt{radial\_velocity\_origin} and \texttt{vbroad\_origin} fields. 
A comparison between the consolidated radial velocities with the RVS pipeline values is provided in \citet{DR4-DPACP-249}.

Not all the sources listed in \texttt{all\_source\_rvs} have published
data. The table lists all the 312\,247\,580 sources that entered the RVS
pipeline, including those for which no measurement at all could be produced, not even an epoch spectrum. This is the case of the sources
whose CCD spectra were all removed during the processing (level (i) of
Sect.~\ref{sec:postproc}), for example because they were saturated, or
could not be deblended, at every transit: no transit of these
sources reaches the STAMTA stage, so they have neither epoch nor source
products, and the only information available for them is the processing
history of their transits, every transit that entered the pipeline having
an entry in \texttt{rvs\_transit\_description} with the reason for its
removal (Appendix~\ref{sec:appendix_ccd}). Epoch spectra are published for
296\,037\,326 sources \citep{DR4-DPACP-240}, so that about 16 million
entries of \texttt{all\_source\_rvs} have none. Which products are actually available
for a given source can be checked in the \texttt{all\_source\_flags}
table, which compiles the source-level flags intended for filtering the
queries on the DataLink products: \texttt{has\_epoch\_rv},
\texttt{has\_epoch\_rvs}, \texttt{has\_all\_source\_rvs\_rv},
\texttt{has\_all\_source\_rvs\_vbroad}, and \texttt{has\_rvs} refer,
respectively, to the epoch radial velocities, the epoch spectra, the
source radial velocity, the source \texttt{vbroad}, and the combined
spectrum. Two of them are not simple booleans, but also provide a
preliminary indication of the signal level of the spectra:
\texttt{has\_epoch\_rvs} is 0 when no epoch spectrum is available, and 1,
2, or 3 for the stars with $\grvsext > 14$, $12 < \grvsext \le 14$, and
$\grvsext \le 12$, that is, for a very weak, weak, and moderate to
strong signal, respectively; \texttt{has\_rvs} is 0 when no combined
spectrum is available, and 1, 2, or 3 for
$\texttt{rvs\_spec\_sig\_to\_noise} < 1$ (or null), between 1 and 3.5,
and $\ge 3.5$.

The epoch measurements and the spectra are stored in the DataLink tables.
The former are in \texttt{rvs\_epoch\_parameters\_single} and, for the
transits detected as double-lined,
\texttt{rvs\_epoch\_parameters\_double}; the epoch and mean
spectra are in \texttt{rvs\_epoch\_spectrum} and
\texttt{rvs\_mean\_spectrum}, respectively. The orbital parameters
obtained with the LIA method for the assumed astrometric binaries
(Sect.~\ref{sec:lia}) are stored in \texttt{rvs\_two\_body\_orbit}.
Finally, the processing history and quality of each CCD spectrum,
including the invalidation reasons of the (unpublished) CCD spectra, are
recorded in \texttt{rvs\_transit\_description}
(Appendix~\ref{sec:appendix_ccd}).

\begin{table*}[ht]
\caption{\gaia\ DR4 archive tables containing the RVS pipeline products.}
\label{tab:archivetables}
\centering
\small 
\setlength{\tabcolsep}{6pt}
\begin{tabular}{l l p{9.5cm}}
\hline\hline
Table & Access & Content \\
\hline
\texttt{gaia\_source} & TAP & Valid (and consolidated) source radial velocity, \texttt{vbroad}, \texttt{grvs\_mag}, and main quality parameters. \\
\texttt{all\_source\_rvs} & TAP & All source-level RVS outputs (valid and invalid), validity flags and invalidation reasons, atmospheric and template parameters, time-series statistics. \\
\texttt{all\_source\_flags}$^*$ & TAP & Compilation of source-level flags used to filter or perform cuts in queries targeting DataLink products (e.g. spectra or epoch data). \\\\
\texttt{rvs\_epoch\_parameters\_single} & DataLink & Epoch radial velocity, \texttt{vbroad}, \texttt{grvs\_mag}, and associated flags for single-lined transits. \\
\texttt{rvs\_epoch\_parameters\_double} & DataLink & Epoch parameters of the two components for transits detected as double-lined. \\
\texttt{rvs\_epoch\_spectrum} & DataLink & Epoch spectra (barycentric frame). \\
\texttt{rvs\_mean\_spectrum} & DataLink & Combined source spectra (rest frame, except emission-line stars). \\
\texttt{rvs\_two\_body\_orbit} & TAP & Orbital parameters (systemic velocity, semi-amplitude) from the LIA analysis of assumed astrometric binaries. \\
\texttt{rvs\_transit\_description} & TAP & Per-CCD processing status (\texttt{ccd\_status}) and invalidation reasons (\texttt{ccd\_invalid\_reason}). \\
\texttt{gaia\_gap} & TAP & Time intervals excluded from the astrometric, photometric and/or spectroscopic processing (each pipeline may define its own gaps); the RVS gaps give the bad-data intervals ignored by the RVS pipeline (Sect.~\ref{sec:observations}). \\
\hline
\end{tabular}
\tablefoot{$^*$Note that the \texttt{has\_epoch\_rv} flag in this table is currently misleading: it is set to true for almost all sources (296\,460\,293) and does not actually indicate whether a star has valid epoch radial velocities (which is true for only 40\,528\,415 sources). See \citet{CU9-DR4-documentation} and \citet{DR4-DPACP-209} for a description of the \gaia\ DR4 archive and how to access the data.}
\end{table*}

\section{Selecting a sample: Purity versus completeness}\label{sec:userguide}

For most applications, the recommended sample is the set of valid (and
consolidated) measurements published in \texttt{gaia\_source}. Users
requiring a higher completeness can instead start from
\texttt{all\_source\_rvs}: because the invalidation reasons are
bit-encoded, the invalidation can be relaxed selectively, by accepting
the sources whose only activated bits correspond to criteria the user
chooses to bypass. Users interested in the transits themselves, in particular in the difference between the total number of transits of a
source (\texttt{nb\_transits\_total}) and the number actually used for
each combined product (\texttt{rv\_nb\_transits},
\texttt{grvs\_mag\_nb\_transits}, \texttt{vbroad\_nb\_transits}), should query the \texttt{rvs\_transit\_description} table, which contains one
entry per available transit, with the processing status and the exclusion
reason of each of its CCD spectra (Sect.~\ref{sec:postproc} and
Appendix~\ref{sec:appendix_ccd}).

The exclusions applied throughout the processing favour purity over
completeness, so part of the data they remove is in fact usable: the
contamination module of the radial velocities, for instance, excludes about
six valid transits for each contaminated one
(Sect.~\ref{sec:observations}). Users ready to examine the epoch data
themselves can therefore recover measurements that the default filtering
discards, which is of particular interest for the variable stars.
Table~\ref{tab:knownissues} summarises the caveats and known issues of each
product.

For the radial velocities, the natural criterion to
redefine is the outlier-probability cut (bit 23 of
\texttt{rv\_invalid\_reason}): the underlying score,
\texttt{rv\_single\_outlier\_probability}, is published (in
\texttt{all\_source\_rvs} and \texttt{gaia\_source}) for the sources to
which the criterion applies, namely those with $\grvsext > 11$ and
$3700 \le \texttt{rv\_template\_teff} \le 6500$~K (a value of 2 indicates
that no valid score could be computed, in which case the radial velocity
is invalidated). Within this domain, a threshold more relaxed (or
stricter) than the adopted linear cut can be applied, following the
completeness--contamination trade-offs quantified in
Appendix~\ref{app:outlier_probability} and \citet{DR4-DPACP-233}. 

Similarly, sources flagged as assumed SB2 (\texttt{rv\_assumed\_sb2}) are not provided with combined data products. However, the \texttt{rvs\_epoch\_parameters\_double} table still provides their epoch \texttt{grvs\_mag} and the radial velocities obtained under a single-star model (\texttt{radial\_velocity\_single}; Sect.~\ref{sec:epochrvdouble}). These single-star epoch measurements can be exploited if the SB2 classification is suspected to be spurious, as is the case for certain RR Lyrae stars erroneously flagged as SB2 by the pipeline.

For the $G_{\rm RVS}$ photometry, the quantities underlying the
invalidation (\texttt{grvs\_mag\_nb\_transits},
\texttt{nb\_transits\_total}, \texttt{grvs\_flux},
\texttt{grvs\_mag\_error}) are all published and can be re-cut. At the
epoch level, the \texttt{contamination} invalidation covers two distinct
cases (steps 7 and 13 of Sect.~\ref{sec:ccdspectra}): the contamination
by a bright source, which produces a large flux excess varying, in general,
from transit to transit, and the milder case of a nearby source
without an RVS window (missing point-background contribution), which
typically affects most of the transits of a source and introduces an excess
that is usually small and systematic, and the epoch magnitudes remain
useful for variability studies
(Sect.~\ref{sec:multigrvsinvalid}). The two cases can be separated by
matching the \texttt{transit\_id} with the
\texttt{rvs\_transit\_description} table and inspecting the
\texttt{ccd\_status} flags (bit~15, \texttt{isMissingPointBgContrib}, and bit~12,
\texttt{isBrightContaminated}, respectively; Table~\ref{tab:TDccdstatus}).
For $v_{\rm broad}$, the only recoverable range is
$11 < \grvsext \le 12$, since fainter values are not computed: these
values are published but invalidated because of the systematic trends
with magnitude identified during the validation (reaching
$\sim$10~\kms\ at the faint end for cool stars, from comparisons with
external catalogues); they may still serve statistical applications,
provided this bias is accounted for; we recall that \gaia\ DR3 published
$v_{\rm broad}$ down to $\grvs = 12$ \citep{DR3-DPACP-149,
DR4-DPACP-242}.

Finally, the quality of the (never invalidated) spectra could be
assessed before download: for the combined spectra through
\texttt{rvs\_spec\_sig\_to\_noise}, available in \texttt{gaia\_source}
and \texttt{all\_source\_rvs}, and for the epoch spectra through the a
priori S/N estimate of Sect.~\ref{sec:epochspectra}, based on
\texttt{external\_apparent\_grvs} (or \texttt{grvs\_mag} when valid). The
remaining quality indicators (\texttt{normalisation\_method},
\texttt{has\_spikes}, and the other flags of
Sect.~\ref{sec:meanspectra}) are stored within the downloaded
\texttt{rvs\_mean\_spectrum} products themselves.

\section{Summary}\label{sec:conclusion}

We have presented an overview of the RVS data products published in \gaia\ DR4 and of the pipeline that produces them. Based on 66 months of
observations, the \gaia\ DR4 processing treated, for the first time, all the
spectra observed by the RVS ($\sim$27 billion CCD spectra), and publishes,
also for the first time, the complete epoch-level dataset (time series of
radial velocities, $G_{\rm RVS}$ magnitudes, broadening velocities, and
spectra) alongside the source-level products. The pipeline produced source
radial velocities for about 250 million stars, of which 84.7 million are
flagged as valid, extending the radial velocity catalogue about two
magnitudes fainter than \gaia\ DR3; $G_{\rm RVS}$ magnitudes for 230 million
stars (130 million valid); broadening velocities for 7.1 million stars
(2.6 million valid); and about 250 million combined spectra.

The $G_{\rm RVS}$ photometry, which has no dedicated companion paper, is
described here in more detail, and its properties can be summarised as
follows. The median uncertainty of the valid multi-transit magnitudes
ranges from about $0.004$~mag for the bright stars
($\grvsext \lesssim 8$) to about $0.3$~mag at $\grvsext \simeq 16$; that of
the valid epoch magnitudes rises from about $0.01$~mag for the
bright stars to about $0.3$~mag at $\grvsext = 14$. The
internal repeatability of the epoch magnitudes indicates that the
published epoch uncertainties are conservative, the observed scatter being
about two thirds of them, and a split-half test of the multi-transit
magnitudes shows that their uncertainties are likewise conservative, by about
$20\%$ (Appendix~\ref{app:grvserrors}). The comparison with \gaia\ DR3 shows
that the two releases are on the same photometric scale to within a few
millimagnitudes ($+0.001$~mag median difference for $\grvsext < 12$), that
the per-source uncertainties improved by more than the increase in the number
of transits alone would give, and that the source-to-source systematic term
that changed between the two releases is $\lesssim 0.6\,\sigma_{\rm DR4}$. At the faint end, the valid sample is
affected by a selection effect: only the sources whose flux fluctuates
upwards survive the minimum-flux criterion, which is why the validity
limit is set at $\grvsext = 16$.

Following the \gaia\ DR4 transparency policy, all the measurements produced by
the pipeline are published, including the majority flagged as invalid.
For each of the principal astrophysical products, the archive provides a
validity flag and a bit-encoded invalidation reason, whose criteria were
established through a dedicated catalogue-level validation campaign and
are described in this paper. The invalidation is defined on a statistical
basis and is not guaranteed to be correct for individual, in particular
peculiar, sources; users can rely on the published flags, invalidation
reasons, and quality indicators (e.g. \texttt{rv\_single\_outlier\_probability})
to define selections balancing completeness against purity according to
their science case (Sect.~\ref{sec:userguide}).

\gaia\ DR4 corresponds to the nominal five-year mission (66 months of
usable data), for which the publication of all the \gaia\ products was
originally foreseen. For the RVS, two categories of data remain
unpublished in \gaia\ DR4: the individual CCD spectra, and, among them, the
roughly 8 billion CCD spectra removed during processing
(Sect.~\ref{sec:ccdspectra}), most of them because they could not be
deblended. The mission has since been extended, and \gaia\ DR5 will be
based on the complete dataset of about 10.5 years (126 months) of
observations. For \gaia\ DR5 we plan to publish all the CCD spectra
observed by the RVS (including those currently removed, the virtual
objects, and the transits excluded upstream of the pipeline) in a new
data model providing, for each CCD spectrum, the flux corrected only for
the bias and its non-uniformity (step 1 of Sect.~\ref{sec:ccdspectra}),
together with the associated calibrations used by the pipeline. Users will
thus be able to apply their own algorithms to the almost-raw material of
the RVS processing: to improve on the existing treatments (for instance
the deblending), or to implement functionalities that could not be
included in the pipeline.
With twice as many transits per source, an
improved astrometric solution (reducing the calibration discontinuities),
and refined outlier-detection methods (e.g. extending the UMAP-based
cleaning to the faint sample), the faint limit of the valid products and
the number of valid measurements are expected to increase significantly in
\gaia\ DR5. 

We hope that the present overview of the RVS data products, of the
way they were derived and validated, and of the meaning of the published
flags, will help users select the data best suited to their science case
and make full use of the first complete spectroscopic dataset of the
\gaia\ mission.

\begin{acknowledgements}
We thank the anonymous referee for a very careful and constructive report,
which substantially improved this paper.
This work presents results from the European Space Agency (ESA) space mission
{\it Gaia}. {\it Gaia} data are being processed by the {\it Gaia} Data
Processing and Analysis Consortium (DPAC). Funding for the DPAC is provided by
national institutions, in particular the institutions participating in the
{\it Gaia} Multilateral Agreement (MLA). The {\it Gaia} mission website is
\url{https://www.cosmos.esa.int/gaia}. The {\it Gaia} archive website is
\url{https://archives.esac.esa.int/gaia}. The detailed list of
acknowledgements for the {\it Gaia} mission and data processing can be found
in \citet{DR4-DPACP-297} and at
\url{https://gea.esac.esa.int/archive/documentation/GDR4/Miscellaneous/sec_acknowl}.
Instructions for how to acknowledge the use of {\it Gaia} data are given at
\url{https://www.cosmos.esa.int/web/gaia-users/credits}.
This work made use of the following software: \texttt{Matplotlib}
\citep{Hunter2007}, \texttt{NumPy} \citep{Harris2020}, and the HEALPix
tessellation \citep{Gorski2005} through \texttt{healpy}
\citep{Zonca2019}.
\end{acknowledgements}

\bibliographystyle{aa}
\bibliography{GAIA-CU6-PROC}

\begin{appendix}
\nolinenumbers
\raggedbottom

\section{The six pipelines of the RVS processing}\label{app:pipeline}

The processing steps undergone by the RVS data are integrated into the six
specialised pipelines shown in Fig.~\ref{fig:rvspipeline}. The technical
design was introduced for \gaia\ DR3 to cope with the large data volume and to
avoid storing large intermediate datasets; for \gaia\ DR4, in which about ten
times more CCD spectra were processed than in \gaia\ DR3, the six pipelines were
retained, but each was significantly optimised. This appendix briefly
describes each pipeline and summarises the main functional changes with
respect to \gaia\ DR3.
\subsection{SourceInit}\label{app:sourceinit}
\texttt{SourceInit} is an initialisation pipeline responsible for
selecting and storing the relevant information on the sources to process,
as well as on the sources to be used as potential contaminants. The
sources are selected with $\grvsext < 18$~mag, and stars with unreliable
astrometry are excluded: those for which AGIS did not converge, those with
fewer than five crossmatched or astrometrically matched observations, and
those identified as duplicates by AGIS. These filters define the sources
that enter the RVS processing at all; sources excluded here have no entry
in \texttt{rvs\_transit\_description}.
\subsection{EpochInit}\label{app:epochinit}
\texttt{EpochInit} prepares the processing batches of each trending epoch
(Sect.~\ref{sec:calibration}) for the downstream pipelines. While mostly
technical, its one scientific task is the calibration of the electronic
(uniform) bias offset as a function of time, measured from the pre-scan
data acquired every 70 minutes; the resulting bias offsets are
interpolated in time and subtracted from the spectra in the downstream
pipelines.

\subsection{Scatter}\label{app:scatter}

\texttt{Scatter} calibrates the background signal, dominated by solar
straylight, to be subtracted from each spectrum. The background level is
measured on the spectra of Virtual Objects (empty windows acquired for
calibration purposes) and on the borders of faint-star spectra, after
bias, gain, and dark-current treatment and after the exclusion of spectra
affected by saturation, cosmic rays, CCD defects, or nearby contaminants.
Because the straylight pattern repeats with each satellite revolution, the
accumulated measurements are folded by revolution and combined (via the
median) into a 2D map, the ScatterMap, of typically $600$ AL $\times 40$
AC cells; a new set of maps (one per CCD) is produced every 48 hours
(8 revolutions). Two improvements were introduced in \gaia\ DR4: the number of AC
cells is reduced during low-density periods (e.g. during Galactic-plane scans where crowding reduces the availability of clean background windows) to
ensure sufficient sampling, and a second-order correction, computed from
the binned residuals of the Scatter data after map subtraction, is stored
in the ScatterMap and applied in the downstream pipelines when
significant ($> 0.1$~e$^-$\,pix$^{-1}$). A more detailed description is provided in \citet[Sect.~6.4.3]{CU6-DR4-documentation}.

\subsection{Calibration}\label{app:calibpipe}

Within the \texttt{Calibration} pipeline, the spectra of potential calibrators (non-blended transits of stars brighter than $\grvsext \sim 10$~mag) are cleaned and used to derive the calibration models (Sect.~\ref{sec:calibration}). These include the wavelength calibration \citep[see Sect.~5.3 of][]{Sartoretti18}, the LSF-AL and LSF-AC profiles, the AC peak position \citep[see Sect.~6.3.4 of][]{CU6-DR4-documentation}, and the \grvs zero point \citep[see Sect.~4.1 of][]{Sartoretti23}. Each model is derived per calibration unit (spanning 0.5 to 30 hours, depending on the model) within every trending epoch. A time-dependent trend function is then fitted to each calibration coefficient using outlier rejection, making the models robust to noise and to occasional missing calibration units. The calibrators are selected according to the specific needs of each task (e.g. bright, non-saturated spectra with deep absorption lines and $4500 < \teff < 6500$~K for the wavelength calibration).The main \gaia\ DR4 improvements to the wavelength calibration include a pivoting and scaling of the field angles, the simultaneous solution of the calibration coefficients for the three CCDs using a common radial velocity per source (which reduces inter-detector biases), and an optimised choice of the trending-epoch breakpoints. For the \grvs zero point, the reference magnitudes are synthetic magnitudes computed using externally calibrated low-resolution spectra from the red photometer \citep{Montegriffo2023}. The resulting global zero point is given in Sect.~\ref{sec:calibration}. The auxiliary data used by the calibration pipeline (i.e. the calibrator stars and their associated reference information) are published via \url{https://www.cosmos.esa.int/web/gaia/dr4-auxiliary-data-for-rvs-pipeline} and described in \citet{LL:OML-012}.

\subsection{FullExtraction}\label{app:fullextraction}

\texttt{FullExtraction} is the pipeline where all the RVS spectra,
regardless of magnitude and window geometry, are cleaned and calibrated by
applying the ScatterMaps and the calibration models, and where the
filtering of bad data takes place. Its processing steps are described in
detail in Sect.~\ref{sec:ccdspectra}: they include the bias, gain, and
dark-current treatment, the background subtraction, the deblending of
truncated windows, the wavelength and flux calibration (including the
epoch $G_{\rm RVS}$ flux), the identification of contaminated spectra, the
detection of emission lines, and the normalisation. Approximately
27 billion CCD spectra were processed, of which about 8 billion were
removed during processing, 5.7 billion of them (about 70\%) because they
could not be deblended; the exclusion reasons are recorded in
\texttt{rvs\_transit\_description} (Appendix~\ref{sec:appendix_ccd}).
Consequently, these removed spectra do not enter the \texttt{STAMTA} 
stage and are therefore not used to derive the epoch and source-level 
\vr, \grvs, \vbroad, and spectra.

\subsection{STAMTA}\label{app:stamta}

The single-transit analysis (STA) and multi-transit analysis (MTA) are
integrated into a single workflow, \texttt{STAMTA}, which processes the
data per source. STA processes each transit to produce the epoch
cross-correlation functions and the epoch spectra. For brighter stars
processed in the BRIGHT mode ($\grvsext \le 14$), it also derives the
epoch radial velocities and broadening velocities. Additionally, for stars 
brighter than $\grvsext = 12$, STA detects double-lined transits, computes 
the two epoch radial velocities, and flags stars with more than 10 
double-lined transits as assumed SB2 systems (Sects.~\ref{sec:epochspectra}, 
\ref{sec:epochrv}, and~\ref{sec:vbroad_measurement}).
MTA then combines the single-lined epoch data of the stars assumed to be single 
(non-SB2) to produce the source-level radial velocity (\texttt{radial\_velocity\_single}), 
broadening velocity (\texttt{vbroad}), magnitude (\texttt{grvs\_mag}), and 
mean spectrum (Sects.~\ref{sec:meanspectra}, \ref{sec:meanrv}, \ref{sec:multigrvs}, 
and~\ref{sec:multivbroad}).

The pipeline operates in three modes. In the BRIGHT mode ($\grvsext \le 14$), both epoch and source products are derived. In the NSS mode (a special case of the BRIGHT mode and a novelty for \gaia\ DR4), the ${\sim}1.5$~million candidate astrometric binaries (selected from a preliminary run of the NSS pipeline) are processed exactly as in the Bright mode, but their spectra are first corrected for the small wavelength shifts induced by their orbital motion (step 16 of Sect.~\ref{sec:ccdspectra}). These stars can be recognised by the \texttt{astrometric\_motion\_corrected} flag in \texttt{all\_source\_rvs}. Additionally, a Line Integral Analysis (Sect.~\ref{sec:lia}) is performed to estimate the systemic velocity and semi-amplitude. In the FAINT mode ($\grvsext > 14$), which is also new in \gaia\ DR4, a reduced set of products is generated (source radial velocities, source \grvs, and epoch and mean spectra). For these faint sources, the CCD spectra of each transit are combined into a single epoch spectrum before cross-correlation; this reduces the processing time without affecting the radial velocity performance (Sect.~\ref{sec:mtarvsingle}).

During the pipeline processing, the invalidation of epoch \vr, \grvs, and 
\vbroad\ measurements (marked with P in Tables~\ref{tab:cu6_epoch_rv_invalidreason}, 
\ref{tab:epoch_grvs_invalidreason}, and \ref{tab:epoch_vbroad_invalidreason}) 
takes place. Consequently, these invalidated transits are excluded from the 
computation of the corresponding multi-transit \vr, \grvs, and \vbroad\ values, 
while the combination of the spectra follows the epoch \vr\ validity alone 
(Table~\ref{tab:inclusion}).

\subsection{Main changes with respect to the \gaia\ DR3 pipeline}\label{app:dr4changes}

Besides the general optimisation of the six pipelines, the main new
scientific functionalities introduced for \gaia\ DR4 are: the FAINT processing
mode, extending the radial velocity derivation beyond $\grvsext = 14$; the
estimation, via a machine-learning classifier, of the probability that a
radial velocity is spurious \citep[\texttt{rv\_single\_outlier\_probability};][]{DR4-DPACP-233},
used in post-processing to invalidate unreliable measurements; the NSS
mode, with the orbital-motion correction of the spectra and the LIA
estimation of systemic velocities \citep{DR4-DPACP-236}; the second-order
straylight correction in \texttt{Scatter}; the improved wavelength
calibration (Appendix~\ref{app:calibpipe}); and the extended
identification of contaminating sources, which now includes an empirical
contamination model beyond the window-overlap region
(Sect.~\ref{sec:ccdspectra}, step 13).

\section{Atmospheric parameter assignment and template selection}\label{sec:appendix_atmparams}

The knowledge of a star's atmospheric parameters, that is the effective temperature, the surface gravity ($\log g$) and the metallicity ([Fe/H]), is an essential prerequisite for the RVS pipeline. These parameters are fundamentally required to select a synthetic spectrum that is as similar as possible to that of the observed star. This template is then cross-correlated with the observed RVS spectrum to derive both the spectroscopic radial velocity and the rotational broadening velocity. Throughout this appendix, and contrary to the convention adopted in the rest of the paper (Sect.~\ref{sec:notation}), the effective temperatures refer to the parameters assigned to the star (\texttt{rv\_atm\_param\_star\_teff}), except where the parameters of the selected template (\texttt{rv\_template\_teff}) are explicitly mentioned; we denote the former $T_{\rm eff}^{\rm star}$ and the latter $T_{\rm eff}^{\rm templ}$ where the distinction matters. 

In the 846--870\,nm domain, the precision of these kinematic data is
highly sensitive to this selection. Minor mismatches within the F, G, and
K types (which constitute 96\,\% of the dataset) are relatively
benign, thanks to the ubiquitous strong \ion{Ca}{ii} lines; the critical
failure modes occur across temperature regimes, when a template dominated
by the \ion{Ca}{ii} lines is correlated against a hot star dominated by
hydrogen lines, or against an M-type spectrum dominated by TiO bands, and
the cross-correlation loses its diagnostic anchor
(Sect.~\ref{sec:epochrvsingle}). Atmospheric parameters are also required
by the calibration pipeline to select its reference stars (e.g. bright,
non-saturated spectra with $4500 < T_{\rm eff}^{\rm star} < 6500$\,K for the wavelength
calibration). 

To fulfil these requirements, atmospheric parameters are assigned to each observed star during the PreProcessing phase, prior to the FullExtraction step. These parameters are sourced either from a pre-compiled catalogue, \textit{AuxAtmParams}, or from the parameters published in \gaia\ DR3 \citep{Creevey2023}; note that these input values may differ from the final astrophysical parameters derived by CU8 and published in the \gaia\ DR4 \texttt{ap\_***} tables.  The \textit{AuxAtmParams} catalogue is an extensive compilation of atmospheric parameters from the literature, drawn from major surveys (such as APOGEE, \citealt{Abdurroufetal2022},  GALAH, \citealt{Buderetal2021}, LAMOST, \citealt{Luo2015}, and Kepler, \citealt{2017ApJS..229...30M}) as well as various individual papers. It contains parameters for approximately 71 million stars, the vast majority of which ($\sim$54 million) originate from \citet{Andrae2023}. A comprehensive description of the \textit{AuxAtmParams} catalogue, its contents, and the selection criteria for its sub-catalogues is available in \citet{LL:OML-012}, and the data are available via the DPAC auxiliary-data repository\footnote{\url{https://www.cosmos.esa.int/web/gaia/dr4-auxiliary-data-for-rvs-pipeline}}.

To assign the most reliable parameters to each star, the pipeline
follows the priority sequence summarised in
Table~\ref{tab:atmparam_priority}: the parameters compiled from the
external literature are preferred; the \gaia\ DR3 spectroscopic parameters
(GSP-Spec, \citealt{RecioBlanco2023}; ESP-HS and ESP-UCD, \citealt{Creevey2023}) are then adopted
within their temperature validity ranges, followed by the
\citet{Andrae2023} subset of \textit{AuxAtmParams} and by the GSP-Phot
photometric parameters, which cover the majority of the stars. When no
catalogue provides parameters, an internal estimation is performed for the
bright stars (DetermineAp module; Sect.~6.5 of \citealt{Sartoretti18}),
and default values are assigned to the fainter ones.

\begin{table*}[ht]
\caption{Priority sequence for the assignment of the atmospheric parameters.}
\label{tab:atmparam_priority}
\centering
\begin{tabular}{c l l r}
\hline\hline
Priority & Source & Condition & Stars [\%] \\
\hline
1 & Literature compilation (\textit{AuxAtmParams}, excluding \citealt{Andrae2023}) & -- & 1.5 \\
2 & \gaia\ DR3 GSP-Spec \citep{RecioBlanco2023} & $3600 < T_{\rm eff}^{\rm star} < 8000$~K & 1.5 \\
3 & \gaia\ DR3 ESP-HS \citep{Creevey2023} & $7000 < T_{\rm eff}^{\rm star} < 50\,000$~K & 1 \\
4 & \gaia\ DR3 ESP-UCD\tablefootmark{b} \citep{Creevey2023} & $T_{\rm eff}^{\rm star} < 2700$~K & $2 \times 10^{-4}$ \\
5 & \citet{Andrae2023} (within \textit{AuxAtmParams}) & $3100 \le T_{\rm eff}^{\rm star} \le 6900$~K\tablefootmark{a} & 18 \\
6 & \gaia\ DR3 GSP-Phot \citep{Creevey2023} & -- & 63 \\
7 & Internal estimation (DetermineAp) & $\grvsext \le 12$ & 0.5 \\
8 & Default values ($T_{\rm eff}^{\rm star} = 5500$~K, $\log g = 4.5$, $\mathrm{[Fe/H]} = 0$) & $\grvsext > 12$ & 14.5 \\
\hline
\end{tabular}
\tablefoot{The last column gives the fraction of the processed stars covered by each source. The temperature conditions apply to the parameters assigned to the star, $T_{\rm eff}^{\rm star}$ (\texttt{rv\_atm\_param\_star\_teff}), from which the template is subsequently selected. Each source is used only when none of the higher-priority ones
provides parameters for the star.
\tablefoottext{a}{Required in both \citet{Andrae2023} and GSP-Phot.}
\tablefoottext{b}{Only about 600 stars.}}
\end{table*}

The final atmospheric parameters associated with each star are published in the \gaia\ DR4 archive within the \texttt{all\_source\_rvs} table, specifically in the columns \texttt{rv\_atm\_param\_star\_teff}, \texttt{rv\_atm\_param\_star\_logg}, and \texttt{rv\_atm\_param\_star\_fe\_h}. The provenance of these parameters is recorded in the \texttt{rv\_atm\_param\_origin} column. Furthermore, when the parameters are sourced from \textit{AuxAtmParams}, the Origin ID of the specific sub-catalogue is provided in the \texttt{rv\_atm\_param\_gb\_catalogue} column.

Once the atmospheric parameters are assigned to a target star, they are used to select the most appropriate synthetic spectrum from the auxiliary spectral library. This library contains 6639 synthetic spectra, compiled from the MARCS models specifically tailored for the RVS pipeline and the TLUSTY/SYNSPEC models described by \citet{DR4-DPACP-192}.
 The selection of the optimal template is based on minimising the weighted distance between the atmospheric parameters assigned to the star and those defining the grid of synthetic spectra \citep[see Sect.~6.5 of][]{Sartoretti18}. The parameters of the successfully matched synthetic spectrum are subsequently stored in the \texttt{all\_source\_rvs} table within the fields \texttt{rv\_template\_teff}, \texttt{rv\_template\_logg}, and \texttt{rv\_template\_fe\_h}.

However, to improve the accuracy of the derived radial velocities for bright, hot stars, specifically those with an assigned $T_{\rm eff}^{\rm star} > 6500$\,K and an external apparent magnitude $\grvsext \leq 12$\,mag, the synthetic spectrum parameters undergo a dedicated re-determination process during the STA stage. This specific procedure is detailed in \citet{LL:RHB-013}. For the stars where this specialised hot-star treatment is applied (1\,134\,257, among them 1\,017\,854 valid), the \texttt{redetermine\_ap\_hot\_stars} boolean flag is set in the data release; consequently, for these specific cases, the final template parameters differ from the initial atmospheric parameters assigned to the star.

Finally, the selected synthetic spectrum is transformed into the specific template required for the cross-correlation process. To achieve this, the pipeline convolves the high-resolution synthetic spectrum with the appropriate RVS instrumental profile. The convolved spectrum is subsequently resampled to a constant wavelength step of 0.00747\,nm \citep[see Sect.~6.7 of][]{Sartoretti18}. This fine sampling grid, which is ten times denser than the nominal RVS resolution element, is chosen to facilitate the highly precise determination of sub-pixel Doppler shifts during the cross-correlation procedure.

\section{CCD processing flags in \texttt{rvs\_transit\_description}}\label{sec:appendix_ccd}

The combination of the invalid-reason codes and of the \texttt{ccd\_status}
flags, set during processing (see Sect.~\ref{sec:ccdspectra}), provides a
description of the processing history and quality of each CCD spectrum.
This information is stored in the table \texttt{rvs\_transit\_description}.

\subsection{CCD spectrum invalid-reason codes}\label{sec:invalid_reason}

Each CCD spectrum that is excluded from further processing is assigned an
invalid-reason code, stored in the field \texttt{ccd\_invalid\_reason} of
the \texttt{rvs\_transit\_description} table. This code identifies the
first condition that caused the spectrum to be rejected.

Table~\ref{tab:TDinvalidreason} summarises the distribution of the
invalid-reason codes for the bright and faint CCD spectra, grouped
according to the pipeline stage at which they are assigned. In the table,
a dash indicates that the corresponding filter is not applied in that
processing mode, while a percentage of 0.000 for certain criteria in the
FAINT sample (Codes 76, 77, and 81) occurs because the information
required to evaluate these flags is extracted only for brighter sources:
WC0 (2D) windows are assigned primarily to stars with $\obgrvs \le 7$
(or rarely in Calibration Faint Star mode), double-lined spectra are
identified only for sources with $\grvsext \le 12$, and emission lines are
evaluated only for $\grvsext \le 13$.

By far the most common invalidation reason is the inability to deblend
spectra that required it (Code 29; see Step 9, Sect.~\ref{sec:ccdspectra}),
followed by spectra acquired during a bad-data interval (Code 1), the
timings and reasons for which are published in the \gaia\ DR4 archive table
\texttt{gaia\_gap}. The RVS bad-data intervals include periods
corresponding to decontaminations, refocusing events, the commissioning of
new versions of the onboard VPU, intervals with high AGIS residuals, and
gaps in the ObjectLogs.

Spectra invalidated during the \textit{Pre-processing} and \textit{Full
Extraction} stages, along with those flagged for jumps or spikes
(Code 62), are entirely removed from the pipeline and are not used for
computing epoch or mean data. Conversely, spectra invalidated during the
\textit{STA} (excluding Code 62) and \textit{MTA} stages are retained for
the production of the epoch data, but are excluded from the derivation of
the mean per-source data.

\begin{table*}
\caption{Distribution of the \texttt{ccd\_invalid\_reason} codes in \texttt{rvs\_transit\_description}.}
\label{tab:TDinvalidreason}
\centering
\begin{tabular}{lp{9cm}cc}
\hline\hline
\texttt{ccd\_invalid\_reason} & Description & BRIGHT (\%) & FAINT (\%) \\
\hline
0  & No invalid reason set & $61.19$ & $70.74$ \\

\hline
\multicolumn{4}{l}{\textit{Pre-processing}} \\
\hline

1  & Bad data interval & $4.55$  & $4.75$  \\
3  & Attitude unavailable at AF1 sampling time & $1.9\times10^{-4}$ & $2.1\times10^{-4}$ \\
10 & Field-angle computation failure or $\sigma_\eta > 200$ mas  & $0.010$ & $0.010$ \\

\hline
\multicolumn{4}{l}{\textit{Full Extraction }} \\
\hline
24 & Negative flux after bias non-uniformity correction & $7.6\times10^{-5}$ & $1.2\times10^{-4}$ \\
25 & Negative flux after background correction & $5.5\times10^{-5}$ & -- \\
26 & Negative flux after deblending & $0.0026$ & -- \\
27 & Too many saturated samples & $0.0022$ & $5.5\times10^{-4}$ \\
28 & High straylight level & $0.256$ & $0.202$ \\
29 & Required deblending but not deblended & $26.33$ & $19.55$ \\
30 & Single spectrum in transit & $1.91$ & $1.82$ \\
31 & Cosmetic defect or hot column & $1.34$ & $1.37$ \\
40 & Spectrum could not be normalised & $0.020$ & $4.5\times10^{-4}$ \\
41 & Problem with the input data of the magnitude estimation & $3.8\times10^{-6}$ & 0.000 \\
45 & Double detection (low priority) & $0.009$ & $0.0017$ \\
46 & Window truncated at CCD edge & $0.032$ & $0.028$ \\
50 & Too many cosmic-ray affected samples & $0.0078$ & $0.0074$ \\
91 & Too many bad deblended samples & $2.0\times10^{-6}$ & $3.3\times10^{-6}$ \\
92 & Too many bad samples & 0.0061 & 0.0084 \\
94 & Spurious structures detected & 0.012 & 0.012 \\

\hline
\multicolumn{4}{l}{\textit{STA processing}} \\
\hline
54 & No radial velocity produced by STA (BRIGHT) & $3.76$ & -- \\
56 & Calibration faint-star mode & $0.13$ & $0.050$ \\
58 & Emission lines detected, no radial velocity & $5.2\times10^{-4}$ & $7.3\times10^{-7}$ \\
61 & Cross-correlation failure (FAINT) & -- & $0.526$ \\
62 & Jump or spike detected in spectrum & $0.136$ & $0.239$ \\

\hline
\multicolumn{4}{l}{\textit{MTA processing}} \\
\hline
71 & Duplicated transit & $0.011$ & $5.4\times10^{-5}$ \\
76 & Double-lined spectrum & $0.058$ & 0.000 \\
77 & Emission-line transit & $0.0046$ & 0.000 \\
78 & Contamination from a bright source & $0.212$ & $0.689$ \\
81 & WC0--WC0 blended bright spectrum & $0.0011$ & 0.000 \\

\hline
\end{tabular}
\tablefoot{Percentages are given for the BRIGHT and FAINT processing modes, relative to the total number of CCD spectra in each sample: 6\,066\,826\,539 in the BRIGHT sample and 20\,993\,335\,599 in the FAINT sample (nominally, there are three CCD spectra per transit). A dash indicates that the invalidation reason is not applicable to the corresponding processing mode. Horizontal separators indicate the pipeline stage at which the flag is set.}
\end{table*}

\subsection{CCD spectrum status flags}\label{sec:ccd_status}

Each CCD spectrum that is not entirely removed from the pipeline (that
is, excluding the spectra invalidated during the \textit{Pre-processing}
and \textit{Full Extraction} stages and those flagged for jumps or spikes
(Code 62), described in the previous section) is associated with a set
of bitwise flags stored in the \texttt{ccd\_status} field. These flags encode the processing history and identify specific
conditions affecting the spectrum, such as blending, contamination, or a
low signal-to-noise ratio.

Table~\ref{tab:TDccdstatus} lists the definition and the occurrence of the
\texttt{ccd\_status} flags for the bright and faint spectra. All the flags
are set during the \textit{Full Extraction} stage, except for those
related to the normalisation (bits 21--24) and to the astrometric-motion
correction (bit 38), which are set in the STA stage.

\begin{table*}[ht]
\caption{Description and occurrence of the \texttt{ccd\_status} bit flags in \texttt{rvs\_transit\_description}.}
\label{tab:TDccdstatus}
\centering
\small
\setlength{\tabcolsep}{4pt}
\begin{tabular}{l p{9cm} r r}
\hline\hline
\texttt{ccd\_status} & Description & BRIGHT [\%] & FAINT [\%] \\
\hline
\multicolumn{4}{l}{\textbf{Deblending and truncation}} \\
bit0\_isDeblended            & The spectrum was deblended.                                                   & 23.804 & 27.809 \\
bit1\_isOverlapped           & Window overlaps with another (may not be truncated).                         & 24.687 & 27.952 \\
bit2\_isTruncated            & Macrosamples modified to avoid conflicts or edges.                           & 21.661 & 24.942 \\
bit3\_isReblended            & The spectrum was reblended (rectangular windows).                            & 0.286  & 0.032  \\
bit4\_isRectTruncWin         & Window is truncated but remains rectangular.                                 & 1.259  & 0.758  \\
bit5\_deblendCondNum         & Deblending was numerically unstable.                                         & 17.805 & 10.821 \\
bit8\_WC0BlendedWithWC0      & WC0 window blended with another WC0; excluded from the source products (\texttt{ccd\_invalid\_reason} = 81). & 0.004  & 0.000  \\
bit9\_WC0BlendedWithWC1      & WC0 window blended with a WC1 spectrum.                                      & 0.089  & 0.000  \\
bit10\_isBoxCarDeblended     & Boxcar smoothing used during deblending.                                     & 0.063  & 27.830 \\
bit11\_hasContamBlends       & A blend used is flagged as missing point-background contribution.            & 7.097  & 7.084  \\
\hline
\multicolumn{4}{l}{\textbf{Background, bias, and cleaning}} \\
bit12\_isBrightContaminated        & Contaminated by a nearby brighter source (step 13); \texttt{ccd\_invalid\_reason} = 78.     & 0.378  & 0.977  \\
bit13\_isBiasNuPoorlyCorr    & Lower-quality correction of the bias non-uniformity.                         & 4.620  & 4.939  \\
bit15\_isMissingPointBgContrib      & Contaminant without RVS window, brighter than the target plus 2 mag (step 7).  & 9.478  & 14.509 \\
bit16\_faintPBGContribution       & Contaminant without RVS window, fainter than the target by more than 2 mag (step 7).  & 11.929 & 0.023  \\
bit18\_isNegBasicCleaning    & Total flux $\le 0$ after straylight/background removal.                      & 0.417  & 19.223 \\
bit19\_isNegDeblendColl      & Total flux $\le 0$ after deblending.                                         & 0.470  & 19.780 \\
bit20\_isSaturatedSamples    & One or more samples are saturated.                                           & 2.181  & 2.123  \\
\hline
\multicolumn{4}{l}{\textbf{Normalisation and spectrum shape}} \\
bit21\_isNormalised          & Spectrum divided by the pseudo-continuum.                                    & 100.000 & 100.000 \\
bit22\_isNormUsingTemplate   & Normalised using the template.                                               & 11.923  & --      \\
bit23\_isFluxOffsetApp       & Flux offset applied before normalisation.                                    & 82.038  & 100.000 \\
bit24\_isDegradedNorm        & Normalised by a constant (used for low S/N and cool stars).                  & 86.491  & 99.987  \\
bit25\_hasPositiveGrad       & Positive gradient detected (e.g. TiO bands).                                 & 1.140   & 0.110   \\
bit26\_hasNegativeGrad       & Negative gradient detected.                                                  & 0.552   & 0.160   \\
bit27\_hasLowSN              & S/N too low for standard methods.                                            & 86.259  & 99.984  \\
\hline
\multicolumn{4}{l}{\textbf{Pre-processing}} \\
bit29\_hasLargeEtaError      & Field-angle $\eta$ error $> 0.014$~nm or 5~\kms.                             & 0.002   & 0.001   \\
\hline
\multicolumn{4}{l}{\textbf{Source identification (IDT/IDU)}} \\
bit30\_isNewSource           & No match in catalogue; new \texttt{source\_id} created.                      & 3.829   & 2.889   \\
bit31\_isNewSourceByMerg     & Source created by merging previous entries.                                  & 0.453   & 0.259   \\
bit32\_isNewSourceBySplit    & Source created by splitting a single entry.                                  & 3.364   & 2.623   \\
bit33\_isAmbiguousMatch      & Two candidate sources found for this transit.                                & 4.800   & 5.647   \\
bit34\_isDoubleDetHighPrio   & High-priority component of a double detection.                               & 0.306   & 0.219   \\
bit35\_hasMultiplePeaks      & IDU detects more than one peak.                                              & 2.202   & 1.554   \\
bit36\_isDoubleDetection     & Component of an onboard double detection.                                    & 0.306   & 0.219   \\
\hline
\multicolumn{4}{l}{\textbf{Other}} \\
bit37\_inconsistMag          & Discrepancy between onboard/RVS and external magnitudes.                     & 0.061   & 0.271   \\
bit38\_astroMotionCorr       & Wavelengths shifted for astrometric motion (NSS mode).                       & 4.100   & --      \\
\hline
\end{tabular}
\tablefoot{Percentages are given for the BRIGHT ($\grvsext \le 14$, including the NSS mode) and FAINT samples, relative to the total number of CCD spectra in each sample. All the flags are set during Full Extraction, except the normalisation flags (bits 21--24) and the astrometric-motion correction flag (bit 38), which are set in STA. The \texttt{ccd\_status} field is populated at the STAMTA stage, and is therefore available only for the CCD spectra that were not removed during the Pre-processing and Full Extraction stages (this will change in \gaia\ DR5, where the field will be provided also for the removed spectra). A CCD spectrum can have several flags activated simultaneously. A dash indicates that the flag cannot be set in that sample: the normalisation using the template (bit 22) and the astrometric-motion correction (bit 38) are applied only in the BRIGHT and NSS modes. The zero occurrence of bits 8 and 9 in the FAINT sample follows instead from the window allocation, the WC0 (2D) windows being assigned essentially only to the stars with $\obgrvs \le 7$. Missing bit indices correspond to unused flags. The percentages here and in Table~\ref{tab:TDinvalidreason} are not directly comparable: \texttt{ccd\_invalid\_reason} records only the first reason found, whereas \texttt{ccd\_status} accumulates all the applicable flags.}
\end{table*}

\section{Filtering spurious radial velocities using UMAP}\label{app:umap}

The two following filters have been developed and are applied only for the stars with 
$G_{\mathrm{RVS}}^{\mathrm{ext}}\le14$.

\subsection{Filtering spurious radial velocities due to template mismatch using UMAP}
\label{app:template_mismatch}

Visual inspection of 2D histograms of the mean radial velocity against the
external magnitude ($G_{\mathrm{RVS}}^{\mathrm{ext}}$) revealed coherent,
non-physical groupings of stars. These strongly de-centred groups, often
exhibiting suspiciously large absolute radial velocities beyond
$\pm 500\,\mathrm{km\,s}^{-1}$, were found to be correlated with specific
assigned template effective temperatures ($T_{\mathrm{eff}}$). This indicates
that most of these extreme velocity values are spurious and primarily
originate from a mismatch between the assigned synthetic template and the
observed spectrum.

To systematically identify and filter out these spurious measurements, a
multidimensional analysis using the Uniform Manifold Approximation and
Projection \citep[UMAP;][]{mcinnes2018} dimensionality reduction tool was
implemented. Because the characteristics of the outliers vary across the
parameter space, the data were divided into distinct $T_{\mathrm{eff}}$
regimes and template configurations.

For each subset, the UMAP algorithm was fed a standardised set of processing
and observational features. These inputs included Cross-Correlation Function
(CCF) shape parameters (such as kurtosis, skewness, and main peak amplitude),
expected signal-to-noise ratios, photometric magnitudes, pseudo-continuum information, numbers of transits, and radial velocity uncertainties. The CCF shape parameters used here, and in
Appendix~\ref{app:bad_ccf}, are internal to the pipeline and are not
published in the archive; they are designated by their internal names. Density
maps in the resulting two UMAP dimensions were then compared between the full
subset and a tracer population of manually selected high-velocity stars
(typically $|\vr| > 500\,\mathrm{km\,s}^{-1}$, adapted per regime), which at
these extreme values is dominated by mismatch victims rather than genuine
high-velocity stars \citep{Katz2025}. For each pixel of the UMAP plane, the relative
difference between the total and tracer densities was computed, and pixels
below a given threshold were flagged as contaminated. All stars falling in
the contaminated pixels were then rejected, irrespective of their measured
velocity. The threshold controls a trade-off between the purity and the
completeness of the cleaned sample: stricter cuts remove more of the spurious
tail but at the cost of discarding an increasing number of well-measured
stars, and it was therefore tuned separately for each subset.

\begin{figure*}
   \centering
   \includegraphics[width=0.9\textwidth]{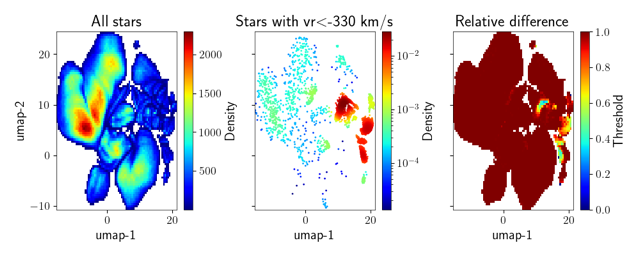}
   \vspace{0.2cm}

   \includegraphics[width=0.9\textwidth]{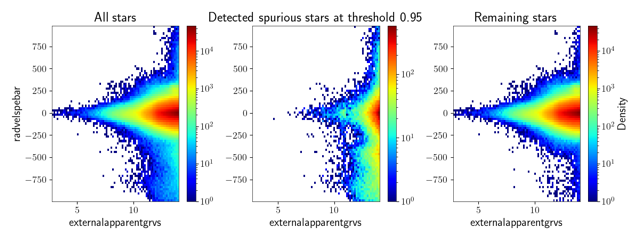}

   \caption{UMAP-based flagging of spurious radial velocities for stars with
   assigned template temperatures $3400 \le T_{\mathrm{eff}} \le 4250$\,K.
   \textit{Top:} 2D UMAP projection of the parameter space. The left panel
   shows the density of all stars in this regime, the middle panel the
   normalised density of the tracer outliers (stars with
   $\vr < -330\,\mathrm{km\,s}^{-1}$), and the right panel the relative
   difference between the two, on which the rejection threshold is defined.
   \textit{Bottom:} Effect of the template-mismatch filter on the radial
   velocity versus external magnitude ($G_{\mathrm{RVS}}^{\mathrm{ext}}$)
   distribution. The left panel shows the initial sample containing the
   non-physical tail of large negative velocities, the middle panel the
   $33\,002$ outliers isolated and flagged as invalid with the 0.95 threshold
   on the UMAP relative difference, and the right panel the cleaned
   distribution of the remaining valid stars.}
   \label{fig:umap_filter_3400_4250}
\end{figure*}

The specific UMAP hyperparameter configurations and outlier characteristics
for the processed subsets are detailed below:

\begin{itemize}
   \item Intermediate stars ($3400 \le T_{\mathrm{eff}} \le 4250$\,K
   with $\texttt{rv\_atm\_param\_origin} = 111$ or $777$): This subset is
   restricted to stars whose atmospheric parameters originate from GSP-Phot
   or from the catalogue of \citet{Andrae2023}, which exhibited a very specific asymmetric tail of large negative radial
   velocities; stars with $\vr < -330\,\mathrm{km\,s}^{-1}$ were used as
   tracers. Utilising hyperparameters \texttt{min\_dist}=0.8 and
   \texttt{n\_neighbors}=70, a relative difference threshold of 0.95 was
   applied, flagging $33\,002$ spurious measurements
   (Fig.~\ref{fig:umap_filter_3400_4250}). The removed sources were highly
   localised in regions of the UMAP plane characterised by near-zero
   \texttt{ccfskewness}, negative \texttt{ccfkurtosis}, and high
   \texttt{phota0\_val}. Visual validation of the rejected sources showed
   noisy spectra, frequently with a positive continuum slope that imprints a
   negative slope on the CCF and favours a spurious correlation peak near
   $-500\,\mathrm{km\,s}^{-1}$, as well as CCFs with multiple low-amplitude
   peaks and low correlation coefficients.

   \item Cool stars ($T_{\mathrm{eff}} < 3600$\,K): UMAP
   hyperparameters were optimised to \texttt{min\_dist}=0.95 and
   \texttt{n\_neighbors}=50. The overlap with the intermediate regime is
   only apparent, as the intermediate filter is restricted to the parameter
   origins listed above. The sample was further split based on the
   availability of valid $G_{\mathrm{BP}}$ and $G_{\mathrm{RP}}$ magnitudes;
   a relative difference threshold of 0.99 was applied to stars with
   available BP/RP photometry, while a slightly relaxed threshold of 0.92 was
   used for those without.

   \item Hot stars ($T_{\mathrm{eff}} \ge 6500$\,K): The hot star
   sample was divided based on the origin of the atmospheric parameters
   (\texttt{GSP-Phot} versus \texttt{ReDetermineApHotStars}). UMAP was run
   using \texttt{min\_dist}=0.95 and \texttt{n\_neighbors} set to either 50
   or 100, depending on the specific subgroup. A uniform relative difference
   threshold of 0.99 was imposed to identify and discard outliers.

   \item Default template: Stars processed with the default template
   (the default atmospheric parameters) contained the largest volume of outliers
   and required a strict threshold of 0.999. For this subset
   (\texttt{min\_dist}=0.5, \texttt{n\_neighbors}=50), the UMAP density
   mapping revealed that the removed stars were strongly dependent on
   parameters such as \texttt{rv\_single\_outlier\_probability},
   \texttt{expected\_sig\_to\_noise}, the standard deviations, and the CCF shape
   characteristics. This subset alone contributes $922\,911$ (non-duplicated)
   flagged sources.
\end{itemize}

In each regime, we verified that none of the rejected sources belongs to the
sample of genuine high-velocity stars confirmed by ground-based spectroscopic
follow-up \citep{Katz2025}, so that the filter does not discard real
extreme-velocity objects. However, we prioritised purity over completeness, and some genuine
high radial velocity stars may have been filtered.
In total, $1\,031\,895$ sources have both their multi-transit and epoch radial velocities flagged as invalid because of template mismatches identified with UMAP during post-processing. The corresponding \texttt{rv\_invalid\_reason} flags are also activated (bit 20 for the multi-transit radial velocities, see Table~\ref{tab:rvinvalidreason}; and bit 13 for the epoch radial velocities, see Table~\ref{tab:cu6_epoch_rv_invalidreason}).

\subsection{Filtering spurious radial velocities due to bad CCFs}
\label{app:bad_ccf}

\begin{figure*}
   \centering
   \includegraphics[width=\textwidth]{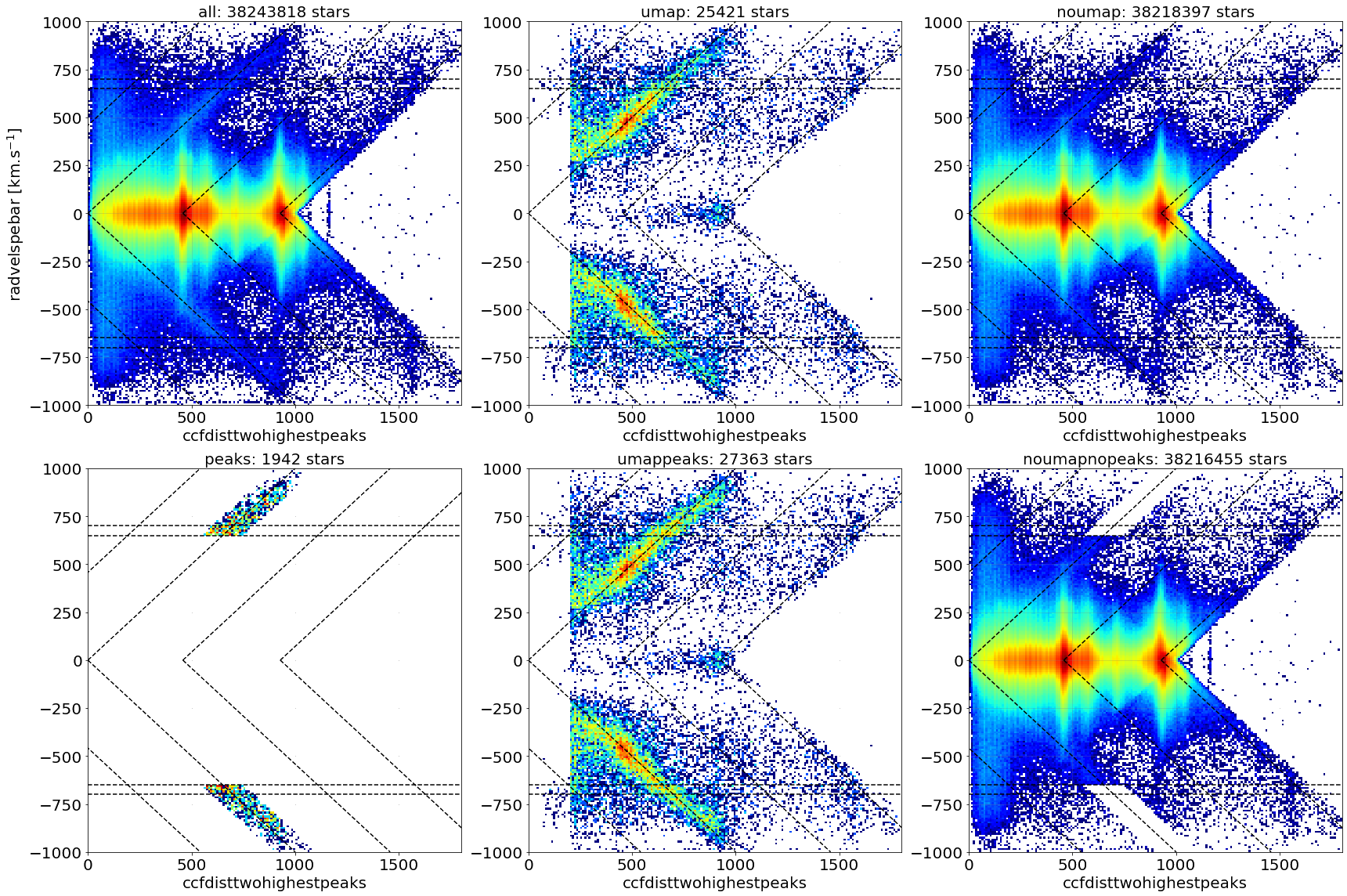}
   \caption{Construction of the bad-CCF filter in the plane of the radial
   velocity versus the distance between the two highest CCF peaks
   (\texttt{ccfdisttwohighestpeaks}). \textit{Top row, from left to right:}
   the full sample, showing the diagonal sequences of spurious velocities;
   the $25\,421$ sources selected by UMAP; and the full sample after removal
   of the UMAP selection, in which residual diagonal sequences are still
   visible. \textit{Bottom row, from left to right:} the $1\,942$ additional
   stars identified along these residual diagonals with
   $|\vr| > 650\,\mathrm{km\,s}^{-1}$; the combined UMAP plus diagonal
   selection; and the full sample after removal of the combined selection,
   in which the diagonal sequences have disappeared.}
   \label{fig:bad_ccf}
\end{figure*}

A second, smaller family of spurious radial velocities was identified by
comparing the \gaia\ DR4 velocities with ground-based reference values (from
APOGEE~DR17, GALAH~DR3, and other surveys; $2\,873\,374$ stars in common).
The radial velocity residuals form narrow diagonal sequences when plotted
against the distance between the two highest peaks of the CCF
(\texttt{ccfdisttwohighestpeaks}): the residual is tightly correlated with
the peak separation, indicating that in these sources the tallest CCF peak,
from which the radial velocity was derived, is spurious, while the true
velocity corresponds to the second peak. Similar diagonal features are
visible in the ($\texttt{ccfdisttwohighestpeaks}$, $\vr$) plane of the full
sample (Fig.~\ref{fig:bad_ccf}, top left panel).

These sources were flagged with the same UMAP density-contrast methodology as
in Appendix~\ref{app:template_mismatch}, with three differences. First, the
input space consists of 12 features dominated by CCF multiplicity diagnostics
(among others \texttt{ccfisdoublepeak}, \texttt{ccfislowamplitudemainpeak},
\texttt{ccfdisttwohighestpeaks}, \texttt{ccfkurtosis}, and the derived
quantity $\texttt{ccfdisttwohighestpeaks} - |\vr|$, which is close to zero
along the diagonal sequences). Second, the projection was run on the full
valid sample (in three chunks, with consistent results), with
\texttt{min\_dist}=0.25 and \texttt{n\_neighbors}=50. Third, since these
outliers are not confined to extreme velocities, the contaminated pixels were
located using a manually vetted, non-exhaustive sample of 363 problematic
stars instead of a velocity cut, with a relative difference threshold of
0.99. This selection yields $25\,421$ unique sources, which trace the
diagonal sequences of the full sample (Fig.~\ref{fig:bad_ccf}, top middle
panel) and whose position in the UMAP plane is indeed driven by the
double-peak and low-amplitude-peak diagnostics.

Two refinements were applied to this list. On the one hand, 715 stars with
$\vr \in [-100, 100]\,\mathrm{km\,s}^{-1}$, clumping at a peak separation of
$\sim$928~km\,s$^{-1}$, were removed from the rejection list: this peak
separation corresponds to a known artefact produced by the correlation
between groups of spectral lines separated by this velocity distance
\citep[see their Appendix~D]{DR4-DPACP-240}, and for
these stars it is the second peak, not the tallest one, that is spurious. On
the other hand, residual diagonal sequences remain visible after the removal
of the UMAP selection (Fig.~\ref{fig:bad_ccf}, top right panel): the
$1\,942$ stars lying along these diagonals with
$|\vr| > 650\,\mathrm{km\,s}^{-1}$ (Fig.~\ref{fig:bad_ccf}, bottom left
panel) were therefore added to the list. The combined selection
(Fig.~\ref{fig:bad_ccf}, bottom middle panel) removes the diagonal sequences
from the full sample (Fig.~\ref{fig:bad_ccf}, bottom right panel), and the
final rejection list contains $26\,648$ sources.

The list was validated with the ground-based reference stars it contains: of
the 398 reference stars flagged, 378 ($\sim$95\%) have velocity residuals
larger than 100~km\,s$^{-1}$ and are therefore confirmed as spurious.
Because the flagged velocities partly overlap the systemic velocities of the
LMC, the SMC, and NGC~3201, we also verified, using spatial and velocity
selections, that only a negligible fraction of the members of these objects
is affected (about 60 stars in the LMC, and one each in the SMC and
NGC~3201).

In total, 26\,648 stars have had their multi-transit radial velocities invalidated in post-processing, with bit 9 set in the invalid-reason parameter (\texttt{invalid\_ccf}, Table~\ref{tab:rvinvalidreason}). 
The corresponding epoch radial velocities have not been invalidated, as they do not exhibit the same behaviour.

\section{Filtering spurious radial velocities at the faint end using
\texttt{rv\_single\_outlier\_probability}}\label{app:outlier_probability}
While the UMAP-based filters of Appendix~\ref{app:umap} address the bright
sample, the dominant source of spurious radial velocities at the faint end is
the degradation of the S/N of the spectra. The rate of outlier
radial velocities, estimated from the wings of the radial velocity
distributions ($|\vr| > 525$~\kms, where spurious measurements dominate;
\citealt{Katz2025}), is a strong function of magnitude: it is
negligible ($\lesssim 1\%$) for $\grvsext \le 14$ and rises
steeply at fainter magnitudes, reaching several tens of percent at
$\grvsext \sim 16.5$. These outliers are filtered using the
parameter \texttt{rv\_single\_outlier\_probability} \citep{DR4-DPACP-233},
which is computed for the stars with $\grvsext > 11$ and
$3700 \le \texttt{rv\_template\_teff} \le 6500$~K; it is not populated
when \texttt{radial\_velocity\_single} is unavailable, nor for the
sources whose radial velocity is derived with the scan-angle model
(\texttt{rv\_single\_method\_used} = 5; Sect.~\ref{par:scanangle}), and
it is set to 2 when no valid score could be computed (in which case the
radial velocity is invalidated). 
The choice of the threshold(s) requires balancing contamination against
completeness. Both are evaluated per magnitude bin on the sources with
$\grvsext > 11$ and $3700 \le \texttt{rv\_template\_teff} \le 6500$~K whose
radial velocity is valid by all the other criteria, but they are normalised
differently. The completeness is the fraction of those radial velocities
that the cut retains, so that the sample before the cut is its denominator.
The contamination is the residual fraction of spurious measurements among
the radial velocities that the cut retains, so that the retained sample is
its denominator; the number of spurious measurements is estimated from the
$|\vr| > 525$~\kms\ wings following \citet{Katz2025}, and since spurious
velocities falling at smaller $|\vr|$ are not counted, the contamination so
estimated is a lower limit.
Imposing a fixed contamination level per magnitude bin becomes
prohibitively costly beyond $\grvsext \sim 15$: at
$\grvsext \in [15, 15.25]$, a threshold of 0.12 is required to
reach $\sim$1\% contamination, retaining only 33\% of the valid stars, and
below 1\% becomes unreachable at fainter magnitudes. Three strategies were
therefore compared on the stars with template temperatures
$3700 \le T_{\mathrm{eff}} \le 6500$~K: no filtering; constant thresholds
per magnitude range ($\le 0.95$ for $11 < \grvsext \le 14$,
$\le 0.5$ for $14 < \grvsext \le 16$); and a cut varying
linearly with magnitude, applying no filtering for
$\grvsext \le 14$ (where the contamination is already below
1\%) and retaining, for $14 < \grvsext \le 16$, only the stars
with $\texttt{rv\_single\_outlier\_probability} \le
1 - 0.5\,(\grvsext - 14)$. The linear cut, which progressively
tightens the threshold with magnitude, provides the best compromise: the 5\%
estimated contamination level (a lower limit, as above) is reached at
$\grvsext \sim 15.35$,
compared to $\sim$15.25 for the constant thresholds and $\sim$14.6 without
filtering. 

Validation against external catalogues (APOGEE~DR17, \citealt{Abdurroufetal2022}; GALAH~DR3, \citealt{Buderetal2021}; CS18, \citealt{Soubiran2018}; and cluster members) shows that the filtering has no significant impact on the accuracy of the radial velocities, while it significantly improves their precision for $\grvsext \gtrsim 14.5$. The linear cut is preferred over the constant thresholds because, in addition to pushing the 5\% contamination limit slightly fainter, it yields a better precision for $\grvsext > 15.25$ (reaching $\sim$10~\kms\ at $\grvsext \sim 15.35$, with a completeness of $\sim$35\% and an estimated contamination of $\gtrsim 5$\%) and avoids discontinuities in the selection at the threshold boundaries. This linear cut was therefore adopted for the catalogue validation and is recorded in bit 23 of \texttt{rv\_invalid\_reason}, invalidating the large majority (about 89\%) of the radial velocities in the FAINT sample (Table~\ref{tab:rvinvalidreason}). Since the invalidated radial velocities are nevertheless published in the \texttt{all\_source\_rvs} table together with \texttt{rv\_single\_outlier\_probability}, users can define their own threshold, stricter or more relaxed than the adopted cut, to suit the completeness--contamination trade-off of their science cases.

\section{Validation of the multi-transit \texttt{grvs\_mag}
uncertainties}\label{app:grvserrors}

The multi-transit uncertainties are obtained from the dispersion of the
epoch fluxes (Sect.~\ref{sec:multigrvs}). Their quality is assessed here in
two independent ways.

\subsection{Split-half test}\label{app:splithalf}

The valid epoch fluxes of each source were split at random into two halves,
each combined exactly as the pipeline combines a complete source: the flux is
the median of the epoch fluxes and its uncertainty the standard error of that
median. The two halves share no transit, so their difference has variance
$\sigma_A^2 + \sigma_B^2$ exactly, with no correlation to model and nothing
fitted; unlike the comparison with \gaia\ DR3 below, this test can fail.

The test was run on one source in a hundred ($1.2$ million sources,
$3.6\times 10^{7}$ transits), keeping the epochs that survive the P
invalidations, that is those the pipeline itself combines. Two quantities are formed in bins of \grvsext: the dispersion
of the half-difference normalised by its predicted uncertainty,
$z_{\mathrm{split}}$, which would be unity if the uncertainties were exact;
and the uncertainty that the data themselves imply for the combination of all
the transits, $\sigma^{\mathrm{multi}}_{\mathrm{impl}}$, equal to half the
dispersion of the half-difference. Both are robust dispersions, taken as half
the 16th--84th percentile interval, and all the quantities are aggregated as
medians within each bin. Table~\ref{tab:splithalf} gives the results.

\begin{table}[ht]
\caption{Split-half test of the multi-transit \texttt{grvs\_mag} uncertainties, using \gaia\ DR4 alone.}
\label{tab:splithalf}
\centering
\small
\begin{tabular}{r r c c c c}
\hline\hline
\grvsext & $N$ & $z_{\mathrm{split}}$ & $\sigma^{\mathrm{multi}}_{\mathrm{impl}}$ & $\sigma^{\mathrm{multi}}_{G_{\rm RVS}}$ & ratio$^{a}$ \\
\hline
$6.3$  & $451$      & $0.73$ & $0.0022$ & $0.0032$ & $1.14$ \\
$7.3$  & $1\,297$   & $0.81$ & $0.0026$ & $0.0036$ & $1.15$ \\
$8.3$  & $3\,404$   & $0.79$ & $0.0033$ & $0.0042$ & $1.12$ \\
$9.3$  & $9\,492$   & $0.76$ & $0.0033$ & $0.0046$ & $1.26$ \\
$10.3$ & $23\,661$  & $0.78$ & $0.0043$ & $0.0055$ & $1.19$ \\
$11.3$ & $57\,266$  & $0.80$ & $0.0072$ & $0.0086$ & $1.16$ \\
$12.3$ & $129\,791$ & $0.81$ & $0.0151$ & $0.0178$ & $1.17$ \\
$13.3$ & $272\,695$ & $0.80$ & $0.0349$ & $0.0410$ & $1.17$ \\
$13.8$ & $385\,195$ & $0.81$ & $0.0547$ & $0.0633$ & $1.16$ \\
\hline
\end{tabular}
\tablefoot{$z_{\mathrm{split}}$ would be unity if the published uncertainties matched the observed half-to-half scatter; $\sigma^{\mathrm{multi}}_{\mathrm{impl}}$ is the uncertainty implied by the data and $\sigma^{\mathrm{multi}}_{G_{\rm RVS}}$ the published one, both in mag, and $N$ is the number of sources in the bin. The last column removes the constant $0.002$~mag calibration floor from the published value (Sect.~\ref{sec:multigrvs}). $^{a}$ $\sqrt{(\sigma^{\mathrm{multi}}_{G_{\rm RVS}})^2 - 0.002^2}
/ \sigma^{\mathrm{multi}}_{\mathrm{impl}}$.}
\end{table}

$z_{\mathrm{split}}$ is flat at $0.80$ over the whole range: the published
multi-transit uncertainties are conservative by about $20\%$. The published
and implied uncertainties differ by a factor that rises from $1.16$ at the
faint end to $1.6$ at $\grvsext \simeq 5$, but this magnitude dependence is
entirely due to the constant $0.002$~mag floor, which dominates once the
implied uncertainty approaches it: removing it leaves a flat ratio of $1.17$
(last column), consistent with $1/z_{\mathrm{split}} = 1.24$.

This conservatism arises, at least in part, from the estimator itself. The multi-transit
flux is a median, whereas its uncertainty is derived from the standard
deviation of the epoch fluxes, which is not robust: a few outlying transits
inflate the quoted uncertainty without displacing the median. Simulations of
Gaussian epoch fluxes contaminated by a few per cent of outliers reproduce the
observed value of $z_{\mathrm{split}}$. Using a robust scale estimator,
consistent with the median combination, is foreseen for \gaia\ DR5. The intrinsic variability of the sources contributes to the half-to-half
difference, which inflates both $z_{\mathrm{split}}$ and
$\sigma^{\mathrm{multi}}_{\mathrm{impl}}$; the quoted conservatism is
therefore a lower limit.

\subsection{Comparison with \gaia\ DR3}\label{app:dr3comparison}

The \gaia\ DR4$-$\gaia\ DR3 residuals were used to compare the published
multi-transit uncertainties of the two releases, $\sigma_{\rm DR4}$ and
$\sigma_{\rm DR3}$. The two catalogues are not independent, since \gaia\ DR4
covers a time span that includes the \gaia\ DR3 transits, so that
$\mathrm{Var}(\Delta G) = \sigma_{\rm DR3}^2 + \sigma_{\rm DR4}^2
- 2\rho\,\sigma_{\rm DR3}\sigma_{\rm DR4}$. Two reference values follow:
$\sqrt{\sigma_{\rm DR3}^2 + \sigma_{\rm DR4}^2}$ for independent releases
($\rho = 0$), and $\sqrt{\sigma_{\rm DR3}^2 - \sigma_{\rm DR4}^2}$ for
$\rho = \sigma_{\rm DR4}/\sigma_{\rm DR3}$, the nested optimal-combination
model, in which the \gaia\ DR3 transits are a subset of those entering
\gaia\ DR4 and are combined in the same way. The latter is not the fully
correlated limit, which for $\rho = 1$ would give
$|\sigma_{\rm DR3} - \sigma_{\rm DR4}|$. Neither release follows the nested
model exactly, since the sets of retained transits and the calibrations
differ; these departures are not modelled, and their effect is absorbed in the
term $\sigma_{\mathrm{sys}}$ below.

Table~\ref{tab:dr3dr4} gives the numbers. Over the common range
($\grvsext \le 14$~mag) the observed dispersion of the residuals,
$s_{\mathrm{emp}}$, lies between the two reference values in every magnitude
bin, and the implied correlation,
$\rho = (\sigma_{\rm DR3}^2 + \sigma_{\rm DR4}^2 -
s_{\mathrm{emp}}^2)/(2\sigma_{\rm DR3}\sigma_{\rm DR4})$, is $0.48$ on average
and ranges from $0.38$ to $0.57$, somewhat below the nested value
$\sigma_{\rm DR4}/\sigma_{\rm DR3} \simeq 0.60$: \gaia\ DR4 does not only add
transits, it also reprocesses the old ones with a better calibration. Because
$\rho$ is inferred from the residuals themselves rather than known
independently, any dispersion between the two reference values can be
accommodated by some $\rho$. This comparison is therefore a consistency check
rather than a validation, sensitive only to uncertainties underestimated by
more than about $45\%$.

The residuals being more dispersed than the nested model predicts, attributing
the excess to a difference between the two releases that is independent of the
shared transits gives $\sigma_{\mathrm{sys}}^2 = 2\,\sigma_{\rm DR3}
\sigma_{\rm DR4}(\sigma_{\rm DR4}/\sigma_{\rm DR3} - \rho)$, that is
$\sigma_{\mathrm{sys}} \simeq 0.6\,\sigma_{\rm DR4}$. This term collects
everything that changed between the two releases (zero point, background
subtraction, deblending, the treatment of the individual transits, and the way
the multi-transit magnitude itself is built) and cannot be attributed to one
release rather than the other; it is an upper limit, since the intrinsic
variability of the sources contributes to the same excess. It measures the
source-to-source differences to be expected between two independent reductions
of the same data. In practice, users comparing \texttt{grvs\_mag} with an
independent determination of the same magnitude should add
$\sigma_{\mathrm{sys}}$ in quadrature to the quoted uncertainty, which
inflates it by about $17\%$. Against a magnitude obtained on a different
photometric system, \grvsext\ in particular, this remains a lower limit,
the residuals of the passband transformation adding to it.

The comparison also shows that the \gaia\ DR4 uncertainties improve on the
\gaia\ DR3 ones by more than the increase in the number of transits alone
would give: $\sigma_{\rm DR3}/\sigma_{\rm DR4} = 1.68$ on average, against
$\sqrt{N_{\rm DR4}/N_{\rm DR3}} = 1.40$. The per-transit precision therefore
improved as well, as expected from the revised calibrations.

\begin{table}[ht]
\caption{Numbers behind the comparison with \gaia\ DR3.}
\label{tab:dr3dr4}
\centering
\small
\setlength{\tabcolsep}{4pt}
\begin{tabular}{r r c c c c c c}
\hline\hline
\grvsext & $N$ & $s_{\mathrm{emp}}$ & $\sigma_{\rm DR3}$ & $\sigma_{\rm DR4}$ & nested & indep. & $\rho$ \\
\hline
  5.3 & 3\,057 & 0.0054 & 0.0057 & 0.0036 & 0.0044 & 0.0067 & 0.40 \\
  6.3 & 10\,670 & 0.0045 & 0.0054 & 0.0032 & 0.0043 & 0.0063 & 0.54 \\
  7.3 & 33\,864 & 0.0052 & 0.0060 & 0.0036 & 0.0048 & 0.0069 & 0.51 \\
  8.3 & 86\,327 & 0.0069 & 0.0073 & 0.0043 & 0.0058 & 0.0085 & 0.38 \\
  9.3 & 240\,070 & 0.0072 & 0.0079 & 0.0047 & 0.0063 & 0.0092 & 0.43 \\
 10.3 & 587\,493 & 0.0083 & 0.0094 & 0.0056 & 0.0075 & 0.0109 & 0.48 \\
 11.3 & 1\,463\,657 & 0.0127 & 0.0146 & 0.0088 & 0.0117 & 0.0171 & 0.51 \\
 12.3 & 3\,129\,774 & 0.0270 & 0.0306 & 0.0181 & 0.0247 & 0.0356 & 0.48 \\
 13.3 & 6\,756\,209 & 0.0631 & 0.0713 & 0.0422 & 0.0575 & 0.0828 & 0.48 \\
\hline
\end{tabular}
\tablefoot{For each bin of \grvsext: the number of sources, the robust dispersion of the \gaia\ DR4$-$\gaia\ DR3 residuals, the median published uncertainties of the two releases, the two reference values $\sqrt{\sigma_{\rm DR3}^2 - \sigma_{\rm DR4}^2}$ (nested model) and $\sqrt{\sigma_{\rm DR3}^2 + \sigma_{\rm DR4}^2}$ (independent releases), and the implied correlation $\rho$; $N$ is the number of sources in the bin. Uncertainties are aggregated as medians within each bin and dispersions as half the 16th--84th percentile interval. All values in mag.}
\end{table}

\section{Caveats and known issues of the RVS data
products}\label{app:knownissues}

Table~\ref{tab:knownissues} gathers in one place the caveats and
defects described throughout this paper, with a pointer to the section where
each is explained and, where relevant, the fraction of the data concerned. It
is not exhaustive: the companion papers devoted to the individual products
describe further limitations of their own.
Most of them affect either a small subset of the sources or the uncertainties
rather than the measurements themselves, and the genuine coding errors
are identified as such. A fuller and regularly updated list, covering the
\gaia\ DR4 archive as a whole and not only the RVS products, is maintained
at \url{https://www.cosmos.esa.int/web/gaia/dr4-known-issues}.

\begin{table*}[ht]
\caption{Caveats and known issues of the \gaia\ DR4 RVS data products discussed in this paper.}
\label{tab:knownissues}
\centering
\small
\begin{tabular}{p{4.1cm} p{10.5cm} l}
\hline\hline
Product or field & Issue & Section \\
\hline
\multicolumn{3}{l}{\textit{Uncertainties}} \\
\texttt{grvs\_mag\_error} (epoch) & Conservative by a factor $\simeq 1.5$ on average; underestimated by $\simeq 1.6$ for the single-CCD transits, which are $0.04\%$ of the total. & \ref{sec:epochgrvsproperties} \\
\texttt{grvs\_mag\_error} (source) & Conservative by about $20\%$. & \ref{app:splithalf} \\
\texttt{radial\_velocity\_error} & Discontinuous at $\grvsext = 11$, where the derivation method changes, and rising from $\grvsext \simeq 8$ towards fainter magnitudes, most markedly for the hot stars. & \ref{sec:mtarvsingle} \\
\hline
\multicolumn{3}{l}{\textit{Calibration and instrumental residuals}} \\
\texttt{grvs\_mag} at $\grvsext \lesssim 6$ & Systematically fainter than \grvsext. This appears to originate, at least in part, in the saturation correction applied to the external photometry rather than in the RVS. & \ref{sec:multigrvsproperties} \\
Epoch and mean spectra & Continuum undulations in faint spectra; residual cosmic rays and radiation tracks; pseudo-continuum above unity for hot stars; extreme normalised values, or no normalisation at all, when the median flux used for it is close to zero or negative; TiO slope not removed in M-type spectra.& \ref{sec:spectra_issues} \\
Mean spectra & For $\grvsext \le 12$ the rest-frame shift uses the epoch radial velocities, which follow the variability of the source; those invalidated only during post-processing were nevertheless used, and can misalign the combination and degrade its resolution. For $\grvsext > 12$ a single multi-transit velocity is used, and a wrong value leaves the whole spectrum off the rest frame. The \texttt{invalid\_radial\_velocity} flag is set when the multi-transit velocity is invalidated, and the epoch spectra, published in the barycentric frame, can be recombined by the user. Resolution degraded in a wavelength-dependent way for $\grvsext > 14$ by the boxcar smoothing applied during deblending. & \ref{sec:spectra_issues} \\
\hline
\multicolumn{3}{l}{\textit{Spurious results}} \\
\texttt{rv\_assumed\_sb2} & Can be set spuriously, in particular for the single stars whose line profiles vary over time, such as the large-amplitude pulsators. Their epoch radial velocities computed under a single-star model remain usable, and the confirmed binaries are best identified through the NSS tables. & \ref{sec:epochrvdouble} \\
\texttt{radial\_velocity} (bright) & Spurious velocities from template mismatch and from distorted CCFs are filtered with UMAP. The filtering favours purity, so valid velocities are removed as well. & \ref{app:umap} \\
\texttt{radial\_velocity} (faint) & Spurious velocities increase steeply beyond $\grvsext \simeq 14$ and are filtered with \texttt{rv\_single\_outlier\_probability}, the residual contamination reaching $\gtrsim 5\%$ at $\grvsext \simeq 15.35$. This filtering also favours purity, invalidating about $89\%$ of the FAINT radial velocities; the score is published, so a different threshold can be adopted. That score is computed only for $3700 \le \texttt{rv\_template\_teff} \le 6500$~K; outside this range the velocities were all invalidated. UMAP, which is effective against template mismatch, could not be extended to this sample in time for the release. & \ref{app:outlier_probability} \\
Spectroscopic binaries & A list of the sources spuriously identified as spectroscopic binaries is given by \citet{DR4-DPACP-236} and on the known-issues page of the archive. & \ref{sec:lia} \\
Emission-line detection & Performed only for $\grvsext \le 13$, a limit now known to be too faint for a reliable detection \citep{DR4-DPACP-239}. & \ref{sec:ccdspectra} \\
\hline
\multicolumn{3}{l}{\textit{Coding errors}} \\
\texttt{grvs\_mag\_error} (source) & For $\grvsext > 14$ the flux-to-magnitude conversion used an incorrect denominator, so these uncertainties are slightly underestimated. & \ref{sec:multigrvs} \\
\texttt{grvs\_mag\_mad} & Meaningless, and to be ignored, for the sources with $\texttt{grvs\_mag\_nb\_transits} = 0$; unaffected otherwise. It is also not normalised by the usual $1.4826$ factor, unlike \texttt{vbroad\_mad} and \texttt{rv\_mad}. & \ref{sec:epochgrvsproperties} \\
\texttt{has\_epoch\_rv} & Set to true for almost all the sources, and does not indicate the availability of epoch radial velocities; also listed on the known-issues page of the archive. & \ref{sec:pubmeanrv} \\
\end{tabular}
\tablefoot{The companion papers describe further ones, specific to the individual products. The last group collects the coding errors.}
\end{table*}

\end{appendix}
\end{document}